\documentclass[11pt]{article}
\usepackage[margin=1in]{geometry}
\usepackage[T1]{fontenc}
\usepackage{lmodern}
\usepackage{microtype}
\usepackage{graphicx}

\usepackage[font=small,labelfont=bf]{caption}

\usepackage{sidmid}

\definecolor{darkblue}{RGB}{0,0,128}
\definecolor{linkpink}{RGB}{190,24,93} 
\newcommand{\repourl}{{\hypersetup{urlcolor=linkpink}\href{https://github.com/siddhant-midha/universal-local-inference}{\nolinkurl{github.com/siddhant-midha/universal-local-inference}}}}
\hypersetup{colorlinks, linkcolor=blue, citecolor=magenta, urlcolor=darkblue}

\usepackage{authblk}

\title{Universal local decoders for confined quantum LDPC codes}
\author{Siddhant Midha\textsuperscript{$\ast$}}
\author{Sarang Gopalakrishnan}
\author{Dmitry A. Abanin}
\affil{Princeton University, Princeton, NJ 08544, USA} 

\date{} 
\makeatletter
\renewcommand{\@maketitle}{%
  \newpage\null
  \begin{center}%
    \let\footnote\thanks
    {\LARGE \@title \par}%
    \vskip 1em%
    {\large \lineskip .5em%
      \begin{tabular}[t]{c}\@author\end{tabular}\par}%
  \end{center}%
  \par\vskip 0.5em}
\makeatother
\usepackage{etoolbox}
\makeatletter\patchcmd{\l@section}{\addvspace{1.0em \@plus\p@}}{\addvspace{0.4em \@plus\p@}}{}{\PackageWarning{main}{contents spacing patch failed}}\makeatother
\newcommand{\figpanel}[2]{\begin{tikzpicture}\node[inner sep=0pt] (p) {#2};\node[anchor=south west, font=\small\bfseries, inner sep=1pt] at (p.north west) {(#1)};\end{tikzpicture}}
\newcommand{\notationtablesetup}{\small\renewcommand{\arraystretch}{1.1}\setlength{\tabcolsep}{4pt}}
\newenvironment{notationtable}{\notationtablesetup
  \begin{tabular}{@{}>{$}p{0.21\textwidth}<{$} >{\raggedright\arraybackslash}p{0.62\textwidth} l@{}}
  \toprule
  \textbf{Notation} & \textbf{Meaning} & \textbf{Reference} \\
  \midrule}
  {\bottomrule\end{tabular}}
\newenvironment{notationtable*}{\notationtablesetup
  \begin{tabular}{@{}>{$}p{0.21\textwidth}<{$} >{\raggedright\arraybackslash}p{0.77\textwidth}@{}}
  \toprule
  \textbf{Notation} & \textbf{Meaning} \\
  \midrule}
  {\bottomrule\end{tabular}}

\begin{document}

\maketitle
{\renewcommand{\thefootnote}{$\ast$}\footnotetext{\href{mailto:siddhantm@princeton.edu}{\texttt{siddhantm@princeton.edu}}}}
\begin{abstract}
The landscape of qLDPC decoding suffers from a gap between the empirical success of code-generic algorithms and the largely code-specific nature of existing theoretical guarantees. To address this, we develop a universal \emph{local inference} decoder, inspired by the statistical mechanics of cooling, whose computational efficiency follows directly from the energy landscape of the code. The universality is as follows: given any CSS qLDPC code family with linear confinement, local inference provides a non-zero threshold against local stochastic errors with average decoding time $\E[t_{\dec}] = O(n)$. In addition, the algorithm is ``single-shot,'' and is robust to measurement errors. By introducing the concept of \emph{bounded local descent}, we establish a hierarchy on energy landscapes of qLDPC codes governing decoding complexity, obtaining worst-case $O(n)$ decoding with both adversarial and threshold guarantees. The local inference framework unifies the decoding of several families of good qLDPC codes. Beyond asymptotic guarantees, we demonstrate the flexibility of local inference via an efficient numerical implementation, achieving improved thresholds over small-set-flip on quantum expander codes. 

\medskip
See \repourl{} for finite-size numerical experiments on various code families, including Bivariate Bicycle and Mitten codes.
\end{abstract}

{\setlength{\parskip}{0pt}\tableofcontents} 

\section{Introduction}

Quantum error correction (QEC) is essential to the fault-tolerant operation of quantum computers. At its core, QEC protects quantum information by redundantly encoding $k$ qubits of logical information into $n$ physical qubits. A quantum code with distance $d$ can correct arbitrary $\lfloor(d-1)/2\rfloor$ errors~\cite{TerhalQECReview}. A central goal is designing coding schemes that minimize the physical to logical overhead $n/k$ while maximizing the relative distance $d/n$. In this context, the  so-called \emph{quantum low-density parity check} (qLDPC) codes have emerged as strong candidates, owing to their sparse structure, wherein each data qubit interacts with a constant number of check qubits and vice versa~\cite{BreuckmannLDPC}. Recent years have seen remarkable progress in constructing these qLDPC codes, including \emph{good} codes satisfying increasingly favorable tradeoffs with $d/n=\Theta(1)$ and $k/n=\Theta(1)$~\cite{panteleevAsymptoticallyGoodQuantum2022,leverrierQuantumTannerCodes2022,lin2022goodquantumldpccodes,dinurGoodQuantumLDPC2022}. Together with practical frameworks for low-overhead FTQC~\cite{bravyiHighthresholdLowoverheadFaulttolerant2024b,gottesmanFaultTolerantQuantumComputation2014}, the landscape of qLDPC codes has significantly strengthened the promise of scalable quantum computing. \looseness=-1 

Despite formidable advances in code constructions, a major challenge remains the task of \emph{decoding} these qLDPC codes. In the setting of topological quantum codes, much of the progress in decoding has been made by systematically exploiting the underlying geometric and algebraic structure. Canonical examples are the toric~\cite{Kitaev_2003} and surface codes~\cite{bravyi1998quantumcodeslatticeboundary}, whose favorable ``matchable'' syndrome structure allows the decoding problem to be reduced to an efficiently solvable minimum-weight matching problem~\cite{dennisTopologicalQuantumMemory2002,fowlerPracticalClassicalProcessing2012}. The underlying geometric locality of topological codes, more broadly, has motivated approaches also based on renormalization-group~\cite{bravyiAnalyticNumericalDemonstration2013,CianciPoulin}, tensor-network contraction~\cite{BSV_MLD}, union-find approaches~\cite{delfosseUnionFindDecoderQuantum2021,delfosseAlmostlinearTimeDecoding2021a}, and cellular-automaton decoders~\cite{harrington2004analysis,Kubica_CA,vasmerCellularAutomatonDecoders2021,breuckmannLocalDecoders2D2016,lakeFastOfflineDecoding2025}. More recently, by further exploiting the algebraic structure of syndrome excitations, matching-based techniques have also been extended to the broader class of 2D topological codes~\cite{Delfosse_2014,tanGeneralizedMatchingDecoders2026a,sahayMatchingDecoderBivariate2026}. 

As increasingly sophisticated qLDPC constructions move beyond geometrically local codes, it becomes less apparent which aspects of the underlying code structure can be leveraged to enable efficient decoding. Nevertheless, remarkable progress has been made through the ingenious use of algebraic and combinatorial structure of particular code families to design efficient local decoding algorithms~\cite{leverrierQuantumExpanderCodes2015,fawziEfficientDecodingRandom2018,leverrierDecodingQuantumTanner2022,guEfficientDecoderLinear2022}. A prominent example here is the small-set-flip algorithm, which leverages the expansion properties of the underlying classical codes to apply local corrections decreasing the syndrome weight~\cite{leverrierQuantumExpanderCodes2015,fawziConstantOverheadQuantum2018}. For quantum Tanner codes, the structure of the underlying local tensor codes has motivated different strategies, including potential-based decoders~\cite{guEfficientDecoderLinear2022} that iteratively minimize a local cost function, and mismatch-based decoders~\cite{leverrierDecodingQuantumTanner2022} that exploit local consistency conditions among codewords. The rich combinatorial structure of expanding complexes has similarly been leveraged to obtain linear-time decoders~\cite{dinurGoodQuantumLDPC2022}. Beyond expansion-based approaches, efficient decoding algorithms have been developed for certain quasi-cyclic lifted-product codes by exploiting their underlying cyclic symmetries \cite{golowich2024decoding}. \looseness=-1 

Parallel to the code-specific decoders, a practical line of work explores general-purpose decoding algorithms based on probabilistic inference. A prominent example is \emph{belief propagation} (BP), a message-passing algorithm that iteratively estimates error probabilities by local message passing \cite{kschischangFactorGraphsSumProduct,gallager1962low,tanner1981recursive,mackay1996near,poulinIterativeDecodingSparse2008}. Despite many difficulties posed by short cycles and quantum degeneracy~\cite{poulinIterativeDecodingSparse2008,raveendranTrappingSetsQuantum2021a}, BP-based methods have demonstrated strong empirical performance across several families of sparse (geometrically nonlocal) qLDPC codes~\cite{roffeDecodingQuantumLDPC2020a, panteleevDegenerateQuantumLDPC2021b,yaoBeliefPropagationDecoding2024b,mullerImprovedBeliefPropagation2025a}, and more recently, even on topological codes~\cite{oldGeneralizedBeliefPropagation2023b,midha2026localautonomousinferencemachines}. Importantly, these algorithms achieve good performance without being explicitly informed of the particular algebraic structure of the code at hand. Yet, a theoretical understanding of this impressive empirical progress seems limited (as opposed to the classical decoding problem~\cite{richardson2001capacity}).

Taken together, the asymptotically decodable and practical lines of work point to a \textbf{gap in our understanding} of decoding quantum codes: while the theoretical progress relies on exploiting particular code structures, the empirical successes indicate that such knowledge might not be necessary. Thus, one can ask: is there a common structural principle underlying the success of these seemingly disparate strategies? More fundamentally, are there some physical properties of a qLDPC code that enable efficient local decoding?

To address these questions, we develop a framework of \emph{local inference} and introduce a family of decoding algorithms~(\textsf{localinf},~\cref{alg:localinf}) operating locally on the Tanner graph of a code. This algorithmic framework takes inspiration from the incredible success of belief propagation, as well as the physical properties of confined codes. The central idea is to first adaptively identify regions of the Tanner graph in which the syndrome provides sufficient information to make productive local corrections~(\textsf{certify},~\cref{alg:certify}). This is followed by a statistical-mechanics-inspired ``cooling'' routine, which performs free-energy decreasing local moves~(\textsf{infer},~\cref{alg:infer}). Importantly, rather than exploiting the particular algebraic or combinatorial structure of a code, we establish the computational complexity of these algorithms solely through energetic properties of its syndrome excitations, in particular, through the physical idea of \emph{confinement}~\cite{BombinSingleShot,QuintavalleConfinement,CampbellSingleShot}. Confinement has played an important role in our physical understanding of qLDPC codes~\cite{plackeTopologicalQuantumSpin2024a,rakovszkyPhysicsGoodLDPC2023,rakovszkyPhysicsGoodLDPC2024,yinLowDensityParityCheckCodes2025}, and particularly of their \emph{passive} error correction~\cite{Hong_2025}. Here, we will show that confinement of the energy landscape can be viewed as a unifying principle also for \emph{active} error correction with rigorous algorithmic guarantees.

This provides an algorithmic interpretation of confinement: an energetic property of a quantum code can serve as a sufficient structural condition for its efficient decodability. More broadly, we can identify a hierarchy of energetic conditions that lead to increasingly stronger guarantees on decoding complexity within the same algorithmic framework. In particular, our focus will be on linear confinement ($\LC$) and the stronger notion of bounded local descent ($\BLD$). Linear confinement, roughly stated, requires that up to a certain scale of errors, one obtains syndrome excitations linearly proportional to the number of errors. It is a static property of the landscape, which may or may not have other local minima. Nonetheless, we show that our local inference algorithm (\textsf{localinf},~\cref{alg:localinf}) decodes any qLDPC code with $\LC$ in expected linear time at sufficiently low noise. Bounded local descent, on the other hand, is a \emph{dynamic} property: it is stronger than linear confinement, and stipulates that there is a constant size correction reducing the syndrome. Indeed, $\BLD$ guarantees worst-case linear time performance of local inference.

We show that the structural properties of $\LC$ and $\BLD$ are realized by a wide range of existing qLDPC code families, thereby providing a unified approach to decoding them. This includes quantum expander codes~\cite{leverrierQuantumExpanderCodes2015}, quantum Tanner codes~\cite{leverrierQuantumTannerCodes2022}, lossless balanced-product codes~\cite{lin2022goodquantumldpccodes}, square-complex codes~\cite{dinurGoodQuantumLDPC2022}, and non-Abelian lifted products~\cite{panteleevAsymptoticallyGoodQuantum2022}. In doing so, we find extensive use of \emph{sparse mappings} (see also~\cite{hastingsFiberBundleCodes2021,linTransversalNonCliffordGates2024,leverrierEfficientDecodingConstant2023}) between decoding problems of qLDPC codes. Here, we find that in some cases, given a code with $\LC$, it is possible to use a sparse mapping to convert it to one satisfying the dynamic property of $\BLD$. Interestingly, $\LC$ is a non-increasing monotone of sparse mappings: one cannot create confinement with a sparse mapping, although one can destroy it. Within our framework, the sparse mappings also allow transfer of single-shot guarantees of the local inference decoder.

Some salient features of the decoding algorithm, \textsf{localinf}~(\cref{alg:localinf}), are:

\begin{enumerate}
    \setlength{\itemsep}{3pt}\setlength{\parsep}{0pt} 
    \item \emph{Adaptive graph-local processing.}
    The algorithm adaptively grows regions of the Tanner graph around active syndrome checks, in contrast to many existing local decoders working in a prescribed fixed scale. If the code possesses energetic structure (see below), the algorithm recognizes it automatically and stops at a small region size.

    \item \emph{Certification of local information.}
    A key ingredient of the algorithm is a certification procedure that determines when a region contains sufficient information to make a productive local correction. Crucially, the algorithm does not require a region to admit a complete correction of its local syndrome; it only certifies useful progress.

    \item \emph{Complexity from the energy landscape.} The algorithm is applicable to generic qLDPC codes, while its efficiency guarantees naturally emerge from the energetic properties of the underlying code. In particular, linear confinement enables average-case linear-time decoding, whereas the stronger condition of noisy bounded local descent (see below) enables worst-case linear-time decoding. Thus, different regimes of decoding complexity arise naturally within the same algorithmic framework.
    
        \item \emph{Inference-guided energy descent.} Within a certified region, the algorithm uses local marginals of an appropriately constructed statistical ensemble to guide its corrections. This provides a probabilistic mechanism for performing local operations with guaranteed net energetic progress, while controlling the amount of computation expended in finding them.

\item \emph{Single-shot performance.}
    The algorithm does not require the measured syndrome to be consistent with a data error. Its local certification and inference procedures remain robust to the presence of measurement errors, and the resulting residual data error is controlled by the measurement noise. This provides single-shot guarantees without requiring repeated syndrome measurements within a decoding round.

    \item \emph{Rigorous guarantees and practical inference.}
    While our theoretical guarantees are established using exact inference within local regions, the inference primitives of the algorithm naturally admit approximate implementations based on belief propagation. Our approach thus provides a connection between rigorous structural guarantees for quantum decoding and practical inference-based decoding techniques. While this manuscript is focused on conceptual results, we direct the reader to \repourl{} for finite-size numerical results on various code families of practical relevance, including Bivariate Bicycle~\cite{bravyiHighthresholdLowoverheadFaulttolerant2024b} and Mitten~\cite{bhardwajHighrateQLDPCProcessors2026} codes.
\end{enumerate}

\newpage 
\section{Summary of results}
We consider CSS codes in this work, treating the two error sectors separately. In a sector (say with $Z$ errors), $H\equiv H_X \in\F_2^{m\times n}$ is the parity check matrix and $\cS=\im H_Z^\top \subseteq \ker H$ is the stabilizer subspace. 

\paragraph{Why inference?} To motivate our approach, we first consider a simple greedy inference procedure that performs local actions, but is allowed to perform global inefficient computation. Given a syndrome $s$, pick any active syndrome check $c$ in its support. At least one of the qubits neighboring $c$ must be in error. Given the global syndrome, we ask: which of the neighbors is most likely in error? Specifically, we compute their posterior local marginals $\Pr(v|s)$, and simply follow this signal: we flip the qubit with the largest marginal, update the syndrome, and repeat. Despite the simplicity of this procedure, we can establish the following result, using perfect syndrome measurements:

\begin{restatable}[Greedy decoder]{theorem}{thmGreedy}\label{thm:greedy}
    Given any $[[n,k,d]]$ qLDPC CSS code, the greedy inference algorithm corrects $\Theta(d)$ adversarial errors. 
\end{restatable}

Remarkably, this greedy decoder need not decrease the syndrome weight at every step. Instead, we show that the inference-guided flips monotonically decrease a suitably defined \emph{syndrome free energy} (see~\nameref{sec:techov} for details). Physically, this is ``cooling'' the syndrome all the way to zero, while landing in the correct logical class. This establishes the power of inference as a mechanism for guiding local corrections, without relying on any particular structure of the code---beyond the fact that it is LDPC. Nonetheless, computing the posterior marginals requires global inference, and we do not expect this procedure to be computationally efficient in general.

\paragraph{Local inference.} An intuitive approach to making the above procedure \emph{local} is to perform such operations inside growing regions of the Tanner graph around an active check. There are, however, two fundamental obstructions to this approach: (i) knowing when a region contains sufficient information to guide the decoder, and (ii) controlling the computational cost of finding and performing inference in it. The latter is particularly important for qLDPC codes on expanding graphs, where even small-radius neighborhoods can contain a large number of qubits. In particular, the intuitive approach of asking for a syndrome-consistent solution within a local region is quickly rendered inefficient on expanding graphs.

Our key contribution is an algorithmic framework that resolves both obstructions by solely exploiting the energetic properties of the underlying code. The resulting decoding algorithm, \textsf{localinf} (\cref{alg:localinf}), alternates between two steps:
\begin{enumerate}
    \item \emph{Certification.} Starting from an active syndrome check, the algorithm explores connected windows of increasing size until it certifies that productive local inference can be performed therein (\textsf{certify}, \cref{alg:certify}). 
    \item \emph{Local inference.} Within a certified window, the algorithm performs inference to guide a sequence of local corrections, ultimately releasing the window with a guaranteed net decrease in syndrome weight (\textsf{infer}, \cref{alg:infer}). 
\end{enumerate}

Crucially, the windows considered here need not contain enough information to completely resolve their local syndrome. Instead, a window only needs to contain enough information to make energetic progress. We formalize this by using the statistical-mechanical machinery of local syndrome free energies, see~\nameref{sec:techov} for details. Moreover, we show that the energetic progress (say, in syndrome weight) achieved within a certified window controls both the weight of the resulting correction and the size of the window itself. This allows us to establish a concrete relation between the spatial extent of the decoder's computation and the energetics of the underlying code.

The remaining question is then a structural one: under what conditions on a quantum code can this algorithm be executed efficiently? Moreover, what guarantees on its performance can we obtain? We first show that confinement provides precisely such a sufficient condition.

\begin{figure}[!t]
\centering
\resizebox{\textwidth}{!}{%
\figpanel{a}{\includegraphics[height=4cm]{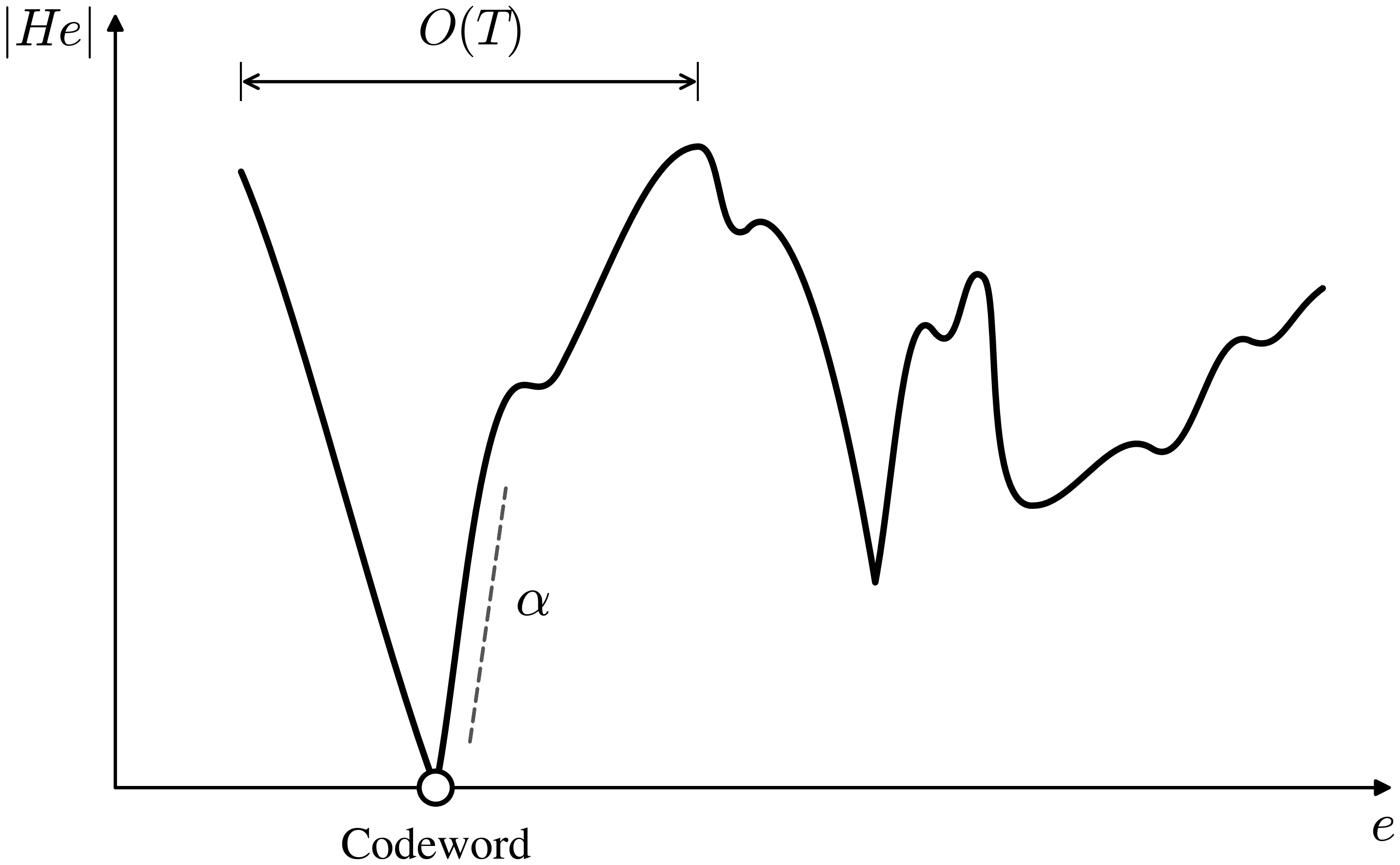}}\hspace{4mm}%
\figpanel{b}{\includegraphics[height=4cm]{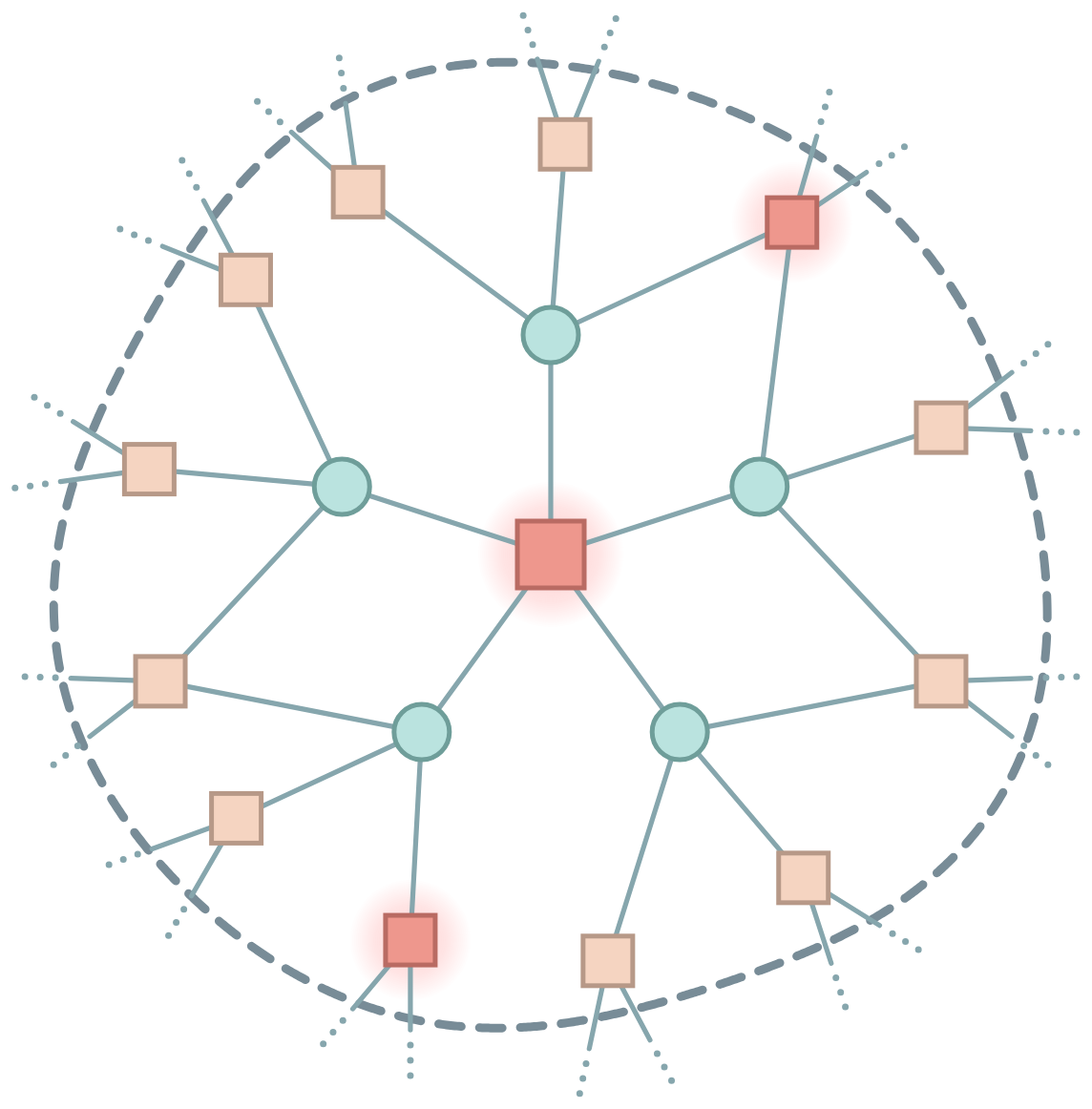}}\hspace{4mm}%
\figpanel{c}{\includegraphics[height=4cm]{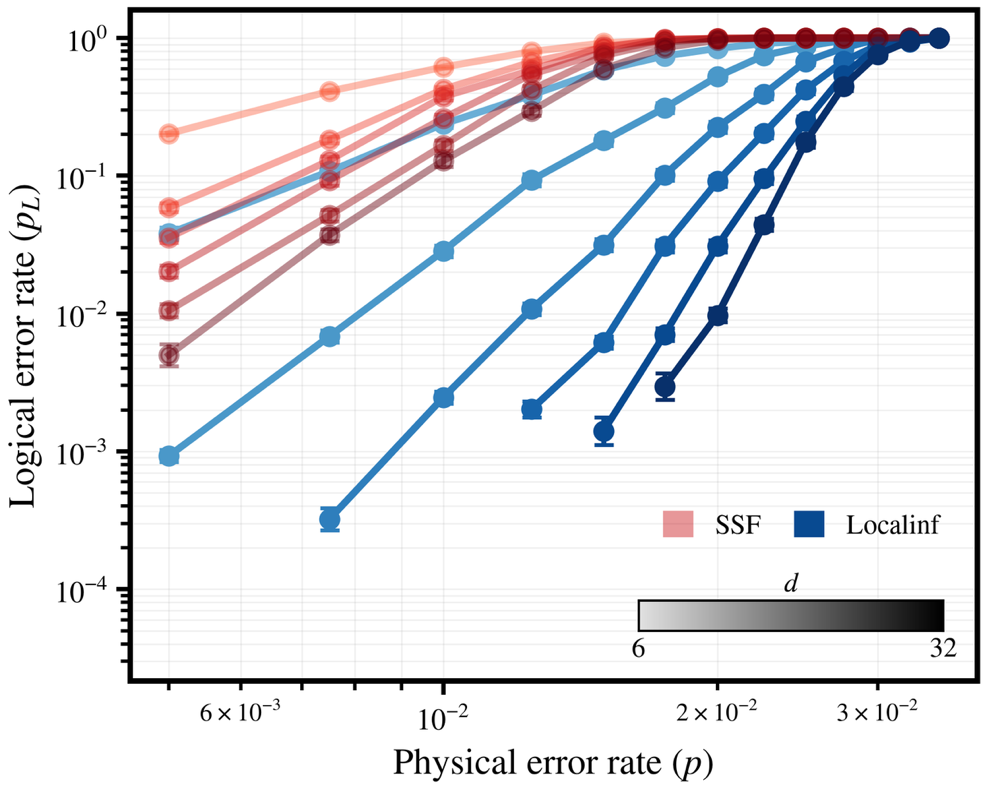}}\hspace{4mm}%
\figpanel{d}{\includegraphics[height=4cm]{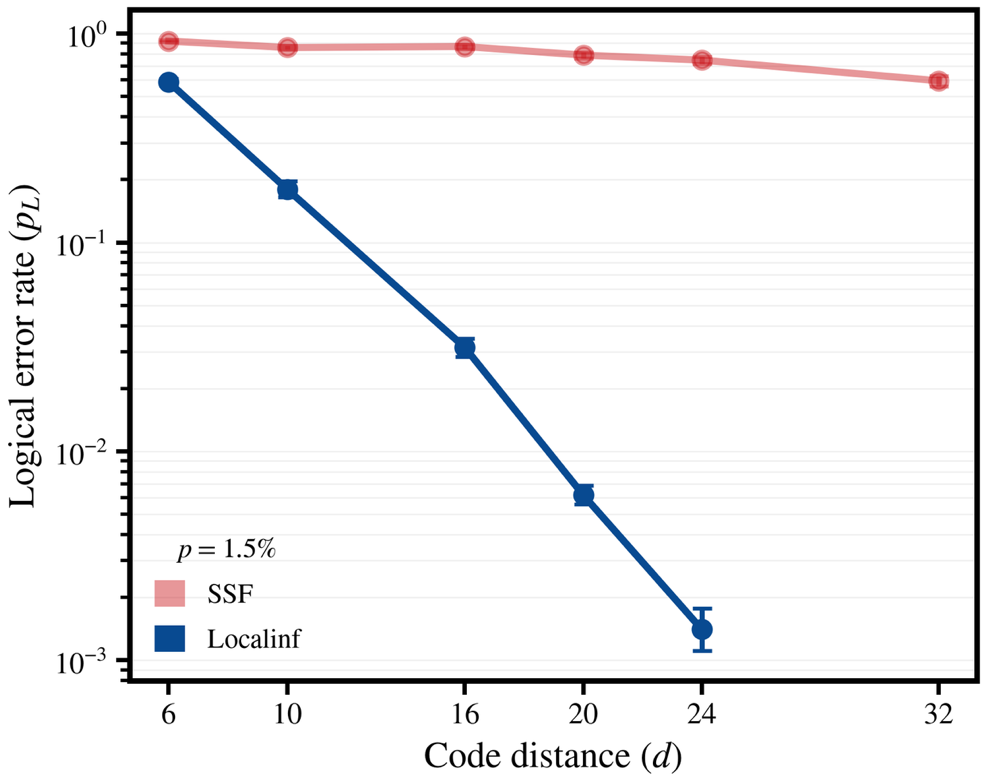}}%
}
\caption{(a) A schematic of the linear confinement energy landscape of $\LC(\alpha,T)$. (b) Schematic of the local inference algorithm. The algorithm grows a window around an active check, certifies it, and performs local inference in it. (c--d) Demonstration of \textsf{localinf} and \textsf{SSF} on $(5,10)$-random expander codes with distances showing upper bounds.}
\label{fig:overview}
\end{figure}

\paragraph{Linear confinement.} We state our first results for qLDPC codes satisfying \emph{linear confinement}, $\LC$. We say that a qLDPC code family has $\LC(\alpha,T)$ if all errors with ``reduced'' weight $|e|_{\red} \leq T$ satisfy, 
\[
|He| \geq \alpha|e|_{\red}.
\]
Here, the reduced weight is the Hamming weight modulo the degeneracy of stabilizer generators. That is, through scale $T$ of reduced weight, every error causes a syndrome at least $\alpha$ times its reduced weight, see~\cref{fig:overview}(a) for a schematic. The notion of confinement was formalized in~\cite{QuintavalleConfinement}, building on~\cite{BombinSingleShot}, and is closely related to soundness~\cite{CampbellSingleShot}; it is also sometimes called small-set (co-)boundary expansion~\cite{kaufman2014isoperimetricinequalitiesramanujancomplexes,evraDecodableQuantumLDPC2020,Anshu_NLTS}. For a code family with blocklength $n$, a meaningful confinement scale obeys $T=\Theta(n^a)$ for some power $a=\Theta(1)$. In general, when we say that a code is linearly confined, we mean $\LC(\alpha,T)$ with $T=\Theta(n^a)$ and $a,\alpha=\Theta(1)$.

Before we state our first main result, let us discuss the noise model of concern, which for us will be \emph{phenomenological}. That is, we assume we are provided with syndrome data $s=He+y$ originating from phase/bit flip noise, and possibly corrupted by measurement errors $y$. Further, we consider $e$ and $y$ arising from local stochastic noise~\cite{gottesmanFaultTolerantQuantumComputation2014} with constant data noise rate $p_d$ and measurement noise rate $p_m$ respectively. With noisy syndromes, there is an inherent ambiguity in distinguishing the data errors from measurement errors: the syndrome produced by a data error could equally well arise from measurement errors alone. As a result, one cannot in general hope to return the system precisely to the codespace with a single noisy measurement round. Instead, the \emph{single-shot} property~\cite{BombinSingleShot} states that the residual data error after decoding is controlled solely by the strength of the measurement error. 

We now show that our approach is both universal and single-shot for linearly confined codes. Let $d_* := \min\{T,d-1\}$ be the ``effective distance,'' typically scaling as $\Theta(n^b)$ for a qLDPC family with some constant power $b$. Given the noisy syndrome $s=He+y$ to the \textsf{localinf} algorithm, we establish the following guarantee on the output $\hat e$ in terms of the residual $r=e+\hat e$. All threshold statements assume $d_* \geq \Omega(\log n)$ and uniformly bounded LDPC degrees.

\begin{restatable}[Universal decoding of linearly confined codes]{theorem}{thmLC}\label{thm:LC}
    Given \textbf{any qLDPC code family} with $\LC(\alpha, T)$, there is a $p_c=\Theta(1)$ such that for error rates $p_d,~p_m<p_c$ the local inference algorithm achieves:
    \[
    \Pr(|e + \hat e|_{\red} > \frac{4}{\alpha}|y|) \leq O\left(n e^{-\gamma d_*}\right)
    \]
    with an expected time complexity,
    \[
    \E[t_{\dec}] = O(n).
    \]
\end{restatable}

Herein, the single-shot guarantee ensures that the weight of the residual error is bounded by the measurement error except with an exponentially small probability. The significance of this becomes particularly apparent in the context of repeated rounds of error correction, decoding each round independently. We can show that errors do not accumulate uncontrollably over successive rounds of syndrome extraction.

\begin{remark}[Sustainable threshold]\label{rem:sustainable}
For sufficiently small error rates, $\mathsf{localinf}$ achieves a \textbf{sustainable single-shot threshold}~\cite{Brown_2016} on any qLDPC family with $\LC$. That is, after $M$ rounds of noisy syndrome measurements and decoding, followed by a final noiseless syndrome measurement and decoding round, we have:
\[
    \Pr(e+\hat e\not\in \cS)
    \leq O\left((M+1)ne^{-\gamma d_*}\right).
\] 
\end{remark}

In particular, in the absence of measurement errors ($y=0$), the algorithm returns the system to the codespace without introducing a logical error, except with exponentially small failure probability.

\begin{corollary}[Code capacity threshold]
    With perfect syndrome measurements, i.e., $p_m=0$, local inference achieves 
    \[
    \Pr(e + \hat e \not\in \mathcal S) \leq O\left(n e^{-\gamma d_*}\right)
    \]
    for all $p_d < p_c$.
\end{corollary}

As a result, linear confinement alone serves as a sufficient structural condition to enable on-average efficient decodability using the local inference algorithm, particularly, without invoking any details of the algebraic structure. Nonetheless, the resulting guarantee on the decoding complexity is an average case one. Linear confinement is a static property of the landscape, and guarantees, in the language of our algorithm, that there is a window we can \textsf{certify} (\cref{alg:certify}), but does not guarantee that this window is small. Large windows are unlikely at low noise rates, enabling on average linear time decoding.

An interesting consequence of these results concerns also quantum locally testable codes (qLTCs), which have been of considerable interest in quantum complexity theory~\cite{aharonovQuantumLocallyTestable2013,leverrierLocalTestabilityQuantum2022,dinurExpansionHigherdimensionalCubical2025}. For a CSS code, local testability with soundness $\rho$ requires that, in both CSS sectors, the following inequality holds for \emph{all} errors:
\[
\frac{|He|}{m} \geq \rho\cdot\frac{\GE(He)}{n}
\]
where $\GE(s)$ is the minimum weight of an error producing the syndrome $s$. Physically, local testability requires that the density of syndrome excitations grows at least linearly with the relative distance from the codespace. Unlike confinement, this energetic constraint holds globally, rather than only within a restricted error scale.

For a good qLDPC code, we note that $m=\Theta(n)$ and thus $\alpha:= m \rho/n =\Theta(1)$ if the soundness parameter satisfies $\rho=\Theta(1)$. It is straightforward to note that a good qLTC satisfies $\LC(\alpha, \lfloor (d-1)/2\rfloor)$. As a result, recent constructions of asymptotically good qLTCs~\cite{gayAsymptoticallyGoodQuantum2026,chenCubicalSheafComplexes2026} therefore fall directly within the scope of our universal decoding theorem. 

\begin{remark}[Decoding good qLTCs] 
For any asymptotically good CSS qLTC family with constant soundness, $\mathsf{localinf}$ achieves a single-shot threshold with expected decoding time $\E[t_{\dec}]=O(n)$ and effective distance $d_*=\Theta(n)$. 
\end{remark}

Thus far, we have identified linear confinement as a structural condition sufficient for efficient decoding, without invoking the particular algebraic construction of a code family. The resulting complexity guarantee, however, is an average-case one so far. This raises a natural question: is there some additional structure that a quantum code possesses that would enable \emph{worst-case} (i.e., on \emph{all} syndromes) linear-time decoding? This question is particularly interesting, given that many linearly confined ``good'' qLDPC codes already admit linear-time decoders tailored to their particular algebraic structure~\cite{leverrierQuantumExpanderCodes2015,fawziEfficientDecodingRandom2018,guEfficientDecoderLinear2022,leverrierQuantumTannerCodes2022,leverrierDecodingQuantumTanner2022,leverrierEfficientDecodingConstant2023,dinurGoodQuantumLDPC2022,lin2022goodquantumldpccodes} with classical ancestors in~\cite{sipserExpanderCodes1996,spielmanLineartimeEncodableDecodable1996}. In the spirit of our approach, can we abstract the structural features exploited by these decoders into a property of the code's energy landscape?

\paragraph{Bounded local descent.} To motivate such a stronger structural condition, we note that linear confinement is a static property of the energy landscape. It tells us how much energy an error carries, but says little about how locally the energy can be lowered. A recurring feature of existing linear-time decoders is their ability to identify corrections of bounded size that make progress towards lowering the energy. We abstract this feature into a stronger property of the energy landscape: introducing the concept of \emph{bounded local descent} ($\BLD$).

Concretely, we say that a code has $\BLD(b,\eta,T)$ if, for every error $e$ up to scale $0<|e|_{\red}\leq T$ and nonzero syndrome $s=He$, there exists a nonempty set of qubits $W$ satisfying 
\[ |W|\leq b,\qquad |s|-|s+H\mathbf{1}_W|\geq\eta|W|.\] 

That is, within the relevant confinement scale, there always exists a local move involving at most $b$ qubits that decreases the energy by an amount proportional to the size of the move. We are particularly interested in the regime where $b$ and $\eta$ are constants independent of the blocklength $n$. The significance of bounded local descent for our approach is that it guarantees the existence of a certifiable window of constant size. Thus, rather than merely ensuring that large windows are statistically rare, bounded local descent eliminates the need to explore large windows altogether.

To accommodate imperfect syndrome measurements, we introduce a noise-robust version of this condition, which we call \emph{noisy bounded local descent} ($\BLD_*$). Roughly speaking, we require that bounded-size energy-decreasing moves continue to exist whenever the residual data error is sufficiently large compared to the measurement error. This is precisely the regime in which we would like the decoder to continue making progress. We show that, under this stronger energetic condition, the same local inference algorithm improves its complexity guarantee from average-case to worst-case linear time, while retaining its threshold and single-shot guarantees.

\begin{restatable}[Codes with bounded local descent]{theorem}{thmBLD}\label{thm:BLD}
    Given a qLDPC code family with noisy bounded local descent $\BLD_*$, the $\mathsf{localinf}$ algorithm operates in worst-case $t_{\dec} = O(n)$ time with:
    \begin{enumerate}
        \item[(1.)] \textbf{Stochastic threshold.} There is a constant threshold $p_c=\Theta(1)$ such that for $p_d,p_m<p_c$ the local inference algorithm achieves:
    \[
    \Pr\left(|e+\hat e|_{\red} > c_*|y|\right) \leq O\left(n e^{-\gamma d_*}\right)
    \]   
    \item[(2.)] \textbf{Adversarial guarantees.} For arbitrary data and measurement errors satisfying ($c_1,c_2=O(1)$ constants), 
    \[
    c_1 |e|_{\red} + c_2 |y| \leq d_*
    \]
    the output of the algorithm obeys,
    \[
    |e + \hat e|_{\red} \leq c_*|y|
    \]
    \end{enumerate}
\end{restatable}
Again, given perfect syndrome measurements, we only need clean bounded local descent and show the following:
\begin{corollary}\label{cor:cleanBLD}
    Given a qLDPC family with bounded local descent $\BLD$ and perfect syndrome measurements, the local inference algorithm operates in $t_{\dec} =O(n)$ worst case time providing:
    \begin{enumerate}
        \item[(1)] a threshold, for all $p_d < p_c$ 
        \[
    \Pr(e + \hat e \not\in \mathcal S) \leq O\left(n e^{-\gamma d_*}\right),
    \]
    \item[(2)] correcting $\Theta(d_*)$ adversarial data errors.
    \end{enumerate}
\end{corollary}

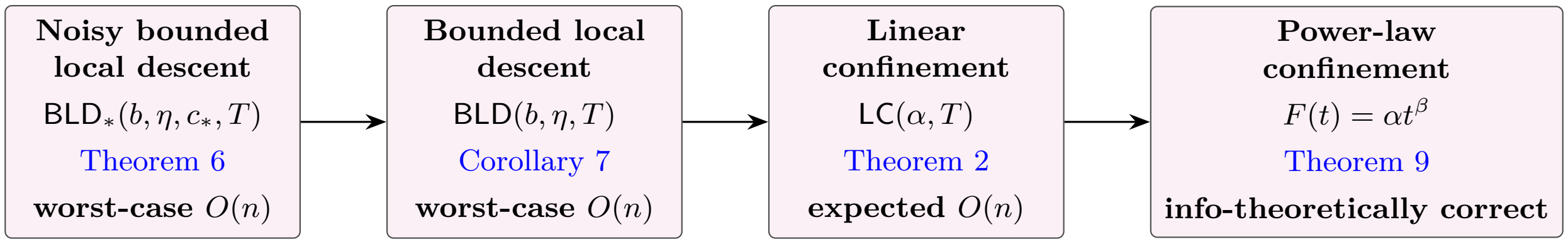
\begin{figure}[t]
\centering
\begin{tikzpicture}[
  font=\footnotesize,
  cell/.style={draw=black!70, rounded corners=2pt, fill=red!35!violet!6, align=center,
               inner sep=4pt, minimum width=3.1cm},
  arr/.style={-{Stealth[length=2.2mm]}, semithick},
]
\node[cell] (BLDs) at (0,0)     {\textbf{Noisy bounded}\\ \textbf{local descent}\\[3pt] $\BLD_*(b,\eta,c_*,T)$\\[3pt] \cref{thm:BLD}\\[3pt] \textbf{worst-case $O(n)$}};
\node[cell, right=0.9cm of BLDs] (BLD) {\textbf{Bounded local}\\ \textbf{descent}\\[3pt] $\BLD(b,\eta,T)$\\[3pt] \cref{cor:cleanBLD}\\[3pt] \textbf{worst-case $O(n)$}};
\node[cell, right=0.9cm of BLD] (LC) {\textbf{Linear}\\ \textbf{confinement}\\[3pt] $\LC(\alpha,T)$\\[3pt] \cref{thm:LC}\\[3pt] \textbf{expected $O(n)$}};
\node[cell, right=0.9cm of LC] (PL) {\textbf{Power-law}\\ \textbf{confinement}\\[3pt] $F(t)=\alpha t^{\beta}$\\[3pt] \cref{thm:ADV}\\[3pt] {\textbf{info-theoretically correct}}};
\draw[arr] (BLDs) -- (BLD);
\draw[arr] (BLD)  -- (LC);
\draw[arr] (LC)   -- (PL);
\end{tikzpicture}
\caption{A summary of the \emph{hierarchy of energy landscapes} and the relationship to decoding complexity.}
\label{fig:hierarchy}
\end{figure}

As a result of \cref{thm:LC} and \cref{thm:BLD}, we obtain a hierarchy of structural conditions on quantum codes with increasingly stronger guarantees on the decoding complexity summarized in~\cref{fig:hierarchy}. While all code families satisfying $\LC$ admit average-case linear-time decoding at sufficiently small noise rates, the stronger condition of $\BLD_*$ improves this guarantee to worst-case linear time. Interestingly, these structural properties can depend on the particular representation of the code, and in some instances one can ``sparse map'' a code with $\LC$ onto one with $\BLD$, enabling worst-case guarantees, see below.

\paragraph{Examples.} Turning to applications, it is natural to ask which existing qLDPC code families can be decoded using local inference. We answer this in two ways. First, we show that quantum expander codes~\cite{leverrierQuantumExpanderCodes2015}, lossless balanced product codes~\cite{lin2022goodquantumldpccodes}, and the face-check sector of square complex codes~\cite{dinurGoodQuantumLDPC2022} directly satisfy $\BLD_*$, and are hence decodable by \textsf{localinf} with the guarantees of~\cref{thm:BLD}. For other code families, such as non-Abelian lifted products~\cite{panteleevAsymptoticallyGoodQuantum2022} and quantum Tanner codes~\cite{leverrierQuantumTannerCodes2022}, the situation is more interesting. These codes are constructed by demanding consistency of qubits with local code constraints, and as a result the syndrome weight depends on the particular representation of these constraints. This makes the formulation of bounded local descent in terms of the native syndrome weight less transparent.

Rather than establishing $\BLD_*$ directly in these representations, we use the concept of \emph{sparse mappings} (see~\cref{def:sparsemap}) between decoding problems~\cite{hastingsFiberBundleCodes2021} to map their decoding problems to the face-check sector of square complex codes. Sparse maps between codes have been used before in the literature~\cite{hastingsFiberBundleCodes2021,linTransversalNonCliffordGates2024,leverrierEfficientDecodingConstant2023}. Operationally, this amounts to classically computing an auxiliary syndrome from the measured syndrome, decoding it using \textsf{localinf}, and subsequently reconstructing a correction for the original code through a sparse linear map~(see~\cref{lem:sparsemap}). Crucially, these mappings preserve the single-shot and decoding complexity guarantees up to constant factors, without requiring any additional syndrome measurements (\cref{lem:sparsemap}). In this way, \textsf{localinf} provides a unified worst-case linear-time single-shot decoder for all of these code families (\cref{tab:BLD}), summarized as the following:
\begin{corollary}[Applications]\label{cor:applications}
    The local inference algorithm performs single-shot decoding of all of the following codes (in both CSS sectors) in worst-case $O(n)$ time:
    \begin{enumerate}
        \item[(1)] Quantum expanders~\cite{leverrierQuantumExpanderCodes2015} up to $d_*=\Theta(\sqrt{n})$
        \item[(2)] Non-Abelian lifted products~\cite{panteleevAsymptoticallyGoodQuantum2022}, up to $d_*=\Theta(n)$ (with a sparse-check mapping).
        \item[(3)] Lossless balanced products~\cite{lin2022goodquantumldpccodes,hsieh2025explicitlosslessvertexexpanders}, up to $d_*=\Theta({n})$ 
        \item[(4)] Square complex codes~\cite{dinurGoodQuantumLDPC2022}, up to $d_*=\Theta({n})$ (with a sparse-check mapping for the vertex sector).
        \item[(5)] Quantum Tanner codes~\cite{leverrierQuantumTannerCodes2022}, up to $d_* =\Theta(n)$ (with a sparse-check mapping).
    \end{enumerate}
\end{corollary}
\begin{table}[t]
\centering
\small 
\renewcommand{\arraystretch}{1.3}
\setlength{\tabcolsep}{3.5pt}
\newcommand{\yes}{{\color{green!45!black}$\checkmark$}}
\newcommand{\no}{{\color{black!40}--}}
\newcommand{\hd}[1]{\begin{tabular}[b]{@{}c@{}}#1\end{tabular}}
\begin{tabular}{@{}llccccl@{}}
\toprule
\textbf{Code family} & \textbf{CSS sector} & $\LC$ & $\BLD_*$ & \hd{\textbf{Sparse map}\\ \textbf{to} $\BLD_*$} & \hd{\textbf{Effective}\\ \textbf{distance} $d_*$} & \textbf{Proof} \\
\midrule
Quantum expanders~\cite{leverrierQuantumExpanderCodes2015} & Both & \yes & \yes & \no & $\Theta(\sqrt{n})$ & \cref{prop:noisy-qe} \\
{\renewcommand{\arraystretch}{1}\begin{tabular}[t]{@{}l@{}}Lossless balanced\\ products~\cite{lin2022goodquantumldpccodes,hsieh2025explicitlosslessvertexexpanders}\end{tabular}} & Both & \yes & \yes & \no & $\Theta(n)$ & \cref{prop:noisy_lh} \\
Square complex codes~\cite{dinurGoodQuantumLDPC2022} & Face checks & \yes & \yes & \no & $\Theta(n)$ & \cref{prop:noisy-square} \\
Quantum Tanner codes~\cite{leverrierQuantumTannerCodes2022} & Both & \yes & \no & \yes\ to SC & $\Theta(n)$ & \cref{prop:sparse-families}(1) \\
Square complex codes~\cite{dinurGoodQuantumLDPC2022} & Vertex checks & \yes & \no & \yes\ via QT & $\Theta(n)$ & \cref{prop:sparse-families}(2) \\
non-Abelian lifted products~\cite{panteleevAsymptoticallyGoodQuantum2022} & Both & \yes & \no & \yes\ via QT & $\Theta(n)$ & \cref{prop:sparse-families}(3) \\
\bottomrule
\end{tabular}
\caption{Code families decoded by local inference (\cref{cor:applications}). All of them have linear confinement $\LC$; $d_*$ is the effective distance $d_*=\min\{T,d-1\}$. The first three satisfy noisy bounded local descent $\BLD_*(b,1/b,c_*,T)$ directly. The remaining codes admit  sparse maps (\cref{def:sparsemap}) to the face-check sector of a square complex code (SC), which is decoded owing to $\BLD_*$ and subsequently reconstructed.}
\label{tab:BLD}
\end{table}

Interestingly, the sparse check mappings cannot create linear confinement: if the auxiliary problem has $\LC$, so does the original one~(see~\cref{prop:sparseproperties} for other properties of sparse check mappings). Thus, linear confinement serves as a nonincreasing monotone under sparse maps. More broadly, to decode a code with $\LC$ in worst-case linear time, it suffices to find one sparsely related representation admitting $\BLD_*$. This provides a further structural route to efficient decodability, independent of the chosen representation. 

\paragraph{Numerical demonstration.}
While our central motivation is to develop a conceptual understanding of the efficient decodability of confined qLDPC codes, a salient feature of our approach is that it naturally lends itself to efficient numerical implementations. Indeed, since our framework is formulated in terms of partition functions, it allows us to directly leverage the extensive machinery developed for approximate probabilistic inference. In particular, the window partition function admits a natural representation as a bond-dimension-two tensor network, on which we can perform belief propagation to estimate the local marginals efficiently~\cite{kschischangFactorGraphsSumProduct}. This is particularly attractive for qLDPC codes on expanding graphs, where the number of qubits in a window grows rapidly with its radius. With a fixed number of parallel message-passing iterations, one can perform approximate inference on substantially larger windows at constant parallel depth using tensor network message passing. In fact, our use of belief propagation \emph{does not suffer} from the nonconvergence issues that plague typical BP-based algorithms: we perform message passing on small regions of the code, and only ask it to compute approximate local marginals instead of syndrome consistent global solutions.

To illustrate the flexibility of this approach, we consider quantum expander codes~\cite{leverrierQuantumExpanderCodes2015}. Since these codes satisfy bounded local descent, we can work at a fixed window scale and focus primarily on the inference component (\textsf{infer}) of the algorithm. An interesting feature of our approach is that the size and shape of the windows are not tied to the particular algebraic structure of the code. In contrast to the small-set-flip (\textsf{SSF}) algorithm, whose candidate corrections are subsets of stabilizer checks, we can naturally enlarge the regions over which the decoder performs inference without modifying any of the underlying primitives. As a simple demonstration, we instantiate our algorithm on radius-two neighborhoods. The results, shown in \cref{fig:overview}(c--d), exhibit improvements over \textsf{SSF} both in the threshold and in the subthreshold scaling of the logical error rate. Crucially, our approach is far more efficient than naively searching over favorable corrections over a radius-two window. The fact that one only needs approximate local marginals is crucial in making this practical.

More broadly, we view \textsf{localinf} as a flexible framework for designing local inference-based decoders. The choice of windows, the inference procedure, and the strategy for guiding local corrections can all be adapted and optimized further to the setting of interest. While our theoretical analysis establishes the performance of a particular realization of this framework, its statistical-mechanical formulation provides considerable scope for further algorithmic engineering and optimization. We do not perform such optimization here; however, we expect that exploiting this flexibility, together with the specific structure of the codes and noise models of interest, can lead to further improvements in practical decoding performance. To demonstrate this, we direct the reader to the repository \repourl{} for finite-size numerical results on various code families of practical relevance, including Bivariate Bicycle~\cite{bravyiHighthresholdLowoverheadFaulttolerant2024b} and Mitten~\cite{bhardwajHighrateQLDPCProcessors2026} codes.

\subsection{Related work}
\emph{Clustering decoders.} The adaptive window growth phase of our algorithm is conceptually related to the so-called family of ``clustering decoders'' in the decoding literature~\cite{delfosseUnionFindDecoderQuantum2021,delfosseAlmostlinearTimeDecoding2021a,chanActisStrictlyLocal2023,hillmannLocalizedStatisticsDecoding2024,wolanskiAmbiguityClusteringAccurate2025}. These algorithms iteratively grow and merge clusters around syndrome defects until each cluster satisfies a consistency condition, ensuring that a correction supported within the cluster can be found. A crucial difference is that rather than requiring a correction supported entirely within the growing window, our certification procedure determines whether a local inference can be fruitfully performed, generically allowing the window to terminate before syndrome consistency is achieved.

\emph{Gibbs sampling and passive decoding.} A complementary, ``passive'' approach to error correction arises from the connection between quantum codes and quantum statistical mechanics. In particular, it has been shown that qLDPC codes exhibiting linear confinement support passive protection of quantum information through local Gibbs-sampler dynamics at sufficiently low temperatures~\cite{Hong_2025}. In this setting, energy penalties associated with growing errors suppress tunneling between logical states, allowing quantum information to remain recoverable for long times. This is fundamentally distinct from our setting, which is the algorithmic setting of returning a correction given a syndrome. Importantly, Gibbs-sampling dynamics need not return the state exactly to the codespace---a final active decoding step is generically required. Our work instead focuses on identifying the conditions under which local inference can directly certify and produce reliable corrections.

\emph{Single shot decoders.} Single shot quantum error correction was introduced in~\cite{BombinSingleShot}. For linearly confined codes,~\cite{QuintavalleConfinement} showed a single-shot threshold using a global (inefficient) shadow decoder. Our result establishes an efficient, graph-local decoder for linearly confined codes retaining the single-shot guarantees. In particular,~\cite{fawziConstantOverheadQuantum2018} proved a variant of small-set-flip that is robust to measurement errors on quantum expander codes. Further, for good quantum Tanner codes,~\cite{GuSingleShot} shows adversarial and threshold single-shot guarantees for a mismatch decoder. Single-shot decoding has also been demonstrated for 3D subsystem codes~\cite{Kubica_2022}, and numerically for 4D hyperbolic codes~\cite{BreuckmannSingleShot} and higher-dimensional hypergraph products~\cite{HiggotSingleShot}. Parallel adversarial single-shot decoding of the almost-good qLTCs of~\cite{dinurExpansionHigherdimensionalCubical2025} was established in~\cite{nguyen2025quantumfaulttoleranceconstantspace}. Recently, confinement was also related to single-shot state preparation in~\cite{zhao2026single}. Our single shot analysis shows that the universal local inference decoder admits a controllable residual in terms of the measurement errors. When applied to codes with noisy bounded local descent---a stronger condition than linear confinement---the decoder is shown to be adversarially single shot, much like the $(\alpha,\beta)$-single-shot definition in~\cite{GuSingleShot}.

\subsection{Discussion}

This work is centered around the question: when is a quantum error-correcting code efficiently decodable? We developed a framework of universal local inference algorithms capable of efficiently decoding any qLDPC code family satisfying confinement. In doing so, we established a hierarchy of structural conditions including linear confinement and bounded local descent that control the decoding complexity solely through the energy landscape of the quantum code. We showed the universality of the local inference algorithm, as well as its single-shot robustness. As a result, we end up with a unification of the decoding landscape of ``good'' qLDPC codes.

Our results raise several further questions regarding the relation between energy landscapes and complexity of decoding. Firstly, is bounded local descent fundamental to worst-case efficient (adversarial) local decodability? Secondly, we started this work with the motivation of bridging empirical results with asymptotic guarantees. In that vein, can we prove the effectiveness of belief propagation as a subroutine in local inference for confined codes? The technology of sparse mappings further suggests a complementary approach to decoder design: rather than adapting the decoding algorithm to the algebraic structure of a code, one could aim to transform its decoding problem into a representation with a more favorable energy landscape. A natural question is whether every linearly confined quantum code admits a sparse mapping to a code satisfying bounded local descent. More broadly, what is the way to systematically optimize the representation of a quantum code to simplify its decoding problem?

Our results further suggest a separation between the problems of constructing quantum codes and designing their decoders. Rather than developing a specialized decoding algorithm for each new construction, one can seek to establish suitable energetic properties of the code, which in turn guarantee the performance of a universal decoding algorithm. In this vein, there is also a natural direction in going from phenomenological (our focus) to circuit-level noise models. In the circuit level model, performance of the quantum error correction protocol depends heavily on the specific syndrome extraction circuits used. One can then ask, are there optimal extraction circuits that exhibit an analogous form of bounded local descent?

\subsection{Acknowledgements}
SM and DA acknowledge support from the Brown Investigator Award, a program of the Brown Institute for Basic Sciences at the California Institute of Technology. SM acknowledges insightful discussions about single-shot error correction with Alex Kubica and Bailey Gu.

\emph{AI usage.} The decoding framework was developed by SM. Subsequently, AI models (particularly ChatGPT Astra) was used in the technical proof development and verification. Claude Opus 5.5 was used to assist with numerics, organize the \LaTeX{} code, check for errors and typos, and generate the \emph{Leitfaden} for this paper. Both ChatGPT and Claude were used in generating schematic figures and chain diagrams.

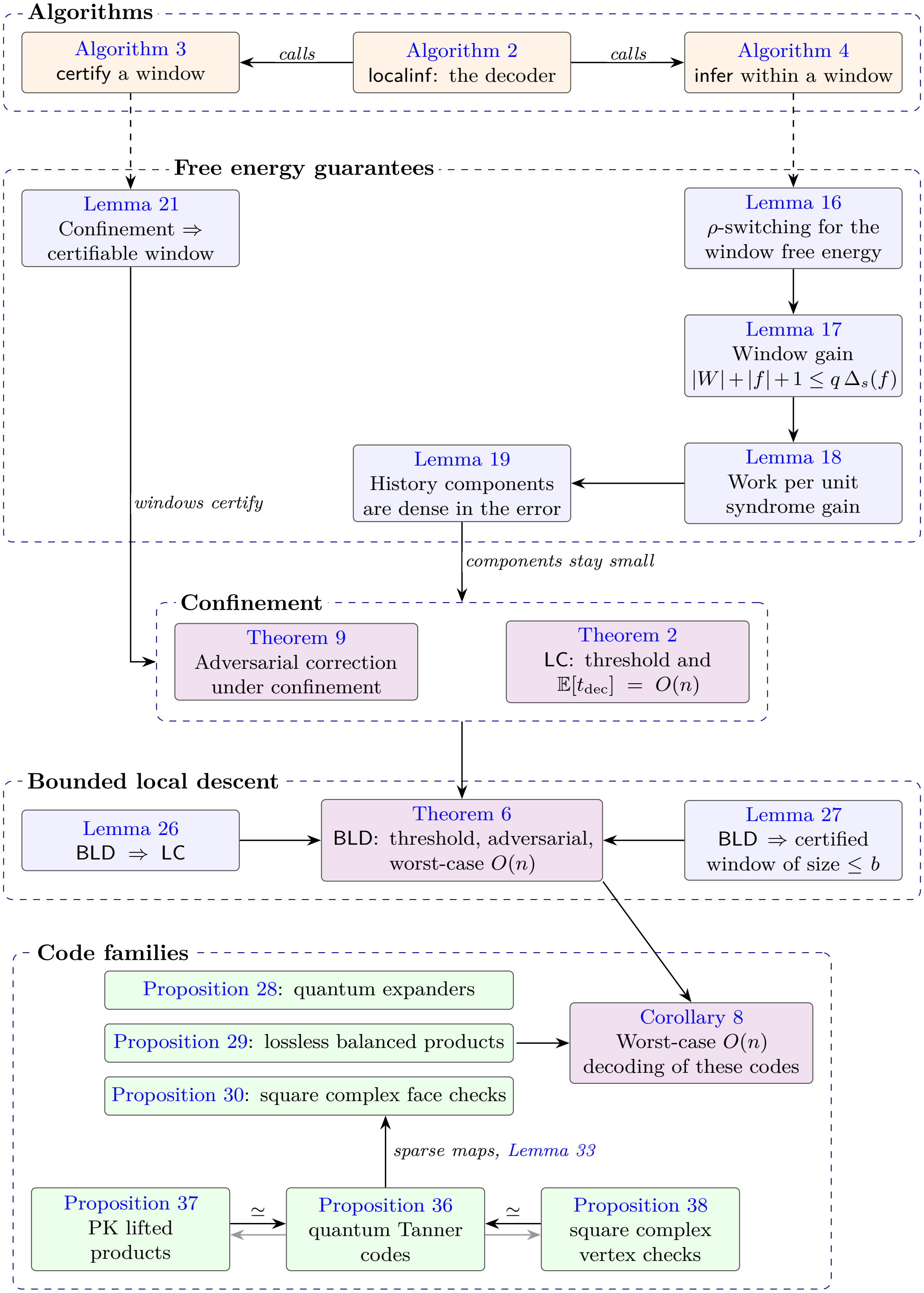
\begin{figure}[p]
\centering
\begin{tikzpicture}[
  font=\footnotesize,
  box/.style={draw=black!70, rounded corners=2pt, align=center, inner sep=3pt, text width=#1, minimum height=0.95cm},
  box/.default=3.2cm,
  alg/.style={box, fill=orange!10},
  lem/.style={box, fill=blue!6},
  thm/.style={box=3.6cm, fill=violet!12},
  code/.style={box=6.2cm, fill=green!8, minimum height=0.6cm},
  arr/.style={-{Stealth[length=2.2mm]}, semithick},
  darr/.style={arr, dashed},
  back/.style={arr, draw=black!40},
  scode/.style={box=2.9cm, fill=green!8, minimum height=1.3cm},
  grp/.style={draw=blue!55!black, dashed, rounded corners=4pt, inner sep=8pt},
  gtitle/.style={fill=white, inner sep=2pt, font=\small\bfseries, anchor=west},
  elab/.style={font=\scriptsize\itshape, fill=white, inner sep=1pt},
]
\node[alg] (A1) at (7,0)    {\cref{alg:localinf}\\ \procname{localinf}: the decoder};
\node[alg] (A2) at (1.8,0)  {\cref{alg:certify}\\ \procname{certify} a window};
\node[alg] (A3) at (12.2,0) {\cref{alg:infer}\\ \procname{infer} within a window};
\node[lem] (Lconf)  at (1.8,-2.6)  {\cref{lem:confinedcertify}\\ Confinement $\Rightarrow$ certifiable window};
\node[lem] (Lsw)    at (12.2,-2.6) {\cref{lem:windowFedecrease}\\ $\rho$-switching for the window free energy};
\node[lem] (Lgain)  at (12.2,-4.6) {\cref{lem:certifiedcorrection}\\ Window gain\\ $|W|+|f|+1\le q\,\Delta_s(f)$};
\node[lem] (Lwork)  at (12.2,-6.6) {\cref{lem:perunitsynwork}\\ Work per unit syndrome gain};
\node[lem] (Ldense) at (7,-6.6)    {\cref{lem:historyanalysis}\\ History components\\ are dense in the error};
\node[thm] (TADV) at (4.4,-9.4) {\cref{thm:ADV}\\ Adversarial correction under confinement};
\node[thm] (TLC)  at (9.6,-9.4) {\cref{thm:LC}\\ $\LC$: threshold and $\E[t_{\dec}]=O(n)$};
\node[lem] (LBLDLC) at (1.8,-12.2)  {\cref{lem:BLDLC}\\ $\BLD\Rightarrow\LC$};
\node[thm, text width=4.2cm] (TBLD)   at (7,-12.2)    {\cref{thm:BLD}\\ $\BLD$: threshold, adversarial,\\ worst-case $O(n)$};
\node[lem] (LBLDc)  at (12.2,-12.2) {\cref{lem:BLDcertify}\\ $\BLD\Rightarrow$ certified window of size $\le b$};
\node[code] (P1)    at (4.6,-14.55)   {\cref{prop:noisy-qe}: quantum expanders};
\node[code] (P2)    at (4.6,-15.38)   {\cref{prop:noisy_lh}: lossless balanced products};
\node[code] (P3)    at (4.6,-16.21)   {\cref{prop:noisy-square}: square complex face checks};
\node[scode] (PK)  at (1.8,-18.3)  {\cref{prop:pk-qt}\\ PK lifted\\ products};
\node[scode] (QT)  at (5.8,-18.3)  {\cref{prop:qt-square}\\ quantum Tanner\\ codes};
\node[scode] (SCv) at (9.8,-18.3)  {\cref{prop:sparse-families}\\ square complex\\ vertex checks};
\node[thm]  (Cor)   at (10.6,-15.38) {\cref{cor:applications}\\ Worst-case $O(n)$ decoding of these codes};
\node[fit=(P1)(P3), inner sep=1pt] (Gp) {};
\begin{scope}[on background layer]
  \node[grp, fit=(A1)(A2)(A3)] (Galg) {};
  \node[grp, fit=(Lconf)(Lsw)(Lgain)(Lwork)(Ldense)] (Glem) {};
  \node[grp, fit=(TADV)(TLC)] (Gthm) {};
  \node[grp, fit=(LBLDLC)(TBLD)(LBLDc)] (Gbld) {};
  \node[grp, fit=(P1)(PK)(SCv)(Cor)] (Gcode) {};
\end{scope}
\node[gtitle] at ($(Galg.north west)+(0.3,0)$)  {Algorithms};
\node[gtitle] at ($(Glem.north west)+(2.6,0)$)  {Free energy guarantees};
\node[gtitle] at ($(Gthm.north west)+(0.3,0)$)  {Confinement};
\node[gtitle] at ($(Gbld.north west)+(0.3,0)$)   {Bounded local descent};
\node[gtitle] at ($(Gcode.north west)+(0.3,0)$) {Code families};
\draw[arr]  (A1) -- node[elab, above] {calls} (A2);
\draw[arr]  (A1) -- node[elab, above] {calls} (A3);
\draw[darr] (A2) -- (Lconf);
\draw[darr] (A3) -- (Lsw);
\draw[arr]  (Lsw) -- (Lgain);
\draw[arr]  (Lgain) -- (Lwork);
\draw[arr]  (Lwork) -- (Ldense);
\draw[arr]  (Lconf.south) |- node[elab, pos=0.3, right] {windows certify} (Gthm.west);
\draw[arr]  (Ldense.south) -- node[elab, right] {components stay small} (Ldense.south |- Gthm.north);
\draw[arr]  (TBLD.north |- Gthm.south) -- (TBLD.north);
\draw[arr]  (LBLDLC) -- (TBLD);
\draw[arr]  (LBLDc) -- (TBLD);
\draw[arr]  (Gp.east) -- (Cor);
\draw[arr]  ([yshift=2.5pt]PK.east)   -- node[elab, above=2pt] {$\simeq$} ([yshift=2.5pt]QT.west);
\draw[back] ([yshift=-2.5pt]QT.west)  -- ([yshift=-2.5pt]PK.east);
\draw[arr]  ([yshift=2.5pt]SCv.west)  -- node[elab, above=2pt] {$\simeq$} ([yshift=2.5pt]QT.east);
\draw[back] ([yshift=-2.5pt]QT.east)  -- ([yshift=-2.5pt]SCv.west);
\draw[arr]  (QT.north) -- node[elab, right=2pt] {sparse maps, \cref{lem:sparsemap}} (QT.north |- P3.south);
\draw[arr]  (TBLD.south east) -- (Cor.north);
\end{tikzpicture}
\caption{A \emph{Leitfaden} (guide) of the manuscript.}
\label{fig:leitfaden}
\end{figure}

\section{Technical overview}\label{sec:techov}

We now describe the statistical-mechanical framework underlying our decoding algorithms. The central idea is to introduce Gibbs distributions to syndrome excitations, and use their free energies to guide the inference performed by the decoder. A summary of the overall architecture can be found in~\cref{fig:leitfaden}.

Before delving into the details, we distinguish our statistical-mechanical formulation from a line of work concerned with degeneracy-aware maximum-likelihood decoding, wherein partition functions encode the probabilities of distinct logical equivalence classes~\cite{dennisTopologicalQuantumMemory2002,Wang_2003,chubbStatisticalMechanicalModels2021a,kovalevSpinGlassReflection2014,BSV_MLD}. In contrast, the partition functions (free energies) considered here do not resolve individual logical classes. Rather than comparing their relative probabilities to achieve optimal decoding, we use free energies and local marginals to guide local corrections, with the objective of establishing efficient local decoding with rigorous guarantees on its complexity.

\subsection{Preliminaries}
\paragraph{CSS codes.} Consider a CSS quantum code specified by parity check matrices $H_X, H_Z$ satisfying $H_X H_Z^\top = 0$. We specialize to the case of $Z$-errors, denoting $H\equiv H_X\in\F_2^{m\times n}$ to be the parity check matrix. The $X$-checks are henceforth called ``parity checks'' forming our syndrome data, and $Z$-checks are called ``stabilizers.'' The syndrome weight $|He|$ measures the energy of the error, in the units of the number of violated checks. Write $\mathcal S:= \operatorname{row}(H_Z)$ to denote the space of stabilizer $Z$-errors, and denote the physically relevant size of an error, the \emph{reduced} weight 
\[
|e|_{\red} := \min_{z\in\mathcal S} |e+z|.
\]
Further we use $\red(e)$ to denote a minimum weight error with the same syndrome. The objective of decoding is to infer a correction $\hat e$ such that the residual $|e+\hat e|_{\red}$ is small (or zero in the case of perfect syndrome measurements).
Throughout, vectors over $\F_2$ are added modulo $2$, so that $\supp(e+f)=\supp(e)\mathbin{\triangle}\supp(f)$, and $|\cdot|$ denotes the Hamming weight.

\paragraph{Graphs and locality.} The parity check matrix $H$ can be described by the bipartite \emph{Tanner graph} $\cT=(\cC\cup \cV,\cE)$ over $\cC = [m]$, $\cV=[n]$ and $\{c,v\} \in \cE$ iff $[H]_{cv} = 1$. This code is $(\Delta_c,\Delta_v)$-LDPC if the degree of each qubit in $\cV$ is bounded by $\Delta_v$, and the check degree in $\cC$ is bounded by $\Delta_c$. We have an LDPC code if $\Delta_v, \Delta_c$ are $O(1)$ constants independent of the blocklength. We can also define the \emph{qubit graph} $\cG = (\cV, \cE_Q)$ where two qubits are connected iff they share a check in $\cT$. All notions of locality in this manuscript refer to locality on these graphs. A common mathematical operation that we will repeatedly perform is to take an error $e\in\F_2^\cV$, and decompose its support $E$ into connected components on the qubit graph, i.e., 
\[
E = J_1 \sqcup J_2 \sqcup J_3 \dots 
\]
where by definition, there are no checks common to two components. If there were, then they would be connected. 
\paragraph{Code families.} Our asymptotic statements are for code \emph{families}, where a family $\mathcal Q_i =(H_X^i, H_Z^i)$ is a sequence of codes with parameters $[[n_i,k_i,d_i]]$ with $n_i \to \infty$ as $i\to\infty$. For confinement up to a scale $T$, we denote the effective distance $d_*:=\min\{T,d-1\}$. All the threshold statements assume at least logarithmic distance, i.e., $d_{*,i} = \Omega(\log(n_i))$, and nonzero logical qubits, i.e., $k_i > 0$. A code family is said to be ``good'' if $k_i/n_i$ and $d_i/n_i$ are $\Theta(1)$.

\paragraph{Noise models.} In the presence of measurement errors, our phenomenological noise model provides the decoder with the syndrome
\[
s=He+y
\]
where $e\in\F_2^n$ is the data error and $y\in\F_2^m$ is the measurement error. Also, write $E=\supp(e)$ for the data faults and $Y=\supp(y)$ for the measurement faults. The fault model is $(p_d,p_m)$-bounded (or local stochastic~\cite{gottesmanFaultTolerantQuantumComputation2014,fawziConstantOverheadQuantum2018}) iff for all $A\subseteq \cV$ and $B\subseteq \cC$ we have, 
\[
\Pr\left(A\subseteq E,~ B\subseteq Y\right) \leq p_d^{|A|} p_m^{|B|}.
\]
Unless specified, we take $p_d=p_m=p$. If $p_m=0$, one operates in the ``code-capacity'' model with perfect syndrome measurements. Now, to begin our discussion, let us first work with code capacity and then return later to the noisy measurement setting.

\paragraph{Summary of notation.} \Cref{tab:notation} collects some notation for convenience. 
\begin{table}[!htbp]
\centering
\begin{notationtable*}
H\equiv H_X\in\F_2^{m\times n} & parity-check matrix ($X$-checks)  \\
\cS=\im H_Z^\top & stabilizer subspace \\
\cV=[n],\ \cC=[m] & qubits and parity checks of an $[[n,k,d]]$ code \\
\cT,\ \cG & Tanner graph (on $\cC \cup \cV$) and qubit graph (on $\cV$) \\
\cN(c) & qubits adjacent to the check $c$ in $\cT$ \\
\Delta_c,\ \Delta_v & maximum check and qubit degrees \\
|e|,\ E & Hamming weight and support $E=\supp(e)$ \\
|e|_{\red} & reduced weight $\min_{z\in\cS}|e+z|$ \\
\red(e) & a minimum-weight error with syndrome $He$ \\
\GE(s) & ground-state energy $\min\{|e|:He=s\}$ of a feasible syndrome \\
s=He+y & measured noisy syndrome  \\
p_d,\ p_m & data and measurement error rates \\
\hat e& correction returned by the decoder  \\  
r=e + \hat e & residual error \\ 
t_{\dec} & decoding time \\
\end{notationtable*}
\caption{Notation for codes, graphs, errors and noise.}
\label{tab:notation}
\end{table}

\subsection{Syndrome free energy and greedy inference} 
We start our technical discussion by analyzing a simple greedy inference algorithm (\cref{alg:locopt}) that has strong adversarial guarantees on generic qLDPC codes~(\cref{thm:greedy}).
\begin{algorithm}[b]
\caption{Greedy inference}\label{alg:locopt}
\begin{algorithmic}[1]
\Inputs parity check matrix $H$, syndrome $s_0$, prior parameter $\rho>\max\{1,\Delta_c-1\}$
\Outputs correction $e\in\Sigma(s_0)$
\State $e\gets 0$, \quad $s\gets s_0$
\While{$s\neq 0$}
    \State pick any active check $c\in\supp(s)$
    \State $v\gets\argmax_{w\in\cN(c)}\Pr(w|s)$ \Comment{posterior marginal at current $s$}
    \State $e\gets e+\1_v$, \quad $s\gets s^v$
\EndWhile
\State \Return $e$
\end{algorithmic}
\end{algorithm}

\paragraph{An ensemble of errors.} Assuming perfect syndrome measurements, given the syndrome $s$, we identify the space of consistent errors: 
\[
\Sigma(s) := \{e\in\F_2^\cV:He=s\}.
\]
Each error $e\in\Sigma(s)$ is equipped with a Gibbs weight $\rho^{-|e|}$ in terms of the parameter $\rho = (1-p_{\text{pr}})/p_{\text{pr}}$, where 
$p_{\text{pr}}$ is e.g., our i.i.d. prior on the errors. Here $p_{\text{pr}}$ is a decoder parameter, and need not have anything to do with the true error source. Given a syndrome $s\in \F_2^{\cC}$, define its \emph{partition function} as, 
\[
Z(s;\rho) := \sum_{e\in\Sigma(s)}\rho^{-|e|}.
\]
We can then measure a corresponding syndrome free energy relative to the null-syndrome:
\[
U(s) := -\log\frac{Z(s;\rho)}{Z(0;\rho)}.
\]
As a result $U$ measures the excess dimensionless free-energy associated with $s$, where $U(s)=0$ iff $s=0$. Moreover, $U(s) \geq 0$ (\cref{lem:pfbounded}). This free energy incorporates, roughly speaking, both the weights and multiplicity of the errors that give rise to the syndrome, and will be our guide to decode. 

\paragraph{Inference guided free-energy descent.} Within the ensemble $\Sigma(s)$, the probability that a qubit $v$ is in error is described by the posterior local marginal:
\[
\Pr(v|s) := \frac{1}{Z(s;\rho)} \sum_{\substack{e\in\Sigma(s) \\ e_v=1}} \rho^{-|e|}.
\]
One can precisely analyze how the syndrome free-energy changes under a local flip using the local marginal. Consider flipping $v$ to obtain the new syndrome $s^v = s+H\1_v$. We can show an exact relation to the free energy using $\Pr(v|s)$ (\cref{lem:ldpcswitching}):
\begin{equation}\label{eq:switchingidentitytechov}
    U(s^v) - U(s) = -\log\left[\rho \Pr(v|s)+ \frac{1-\Pr(v|s)}{\rho}\right].
\end{equation}
Consider an active check $c\in\supp(s)$: by definition, there must exist an active neighbor (\cref{prop:evidencebound}) with
\[
\Pr(v|s) \geq \frac{1}{\Delta_c}.
\]
For a sufficiently small choice of $p_{\text{pr}}$ (equivalently, a sufficiently large $\rho$), the switching identity~\cref{eq:switchingidentitytechov} guarantees that flipping this qubit lowers the free energy by a constant amount (\cref{lem:freeenergydescent}). 

The greedy inference algorithm therefore reaches the zero syndrome after a number of flips at most proportional to the weight of the initial error (\cref{lem:pfgsbound}). Since a zero-syndrome residual of weight less than the code distance is a stabilizer, this gives the mechanism underlying the adversarial correctness guarantee of~\cref{alg:locopt}, proved as~\cref{thm:greedy}. This in turn shows the power of inference. However, the posterior marginals computed here required global information. Next up, we show how to make this procedure local.

\begin{algorithm}[t]
\caption{Local inference decoder, \procname{localinf}$(H,s)$}\label{alg:localinf}
\begin{algorithmic}[1]
\Inputs parity check matrix $H$, syndrome $s$, window-size cutoff $R$
\Outputs correction $\hat{e}\in\F_2^{\cV}$ 
\Initialize $\hat{e}\gets 0$ 
\While{$s\neq 0$}
    \State pick an active check $c\in\supp(s)$
    \For{$r=1,\dots,R$} \Comment{grow windows around $c$}
        \State $\cW_r\gets\{W\subseteq\cV : |W|=r,\ W\text{ connected in }\cG,\ W\cap\cN_{\cT}(c)\neq\emptyset\}$
        \If{$\exists\,W\in\cW_r$ such that \procname{certify}$(s,c,W)=$ \textsf{certified}} \Comment{\cref{alg:certify}}
            \State fix such a $W$; \textbf{break}
        \EndIf
    \EndFor
    \If{no certifiable pair $(c,W)$ exists,}
        \State \Return $\hat e$  
    \EndIf
    \State $f\gets$ \procname{infer}$(s,c,W)$ \Comment{\cref{alg:infer}, runs until the window closes}
    \State $\hat{e}\gets \hat{e}+f$, \quad $s\gets s+Hf$
\EndWhile
\State \Return $\hat e$
\end{algorithmic}
\end{algorithm}

\subsection{Towards local inference}

\paragraph{A local Gibbs ensemble.} To ``localize'' the inference procedure, consider a set of qubits $W$ which is connected on the qubit graph around some active check $c$. We call these \emph{windows}. We would like to perform inference using information only in a vicinity of $W$. To do so, one approach is to have the window contain a consistent syndrome and solve it, somewhat in the spirit of union-find algorithms~\cite{delfosseUnionFindDecoderQuantum2021}. However, we can ask for something much weaker: to only satisfy the central check we started with. Our local ensemble is then:

\[
\cC(W,c) := \{f \in \F_2^{\cV}~:~ \supp(f) \subseteq W,~ [s+Hf]_c = 0\}.
\]
Here, we consider localized corrections which make energetic progress resolving the center check $c$, but need not resolve all the other active checks. The energy of each correction in this ensemble is defined to be
\[
\cE_s(f;q) := |f| + q|s+Hf|
\]
where $q>0$ is a reward parameter controlling the relative importance of dissipating energy and minimizing the correction weight. At $q=0$, this reduces to the usual energy, also considered in the greedy decoder. However, for $q>0$ this tilted energy provides importance to lowering the current syndrome weight, as we show below, and is crucial in our framework. Through this tilted energy, we obtain a \emph{tilted} Gibbs distribution on this window: 
\[
\mu_{W,c}(f) := \frac{\rho^{-\cE_s(f;q) }}{\cZ_{W,c}(s;q)},\quad f\in\cC(W,c),
\]
with the partition function, 
\[
\cZ_{W,c}(s;q) := \sum_{f\in\cC(W,c)} \rho^{-\cE_s(f;q) }.
\]

\begin{algorithm}[ht]
\caption{Window certification, \procname{certify}$(s,c,W)$}\label{alg:certify}
\begin{algorithmic}[1]
\Inputs syndrome $s$, active check $c\in\supp(s)$, candidate window $W\subseteq\cV$
\Outputs \textsf{certified} or \textsf{rejected}
\State $\cC(W,c)\gets\{f\in\F_2^{\cV} : \supp(f)\subseteq W,\ [s+Hf]_c=0\}$ \Comment{ensemble}
\State $\cZ_{W,c}(s;q)\gets\sum_{f\in\cC(W,c)}\rho^{-\cE_s(f;q)}$ \Comment{window partition function}
\State $\Phi(W,s)\gets-\log_\rho\big[\cZ_{W,c}(s;q)/2^{|W|}\big]$ \Comment{window free energy}
\If{$\Phi(W,s)\leq q|s|-|W|$} \Comment{free-energy certification}
    \State \Return \textsf{certified}
\Else
    \State \Return \textsf{rejected}
\EndIf
\end{algorithmic}
\end{algorithm}

\paragraph{Window certification.} To define the window certification procedure, we naturally consider the \emph{free-energy} of the window defined as: 
\[
\Phi(W,s) := -\log_\rho \left[\frac{\cZ_{W,c}(s;q)}{2^{|W|}}\right]
\]
One can show the following energy-entropy decomposition: 
\[
\Phi(W,s) = \langle \cE_s(f;q)\rangle_\mu + \frac{|W|\log 2 - S(\mu)}{\log \rho}
\]
where $S(\mu) := -\sum_f \mu_{W,c}(f)\log  \mu_{W,c}(f)$ is the Gibbs entropy and $\langle \cE_s(f;q)\rangle_\mu$ is the average energy. This free energy $\Phi$ will be critical in both the analysis and execution of the window certification.

We say that a window is certified if its free-energy advantage is at least extensive to its size. Concretely, we demand:
\[
\Phi(W,s) \leq q|s| - |W|.
\]
The interpretation is that, before committing to working inside a window, we wish to know if some configuration in the window has an advantage. The certification algorithm (\textsf{certify},~\cref{alg:certify}) evaluates this condition on candidate windows of increasing size. Once a window is certified, we proceed to the next task of converting this available free-energy into a correction local in the window. Additionally, note that $\Phi(W,s) - q|s|$ depends only on the checks incident to $W$; thus, certification is entirely graph local. 

\begin{algorithm}[t]
\caption{Local inference in a window, \procname{infer}$(s,c,W)$}\label{alg:infer}
\begin{algorithmic}[1]
\Inputs syndrome $s$, active check $c\in\supp(s)$, window $W\subseteq\cV$
\Outputs correction $f\in\F_2^{\cV}$ with $\supp(f)\subseteq W$
\Initialize $A\gets\emptyset$, \quad $P\gets\emptyset$ \Comment{qubits set to $1$ / pinned to $0$}
\Loop
    \State compute $\Phi(W,s)$ \Comment{on the current $W$ and $s$}
    \If{$s_c=0$ \textbf{and} $\Phi(W,s)\geq q|s|$}  
        \State \Return $f=\1_A$ 
    \EndIf
    \State pick an active check $c'\in\supp(s)$ with $\cN(c')\cap W\neq\emptyset$
    \State $v\gets\argmax_{u\in\cN(c')\cap W} \mu_{W,c}(u|s)$ \Comment{ties broken arbitrarily}
    \If{$\mu_{W,c}(v|s)>1/2$}
        \State $A\gets A\cup\{v\}$, \quad $s\gets s+H\1_v$ \Comment{flip $v$}
    \Else
        \State $P\gets P\cup\{v\}$ \Comment{pin $v$ to $0$}
    \EndIf
    \State $W\gets W\setminus\{v\}$
\EndLoop
\end{algorithmic}
\end{algorithm}

\paragraph{Inference within a window.} Having identified a certified window, we now aim to construct a local correction from its tilted Gibbs ensemble. In a similar fashion to the global greedy inference, we progressively fix the values of individual qubits using their local marginals under the tilted Gibbs distribution:
\[
\mu_{W,c}(v|s) := \Pr_{\mu}(f_v=1).
\]
At each step, we perform the following: select an active check touching the remaining window, choose the most likely neighbor, and fix its value to the more probable of zero and one (choosing zero at a tie). In the latter case, the qubit is flipped and the syndrome is updated. In either case, the qubit is removed from the remaining window. The reward parameter $q$ is held fixed throughout this inference procedure, at the value used to certify the original window. The idea of local pinning has also been empirically successful in some BP-based numerical results~\cite{montanari2019solvingconstraintsatisfactionproblems,yaoBeliefPropagationDecoding2024b}. 

This local flipping procedure decreases the free energy in a similar fashion to the greedy approach. To see this, consider a decision $f_v=a\in\{0,1\}$ made by~\cref{alg:infer}. Write the modified window $W'=W\setminus\{v\}$ and the updated syndrome $s'=s+aH\1_v$. We show that (\cref{lem:windowFedecrease}):
\[
\Phi(W',s') - \Phi(W,s) = -a-\log_\rho(2p_a),
\]
with $p_a = \mu_{W,c}(f_v=a|s)$. As a result, pinning a qubit to zero never increases the free energy while pinning it to one will decrease it by a constant amount. This inference procedure continues within the window until both of the following conditions are satisfied:
\begin{itemize}
    \item The central check is satisfied, i.e., $s_c=0$, and, 
    \item the remaining window has no advantage, $\Phi(W,s)\geq q|s|$.
\end{itemize}
When this happens, the correction $f\in\F_2^\cV$ is obtained by collecting all the one-pinned qubits; this happens after at most $|W|$ steps (\cref{prop:infer-terminates}).

\paragraph{Analysis of \cref{alg:infer}.} Let us now show the guarantees that~\cref{alg:infer} provides. Our central goal is to drive the syndrome eventually to zero without causing logical errors. To aid in this, let us define the notion of syndrome gain. For a candidate correction $f$, define its syndrome \emph{gain}: 
\[
\Delta_s(f) := |s| - |s+Hf|,
\]
measuring the amount of energy dissipated by the correction. Note that although the syndrome gain $\Delta_s$ is written as a difference of global weights, only checks incident to $W$ can contribute to the difference so it is locally accessible.

Starting from the window $W$ on the syndrome $s$, suppose the algorithm returned the correction $f$. We can show that (\cref{lem:certifiedcorrection}), 
\begin{equation}\label{eq:windowenergeticstechov}
    |W| +|f| +1 \leq q\Delta_s(f),
\end{equation}
relating the size of the window and correction to the energy decrease. To see this, note that certification required $\Phi\leq q|s|-|W|$, and since every one-flip lowered the free energy we got:
\[
\Phi' \leq \Phi -|f|.
\]
On the other hand, releasing a window requires $q|s+Hf| \leq \Phi'$. Combining these inequalities results in~\cref{eq:windowenergeticstechov}.

\paragraph{Analysis of~\cref{alg:localinf}.} Using the energetic guarantees of progress made in a single window~\cref{eq:windowenergeticstechov}, we can now analyze the dynamics of local inference. Let $\{(W_i,f_i)\}_i$ be the windows and subsequent corrections provided during the execution of the algorithm. The syndrome trajectory $s_0,s_1,s_2,\dots$ evolves starting from $s_0:=s$, with 
\[
s_{i} = s_{i-1}+Hf_i.
\]
Define $\delta_i := |s_{i-1}|-|s_i|$ to be the syndrome gain at round $i$. Then, we can show that each correction takes resources---in terms of window size and correction volume---proportional to syndrome gain (\cref{lem:perunitsynwork}), i.e.,
\begin{equation}\label{eq:perunitsynworktechov}
    \frac{|f_i|}{\delta_i} \leq \tau, \qquad \frac{|W_i|}{\delta_i} \leq \kappa,
\end{equation}
for some constants $\tau,\kappa$. One can interpret this as saying that each local correction produced a gain proportional to the local volume. Crucially, this enables us to analyze the \emph{error history} of the decoder: 
\begin{equation}\label{eq:historytechov}
    \cH := E\cup \bigcup_i W_i.
\end{equation}
Here, we show that every connected component $J$ (connected in the qubit graph) of the history \emph{must} be dense in the error (\cref{lem:historyanalysis}), i.e., 
\begin{equation}\label{eq:densehistorytechov}
    |J| \leq \Delta_v q |E\cap J|.
\end{equation}
All of the performance guarantees result from analyzing this fact, similar to previous works~\cite{fawziEfficientDecodingRandom2018,kovalevFaultToleranceQuantum2013}. 
\subsection{Confinement}
The energetic analysis of the decoding algorithms is independent of the underlying code structure. Now, what we aim to show is that confinement allows certifiable windows to be found, and thereafter controls the computational cost.

\paragraph{Confinement and window certification.} Given a nondecreasing function $F$, we say that a code has $(F,T)$-confinement (\cref{def:confinement}) if for every error $e$ with $1 \leq |e|_{\red} \leq T$ we have 
\[
|He| \geq F(|e|_{\red}).
\]
We can show that confinement supplies certifiable windows (\cref{lem:confinedcertify}). To see this, consider a stabilizer reduced error with weight $\leq T$, and decompose it into connected components on the qubit graph: 
\[
\supp(e) = W_1 \sqcup W_2 \sqcup \dots.
\]
Consider an active check $c$: it can only belong to one of the components since the distinct components do not share any checks by definition. Consider this component, say $W$ to be our window, then $\Delta_s(\1_W) = |H\1_W|$ since there are no other checks left in the window. Moreover, by confinement $\Delta_s(\1_W) = |H\1_W| \geq F(|W|)$. The energy of flipping all window qubits thus satisfies:
\begin{align*}
    \cE_s(\1_W;q) &:= |W| + q|s+H\1_W| \\ 
                    &=  |W| +q|s| - q\Delta_s(\1_W) \\ 
                    &\leq q|s|+|W|-qF(|W|).
\end{align*}
The free energy $\Phi(W,s)$ has a trivial upper bound,
\begin{align*}
    \Phi(W,s) &\leq \cE_s(\1_W;q) + |W|\log_\rho 2 \\ 
            &\leq q|s|+\left(|W|-qF(|W|)\right)+ |W|\log_\rho 2  
\end{align*}
Consequently, a reward parameter satisfying $q(W)\gtrsim |W|/F(|W|)$ ensures that $\Phi(W,s) \leq q|s| - |W|$, making the window pass certification. That is, a suitable reward function along with confinement guarantees that a certifiable window can be found. Thus, upon running~\cref{alg:localinf} in the noiseless case, one can halt if there is any check around which there are no certifiable windows up to the confinement scale. However, for noisy syndromes, this is not true, and one has to check for other possible certifiable windows before halting. 

\paragraph{Adversarial correctness under confinement.} The existence of certifiable windows, along with the analysis of the algorithms, allows us to show adversarial performance given confinement. Let us define the maximal reward:
\[
\bar q_T := \max_{1\leq |W|\leq T}q(W).
\]
By the analysis of the decoding history~\cref{eq:historytechov} in~\cref{lem:historyanalysis}, every connected component satisfies,
\[
|J|\leq \Delta_v\bar q_T |E\cap J|.
\]
As a result, if the initial error has weight $|e| \leq T/(\Delta_v\bar q_T)$ the connected components of the decoding history remain within the confinement scale throughout the execution of the algorithm. Thus, as long as there are syndrome excitations remaining, confinement guarantees that further windows can be certified. Since every completed window strictly decreases the syndrome weight, the algorithm eventually reaches the zero syndrome. Moreover, the residual error on each connected component of the history lies within the confinement scale and must therefore be a stabilizer.

In particular, for \emph{power-law} confinement $F(t)=\alpha t^\beta$ (satisfied e.g. by the 3D toric code in the loop sector and the 4D toric code in both sectors~\cite{dennisTopologicalQuantumMemory2002,QuintavalleConfinement,BombinSingleShot}), with $0<\beta\leq 1$ we show:

\begin{restatable}[Adversarial performance]{theorem}{thmADV}\label{thm:ADV}
    Given any $[[n,k,d]]$ qLDPC CSS code with $F(t) = \alpha t^\beta$ confinement, the local inference algorithm corrects up to $\Theta(T^\beta)$ adversarial errors.
\end{restatable}

\paragraph{Linear confinement.}
We now turn our focus to confinement with $F(t)=\alpha t$, i.e., \emph{linear confinement} denoted as $\LC(\alpha,T)$. Now, the reward $q(W)$ is constant across window sizes, so every connected component of the decoding history contains a constant density of actual errors (see~\cref{lem:historyanalysis}). Under sufficiently weak stochastic noise, such large components are exponentially unlikely. As long as the connected components of the history remain within the effective distance $d_* :=\min\{T,d-1\}$, the previous correctness arguments apply independently to each component. Consequently, the decoder admits a nonzero threshold with
\[
    \Pr(\mathrm{fail})\leq O(ne^{-\gamma d_*}),
    \qquad \mathbb{E}[t_{\mathrm{dec}}]=O(n),
\]
leading eventually to \cref{thm:LC}, with the expected running time bounded in~\cref{cl:noisylineartime}. Thus, linear confinement guarantees efficient decoding on average, even though individual windows need not be small.

\paragraph{Bounded local descent.}
As discussed, many qLDPC codes come equipped with further structure on the energy landscape, allowing for bounded size corrections. This lets us convert the average complexity of linear time performance into a worst-case one. Recall that a code has bounded local descent $\BLD(b,\eta,T)$ (\cref{def:bld}) if every nonzero syndrome $s=He$, with $0<|e|_{\mathrm{red}}\leq T$, admits a nonempty set $W$ satisfying
\[
    |W|\leq b,\qquad \Delta_s(\mathbf{1}_W)\geq\eta|W|.
\]
By the same energetic arguments for window certification, choosing $q \gtrsim 1/\eta$ ensures that a connected window of size at most $b$ can be certified around an active check (\cref{lem:BLDcertify}). Thus, for constant $b$, we can restrict the window search to constant size windows. By the fact that the code is qLDPC, there are at most $O(n)$ candidate windows, and each correction changes the status of at most $O(1)$ windows. Since every completed window decreases the syndrome weight, there are at most $O(n)$ of them, with each of them requiring $O(1)$ work in the inference part. This yields a worst case time complexity $t_{\dec}=O(n)$.

Moreover, bounded local descent implies linear confinement on scale $\Omega(d_*)$ (see~\cref{lem:BLDLC}). Combining these properties, the decoder achieves a nonzero threshold and corrects $\Theta(d_*)$ adversarial errors, now in worst-case $O(n)$ time~(\cref{thm:BLD}). We show some examples of codes satisfying $\BLD$ in \cref{tab:BLD}.

\paragraph{Robustness to measurement errors.}
An important feature of our formulation is that the correction energy $\cE_s(f;q)$, and hence the entire local inference procedure, remains well defined even when the measured syndrome is inconsistent with any data error.
Thus, the energetic guarantee~\cref{eq:windowenergeticstechov} continues to hold in the presence of measurement errors. What changes, crucially, is how we certify windows, since measurement errors can hide physical excitations.

To see this, consider the noisy syndrome $s=He+y$. Let $e_*$ be a minimum weight error in the class of the true error $e$, and consider decomposing its support into connected components on the qubit graph. Let $K$ be one of these components, and let $D_K:=\supp(H\1_K)\cap\supp(y)$ denote its syndrome excitations hidden by measurement errors. Under linear confinement, within the relevant confinement scale $T$, removing this component yields a syndrome gain
\[
    \Delta_s(\mathbf 1_K)
    = |H\mathbf 1_K|-2|D_K|
    \geq \alpha|K|-2|D_K|.
\]
Thus, unless a substantial fraction of its excitations are hidden, $K$ continues to provide a witness for certification. Here, it is the structural property of linear confinement that enables this robustness, as previously recognized in~\cite{QuintavalleConfinement}. Our algorithm takes that further and shows that one can retain that robustness efficiently.

At termination, when no further windows can be certified, every such residual component must therefore be accompanied by a proportionate number of measurement errors. By extending the analysis of the error history to include measurement faults (\cref{lem:historyanalysis}), we show that, with high probability, the residual components remain within the confinement scale and obtain (\cref{prop:deterministicguarantee})
\[
    |e+\hat e|_{\red}\leq\frac{4}{\alpha}|y|.
\]
This is the origin of our single-shot guarantee:
confinement prevents large residual errors from remaining energetically invisible to the decoder. Similarly, noisy bounded local descent (\cref{def:noisybld}) ensures that productive corrections of bounded size continue to exist whenever the residual data error overwhelms the measurement error (\cref{lem:BLDcertify}), thereby retaining the worst-case linear-time guarantee.

\paragraph{Applications to existing code families.}
The application of our framework to existing qLDPC code families proceeds along two routes, summarized in~\cref{tab:BLD}. For quantum expander codes, lossless balanced product codes, and the face-check sector of square complex codes, we directly establish noisy bounded local descent ($\BLD_*$; \cref{prop:noisy-qe,prop:noisy_lh,prop:noisy-square}), so that the decoding guarantees follow immediately from~\cref{thm:BLD}.

For the remaining families and CSS sectors, we construct sparse mappings (\cref{def:sparsemap}) to the face-check sector of square complex codes, via sparse chain homotopy equivalences (\cref{prop:qt-square,prop:pk-qt}), allowing us to transfer the decoding guarantees back to the original codes while preserving the single-shot property and worst-case linear-time complexity (\cref{lem:sparsemap,prop:sparse-families}). Together, these establish~\cref{cor:applications}.

\subsection{Numerical methods}
While our focus in this work is conceptual and theoretical, we note importantly that the local inference framework is very flexible in its approach, and can be easily adapted to various practical algorithms. To demonstrate this, we numerically simulate hypergraph products~\cite{TZ_HGP} of random $(5,10)$-biregular graphs with $|A|=50,100,\dots,300$~\cite{leverrierQuantumExpanderCodes2015}, i.e.\ $[[3125,625]]$ to $[[112500,22500]]$, the sizes studied in~\cite{grospellierNumericalStudyHypergraph2019a}. The smallest code has distance $d=6$, and we show distance upper bounds for larger codes. A comparison of a variant of the \textsf{localinf} implementation (see below) and \textsf{SSF} is shown in \cref{fig:overview}(c--d).

Since quantum expander codes satisfy bounded local descent, we focus only on the \textsf{infer} part of \textsf{localinf} at a fixed window scale: 

\begin{itemize}
    \item At each step an active check $c\in\mathrm{supp}(s)$ is drawn uniformly at random, and the window $W$ is taken to be the qubits of all checks within distance two of $c$.
    \item A bond-dimension two tensor network is created which has a hard constraint at the center $[s+Hf]_c=0$ and a soft factor of $\rho^{-q[s+Hf]_{c'}}$ for every other check. 
    \item Belief propagation for a constant number of message passing rounds is run on this local network. 
    \item The most likely qubit $v\in \cN(c)$ is flipped if $\mu_{W,c}(v|s)>1/2$.
    \item  A fresh window is then drawn around the next active check, with all messages recomputed from scratch.

\end{itemize}

Importantly, this approach does not suffer from the usual issues of belief propagation. Here, BP is only run on a local constant sized region to estimate marginals around the center check. As a result, there are no issues with hard nonconvergence of a global syndrome that plague typical BP decoders~\cite{poulinIterativeDecodingSparse2008,roffeDecodingQuantumLDPC2020a}.

A trial fails if the decoder halts with a nonzero syndrome, or if the residual $e+\hat{e}$ is a nontrivial logical operator. Each point is sampled until $100$ failures; points with fewer than $10$ failures are omitted, and error bars are $68\%$ Clopper--Pearson intervals.  

See the repository \repourl{} for finite-size numerical results on various code families of practical relevance, including Bivariate Bicycle~\cite{bravyiHighthresholdLowoverheadFaulttolerant2024b} and Mitten~\cite{bhardwajHighrateQLDPCProcessors2026} codes.

\section{Greedy inference}
Let us begin by first studying the ``greedy'' global procedure of~\cref{thm:greedy}. This serves as a good starting point into the statistical mechanical framework that we extensively use in this work. Given the parity check matrix $H \in \F_2^{m\times n}$ and a syndrome $s\in \F_2^m$, define the set of consistent errors:
\begin{equation}
    \Sigma(s) := \{e \in \Ftwo^n \mid He =s\}
\end{equation}
The syndrome is said to be feasible if this set is nonempty, and this will be assumed from now on (in this section). To a syndrome, we associate the following quantities:
\begin{enumerate}
    \item[(1)] The ground state energy, i.e., the weight of the minimum error in $\Sigma(s)$ 
    \begin{equation}
    \GE(s) := \min_{e\in \Sigma(s)} |e|
\end{equation}
    \item[(2)] The \emph{partition function} with base $\rho$,  
    \begin{equation}
    Z(s;\rho) := \sum_{e\in\Sigma(s)} \rho^{-|e|}
\end{equation}
    \item[(3)] The \emph{normalized} partition function, 
    \begin{equation}
    \Psi(s;\rho) := \frac{Z(s;\rho)}{Z(0;\rho)}
\end{equation}
where we normalize by the ``pure loop'' partition function of the all-zero syndrome.
    \item[(4)] The syndrome \emph{free-energy}, 
    \begin{equation}
       U(s) := -\log \Psi(s;\rho)
    \end{equation}
\end{enumerate}

For a given qubit $v\in \cV$, the posterior local marginal is, 
\[
\Pr(v|s) := \frac{1}{Z(s;\rho)} \sum_{\substack{e\in \Sigma(s) \\ E \ni v}} \rho^{-|e|}
\]
Throughout, a lowercase letter denotes a bitvector and the corresponding capital letter its support, e.g., $E := \supp(e)$. The notation of this section is summarized in \cref{tab:notation-greedy}.
\begin{table}[!htbp]
\centering
\begin{notationtable}
\Sigma(s) & set of syndrome consistent errors  & \\
\rho,\ p_{\mathrm{pr}} & prior parameter $\rho=(1-p_{\mathrm{pr}})/p_{\mathrm{pr}}$, for the decoder's prior $p_{\mathrm{pr}}$ & \\
Z(s;\rho) & syndrome partition function   & \\
\Psi(s;\rho) & normalized partition function $Z(s;\rho)/Z(0;\rho)$ \\
U(s) & syndrome free energy $-\log\Psi(s;\rho)$ & \cref{lem:pfgsbound} \\
\Pr(v|s) & posterior marginal of the qubit $v$ over $\Sigma(s)$ & \cref{lem:ldpcswitching} \\
\lambda_\rho,\ g_\rho,\ B_\rho & $\lambda_\rho=\rho^{-1}+(\rho-\rho^{-1})/\Delta_c$; free-energy drop $g_\rho=\log\lambda_\rho$ per greedy flip; $B_\rho=\log\rho/g_\rho$ & \cref{lem:freeenergydescent} \\
\end{notationtable}
\caption{Notation for greedy inference (\cref{alg:locopt}).}
\label{tab:notation-greedy}
\end{table}

\begin{proposition}\label{prop:evidencebound}
  Let $c \in \supp(s)$ be an active check with degree $d_c$ in the Tanner graph. Then, 
  \[
  \max_{v\in\cN(c)} \Pr(v|s) \ge 1/d_c
  \]
\end{proposition}
\begin{proof}
    Consider 
    \begin{align*}
        \sum_{v\in \cN(c)}\Pr(v|s) &= \frac{1}{Z(s;\rho)} \sum_{v\in \cN(c)}\sum_{\substack{f\in \Sigma(s) \\ F \ni v}} \rho^{-|f|} \\
        &= \frac{1}{Z(s;\rho)} \sum_{f\in \Sigma(s)} \deg_c(F) \rho^{-|f|} \\
        &\ge  \frac{1}{Z(s;\rho)} \sum_{f\in \Sigma(s)}  \rho^{-|f|}  \ge 1
    \end{align*}
where $\deg_c(F)$ is the number of neighbors of check $c$ contained in the chain $F$. If $\max_{v\in\cN(c)} \Pr(v|s) < 1/d_c$, then $\sum_{v\in \cN(c)}\Pr(v|s) < 1$, a contradiction.
\end{proof}
Thus, each active $c\in\supp(s)$ must have evidence $\geq 1/d_c$.

We now place some simple upper and lower bounds on the normalized syndrome partition function $\Psi(s;\rho)$ for a feasible syndrome $s$. First, we show $\Psi(s;\rho)\in (0,1]$. 
 \begin{lemma}\label{lem:pfbounded}
    For every binary matrix $H\in \Ftwo^{m \times n}$, every feasible syndrome $s\in \Ftwo^m$, and every $\rho > 1$, we have
    \[
    0 < \Psi(s;\rho) \leq 1
    \]
 \end{lemma}
\begin{proof}
    By feasibility, $Z(s;\rho) > 0$, and thus $\Psi(s;\rho) > 0$. Now, we have, on $\Ftwo^m$, 
    \begin{equation}
        \1[He = s] = \frac{1}{2^m}\sum_{u\in \Ftwo^m} (-1)^{u\cdot (He + s)}
    \end{equation}
    Thus, 
    \begin{align}
        Z(s;\rho) &:= \sum_{e\in \Ftwo^n} \1[He = s]\rho^{-|e|} \\ 
        &= \frac{1}{2^m }\sum_{u\in \Ftwo^m} (-1)^{u\cdot s} \sum_{e\in \Ftwo^n} \rho^{-|e|} (-1)^{u\cdot He} \\ 
        &= \frac{1}{2^m }\sum_{u\in \Ftwo^m} (-1)^{u\cdot s}  \prod_{v\in \cV} (1+\rho^{-1} (-1)^{(H^\top u)_v}) \\ 
        &\leq \frac{1}{2^m }\sum_{u\in \Ftwo^m}   \prod_{v\in \cV} (1+\rho^{-1}(-1)^{(H^\top u)_v}) \\ 
        &\leq Z(0;\rho)
    \end{align}
    where we noted the fact that, for $\rho > 1$, we have $1-\rho^{-1}, 1+\rho^{-1} > 0$.
\end{proof}
Now, we show that $\Psi(s;\rho) \geq \rho^{-\GE(s)}$, where we recall that $\GE(s)$ is the ground state energy associated to the syndrome.  

\begin{lemma}[Ground state bound]\label{lem:pfgsbound}
    For every feasible syndrome, 
    \[
    \rho^{-\GE(s)} \leq \Psi(s;\rho) \leq 1
    \]
\end{lemma}
\begin{proof}
    We choose an $e_*\in\Sigma(s)$ with $|e_*|=\GE(s)$. Now, $e \to e + e_*$ is a bijection between $\Sigma(s)$ and $\Sigma(0)$. We have, 
    \begin{align}
        Z(s;\rho) &=  \sum_{e\in \Sigma(0)} \rho^{-|e+e_*|} \\ 
        &=  \sum_{e\in \Sigma(0)} \rho^{-(\GE(s) + |e| - 2|E \cap E_*|)} \\ 
        &= \rho^{-\GE(s)} \sum_{e\in \Sigma(0)} \rho^{-|e| + 2|E \cap E_*|} \\ 
        &\ge \rho^{-\GE(s)} \sum_{e\in \Sigma(0)}  \rho^{-|e|} \\ 
        &\ge \rho^{-\GE(s)} Z(0;\rho)
    \end{align}
By \cref{lem:pfbounded} we already have $\Psi(s;\rho) \leq 1$, and we conclude, 
\[
    \rho^{-\GE(s)} \leq \Psi(s;\rho) \leq 1.
    \]
\end{proof}

\subsection{The switching identity}
We now study the effect of locally optimal flips on the syndrome partition function, and thereafter the free-energy. The key object controlling the change is the local qubit marginal conditioned on the syndrome, for some $v\in\cV$,
\[
\Pr(v|s) := \frac{1}{Z(s;\rho)}\sum_{\substack{f\in\Sigma(s) \\ F \ni v}} \rho^{-|f|}
\]

\begin{lemma}[Switching Lemma] \label{lem:ldpcswitching}
    Consider a Tanner graph $\cT = (\cV \cup \cC, \cE)$, specified by the parity check matrix $H$ and a feasible syndrome $s\in\F_2^m$. For any $v\in\cV$, let $s^v:= s+H\1_{v}$ denote the flipped syndrome. Then, we have that 
    \begin{equation}
        \frac{Z(s^v;\rho)}{Z(s;\rho)} = \rho^{-1} + (\rho - \rho^{-1})\Pr(v|s)
    \end{equation}
\end{lemma}
\begin{proof}
    For any $v\in\cV$, note that the map $f \mapsto f + \1_v$ is a bijection from $\Sigma(s)$ to $\Sigma(s^v)$. Now,
    \begin{align*}
        Z(s^v;\rho) &= \sum_{f\in\Sigma(s)} \rho^{-|f+\1_v|} \\
        &= \sum_{\substack{f\in\Sigma(s) \\ F\ni v}} \rho^{-|f+\1_v|} +  \sum_{\substack{f\in\Sigma(s) \\ F\not\ni v}} \rho^{-|f+\1_v|}\\
         &= \sum_{\substack{f\in\Sigma(s) \\ F\ni v}} \rho^{-(|f|-1)} +  \sum_{\substack{f\in\Sigma(s) \\ F\not\ni v}} \rho^{-(|f|+1)} \\
           &= \rho\sum_{\substack{f\in\Sigma(s) \\ F\ni v}} \rho^{-|f|} +  \rho^{-1}\sum_{\substack{f\in\Sigma(s) \\ F\not\ni v}} \rho^{-|f|}
    \end{align*}
    Whereas,
    \[
    Z(s;\rho) = \sum_{\substack{f\in\Sigma(s) \\ F\ni v}}\rho^{-|f|} + \sum_{\substack{f\in\Sigma(s) \\ F\not\ni v}}\rho^{-|f|} \qquad \Pr(v|s)\cdot   Z(s;\rho)  = \sum_{\substack{f\in\Sigma(s) \\ F \ni v}} \rho^{-|f|}
    \]
    Thus, 
    \begin{align*}
        Z(s^v;\rho) &= \rho\Pr(v|s) Z(s;\rho) + \rho^{-1}\left(Z(s;\rho) - \Pr(v|s) Z(s;\rho)\right) \\
        \implies \frac{Z(s^v;\rho) }{Z(s;\rho)} &= (\rho - \rho^{-1}) \Pr(v|s) + \rho^{-1}
    \end{align*}
\end{proof}

Recall that $\rho = (1-p_{\mathrm{pr}})/p_{\mathrm{pr}}$, where $p_{\mathrm{pr}}$ is the channel prior assumed by the decoder. We always work in a regime where $p_{\mathrm{pr}} < \min\{1/\Delta_c,1/2\}$, or equivalently, $\rho > \max\{1,\Delta_c -1\}$ where $\Delta_c$ is the max-degree of a check in the Tanner graph. We now define some constants: 
\begin{equation}
    \lambda_\rho := \rho^{-1} + \frac{\rho - \rho^{-1}}{\Delta_c} > 1, \qquad g_\rho := \log \lambda_\rho, \qquad B_\rho := \frac{\log\rho}{g_\rho}.
\end{equation}
As a consequence of \cref{lem:pfgsbound}, the syndrome free-energy $U(s) = -\log\Psi(s;\rho)$ satisfies,
\begin{equation}
    0 \leq U(s) \leq \log\rho\cdot \GE(s).
\end{equation}
In particular, the zero of the free-energy $U(s)=0$ is set such that only the trivial syndrome satisfies it.

We now make the simple observation regarding free-energy descent upon a local move: 
\begin{lemma}[Free-energy descent of locally optimal moves]\label{lem:freeenergydescent}
    Let $c\in\supp(s)$ be an active check of a feasible syndrome $s$. Choose a qubit: 
    \[
    v\in \argmax_{w\in\cN(c)} \Pr(w|s)
    \]
    Then, 
    \[
    U(s^v) \leq U(s) - g_\rho
    \]
\end{lemma}
\begin{proof}
    Pick the qubit $v$. By the evidence bound~\cref{prop:evidencebound}, $\Pr(v|s) \geq 1/\Delta_c$. Now, using the switching identity \cref{lem:ldpcswitching},
    \begin{align*}
        \frac{Z(s^v;\rho)}{Z(s;\rho)} &= \rho^{-1} + (\rho - \rho^{-1})\Pr(v|s) \\
        &\geq \rho^{-1} + (\rho - \rho^{-1})\frac{1}{\Delta_c} \\
        &\geq \lambda_\rho > 1
    \end{align*}
    Using the definition of the syndrome free-energy, 
    \begin{align*}
        U(s^v) - U(s) &= \log\frac{Z(s;\rho)}{Z(s^v;\rho)} \\
        &\leq -\log\lambda_\rho \\
         &= -g_\rho
    \end{align*}
\end{proof}
Iterating \cref{lem:freeenergydescent} until the syndrome is cleared gives the greedy decoder of \cref{thm:greedy}, which we call \emph{locally optimal flipping} (\cref{alg:locopt}).

\begin{proof}[Proof of \cref{thm:greedy}]
Let $e_0$ be the true error with syndrome $s_0$, and run \cref{alg:locopt}. Denote by $v_k$ the qubit flipped at iteration $k$ and by $s_k:=s_{k-1}^{v_k}$ the resulting syndrome. The syndrome trajectory is $s_0,s_1,\dots$.

Firstly, the algorithm must terminate: by \cref{lem:freeenergydescent} every flip lowers the free energy by at least $g_\rho$, while $U\geq 0$ and $U(s_0)\leq\log\rho\cdot\GE(s_0)$ by \cref{lem:pfgsbound}. Hence
\[
0\leq U(s_k)\leq U(s_0)-k\,g_\rho\leq \log\rho\cdot\GE(s_0)-k\,g_\rho,
\]
so the decoder stops at $s_k=0$ after $k\leq B_\rho\,\GE(s_0)$ flips.

The net returned correction is 
\[
e:=\sum_{i=1}^{k}\1_{v_i}
\]
and both $e_0,e$ are in $\Sigma(s_0)$. Thus,
\[
|e|\leq k\leq B_\rho\,\GE(s_0)\leq B_\rho\,|e_0|.
\]
Here note that $\GE(s_0)\leq|e|\leq k\leq U(s_0)/g_\rho$ also gives the free-energy sandwich:
\[
g_\rho\GE(s)\leq U(s)\leq\log\rho\cdot\GE(s)
\]
for every feasible $s$.

Now, the residual $e+e_0$ has trivial syndrome and weight $|e+e_0|\leq(1+B_\rho)|e_0|$. If $|e_0|<d/(1+B_\rho)$, it has weight below $d$ and is therefore a stabilizer, so decoding succeeds. As $B_\rho=\log\rho/\log\lambda_\rho$ depends only on $\rho$ and $\Delta_c$, all adversarial errors of weight $<d/(1+B_\rho)=\Theta(d)$ are corrected.
\end{proof}

\section{Local inference}
We now discuss the ``local'' statistical mechanical formulation that underlies our main algorithmic framework. The locality here is in terms of \emph{windows} $W$, which are connected sets on the qubit graph. For a window $W$ around an active check $c$, recall the candidate set 
\[
\cC(W,c) := \{f \in \F_2^{\cV}~:~ \supp(f) \subseteq W,~ [s+Hf]_c = 0\}
\]
which imposes a hard constraint only on the center check of the window. Now, we have for a correction $f\in\cC(W,c)$ the energy $\cE_s(f;q)=|f|+q|s+Hf|$ with reward parameter $q$, resulting in the tilted Gibbs distribution:
\[
\mu_{W,c}(f)=\frac{\rho^{-\cE_s(f;q)}}{\cZ_{W,c}(s;q)},\qquad \cZ_{W,c}(s;q)=\sum_{f\in\cC(W,c)}\rho^{-\cE_s(f;q)},\qquad f\in\cC(W,c).
\]
Its single-qubit marginals, used in~\cref{alg:infer}, are
\[
\mu_{W,c}(v|s) := \mu_{W,c}(f_v=1).
\]
The window free energy is
\[
\Phi(W,s) := -\log_\rho\left[\frac{\cZ_{W,c}(s;q)}{2^{|W|}}\right] = -\log_\rho\cZ_{W,c}(s;q)+|W|\log_\rho 2.
\]

Recall how the free energy is used algorithmically:
\begin{enumerate}
    \item[1.] A window is certified if the free-energy is low enough, $\Phi(W,s) \leq q|s| - |W|$.
    \item[2.] A window is completed/released if the center check is satisfied, $s_c=0$, and $\Phi(W,s)\geq q|s|$.
\end{enumerate}
Moreover, since $|s+Hf|=|s|-\Delta_s(f)$, the energy can be written as:
\begin{equation}\label{eq:energy-gain}
\cE_s(f;q)=q|s|+|f|-q\Delta_s(f),
\end{equation}
so $\Phi(W,s)-q|s|$ depends only on the restriction of $s$ to the checks incident to $W$. Keeping a single term of $\cZ_{W,c}(s;q)$ gives, for every $f\in\cC(W,c)$, the bound
\begin{equation}\label{eq:phi-single}
\Phi(W,s)\leq\cE_s(f;q)+|W|\log_\rho 2.
\end{equation}
The notation of this section is summarized in \cref{tab:notation-localinf}.
\begin{table}[!htbp]
\centering
\begin{notationtable}
W,\ c & Connected window and center check & \\
\cC(W,c) & Support of local Gibbs ensemble & \\
q,\ q(W) & reward parameter & \\
\cE_s(f;q) & tilted energy   & \cref{eq:energy-gain} \\
\mu_{W,c},\ \cZ_{W,c}(s;q) & tilted Gibbs distribution and partition function & \\
\mu_{W,c}(v|s) & window local marginal  & \cref{lem:windowFedecrease} \\
\Phi(W,s) & window free energy  & \cref{alg:certify} \\
\Delta_s(f) & syndrome gain $|s|-|s+Hf|$ & \cref{lem:certifiedcorrection} \\
(W_i,\delta_i,f_i) & round $i$ window, correction, and syndrome gain   & \\
R,\ \bar q_R & window-size cutoff; largest reward   & \\
\tau_R,\ \kappa_R & bounds on $|f_i|/\delta_i$ and $|W_i|/\delta_i$ & \cref{lem:perunitsynwork} \\
\cH,\ \cH^+ & error history $E\cup\bigcup_i W_i$; augmented by the support of $\red(e+\hat e)$ & \cref{lem:historyanalysis} \\
\end{notationtable}
\caption{Notation for local inference (\cref{alg:localinf,alg:certify,alg:infer}).}
\label{tab:notation-localinf}
\end{table}

\subsection{Analysis of \texorpdfstring{\cref{alg:infer}}{window inference}}

We begin our analysis by establishing properties of the \textsf{infer} algorithm.

\begin{proposition}\label{prop:infer-terminates}
    At every stage in \cref{alg:infer}, the candidate set of errors is nonempty.
    \begin{enumerate}
        \item If the window $W$ is not released, at least one active check touches $W$. 
        \item $W$ is released after at most $|W|$ pinnings, with the output satisfying $|f| \geq 1$ and $[Hf]_c=1$
    \end{enumerate}
\end{proposition}
\begin{proof}
    At the beginning of \cref{alg:infer}, $c$ is an active check touching $W = W_*$ by definition. Any singleton $h = \1_{\{v\}}$ with $v\in \cN(c) \cap W_*$ clears it, as a result the candidate set of errors is nonempty, $\cC(W,c) \neq \emptyset$. We proceed inductively: each pinning decision retains half the probability mass, and thus a branch containing at least one feasible vector. 

    Suppose that no active check touches $W$ at a stage with $|W|=r$; then we can show that {$\Phi(W,s)\geq q|s|$} and the window must terminate. To see this, since no active check touches $W$, note that $\Delta_s(f) = |s| - |s+Hf| = -|Hf|$, and thus
    \[
    \cE_s(f;q) = q|s|+|f|+q|Hf| \geq q|s|+|f|
    \]  
    by~\cref{eq:energy-gain}. Now, 
    \[
    \cZ_{W,c}(s;q) \leq \rho^{-q|s|}\sum_{\supp(f)\subseteq W} \rho^{-|f|} =\rho^{-q|s|}(1+\rho^{-1})^r \leq \rho^{-q|s|}2^r,
    \]
    that is, $\Phi(W,s)\geq q|s|$. If no active check touches $W$, we have $s_c=0$, and the release test holds. 

    Moreover, each pinning step removes one qubit, and the empty window must satisfy the release test. Thus, starting with the window $W$ there can be at most $|W|$ pins. Moreover, the center check $c$ was initially active but inactive at the end, implying $[Hf]_c=1$ for the correction $f$. This is only possible when $|f| \geq 1$.

\end{proof}

Now, we proceed to show a switching identity much like the greedy inference case. However, here we work locally in the chosen window. 

\begin{lemma}[$\rho$-switching identity]\label{lem:windowFedecrease}
    Let $\mu = \mu_{W,c}(v|s)$ be the conditional probability of a chosen bit in \cref{alg:infer} and let $\Phi_v$ be the free energy after pinning $v\in W$. Then,
    \begin{enumerate}
        \item At a zero pin, 
        \[
        \Phi_v - \Phi =-\log_\rho(2(1-\mu)) \leq 0 
        \]
        \item At a one pin, 
        \[
        \Phi_v-\Phi = -1-\log_\rho(2\mu) <-1
        \]
    \end{enumerate}
\end{lemma}

\begin{proof}
Let $v\in W$ be the qubit selected to pin and let $W_v := W \setminus\{v\}$. Let $\cZ:=\cZ_{W,c}(s;q)$ and let $\cZ_v$ be the partition function after pinning. 

First consider $\mu \leq 1/2$ and thus a zero pin. Now, recall that, 
\[
\mu := \frac{1}{\cZ} \sum_{\substack{f\in \cC(W,c) \\ f_v=1}} {\rho^{-\cE_s(f;q)}}.
\]
As a result,
\[
\cZ_v = \sum_{\substack{f\in\cC(W,c) \\ f_v=0}} {\rho^{-\cE_s(f;q)}} = (1-\mu)\cZ
\]
Now, since the syndrome is unchanged and $|W_v| = |W|-1$
\begin{align*}
    \Phi_v - \Phi &= -\log_\rho\frac{\cZ_v}{\cZ} - \log_\rho(2) \\ 
    &= -\log_\rho(1-\mu) - \log_\rho(2) \\ 
    &= -\log_\rho[2(1-\mu)] \leq 0. 
\end{align*}
Similarly now consider the pinning to one, where $\mu > 1/2$. Every candidate $f\in\cC(W,c)$ with $f_v=1$ can be written as $f = \1_v + h$, where $\supp(h)\subseteq W_v$ and $h$ clears $c$ at the syndrome $s_v := s+H\1_v$. Thus,
\[
|f| = 1 + |h|, \qquad s + Hf = s_v + Hh.
\]
The energy obeys, 
\[
   \cE_s(f;q) = 1+|h|+q|s_v+Hh| = 1+\cE_{s_v}(h;q).
\]
We can thus relate the two partition functions by

\[
    \mu \cZ = \sum_{h\in\cC(W_v,c)}\rho^{-1-\cE_{s_v}(h;q)} = \rho^{-1}\cZ_v,\qquad \cZ_v=\cZ_{W_v,c}(s_v;q),
\]
where $\cC(W_v,c)$ is taken at the syndrome $s_v$.

Now,

\begin{align*}
    \Phi_v - \Phi &= -\log_\rho\frac{\cZ_v}{\cZ} - \log_\rho(2) 
    = -\log_\rho(\rho\mu) - \log_\rho(2) \\ 
    &= -1 - \log_\rho(2\mu) < -1.
\end{align*}

\end{proof}
Throughout, the reward $q=q(W)$ used to certify a window is a positive integer, as for all reward schedules used below. We end this subsection by establishing the main energetic property of \cref{alg:infer}: it provides a gain controlled by both the window size and correction size. 
\begin{lemma}\label{lem:certifiedcorrection}
    \cref{alg:infer} ends with clearing the center check $c$, and returning a correction $f$ satisfying,
    \[
    |W| + |f| + 1 \leq q(W)\cdot \Delta_s(f)
    \]
\end{lemma}
\begin{proof}
    At the beginning, let $k = |W|$. We begin with a certified window, whose free energy satisfies, by~\cref{alg:certify},
    \[
    \Phi \leq  q|s_*| - k.
    \] 
    By \cref{lem:windowFedecrease}, every zero-pin never increases the free-energy, and every one-pin causes it to decrease by more than $1$. As a result, for an accumulated correction $f$, 
    \[
    \Phi'  \leq q|s_*| - k - |f|.
    \]
    This inequality is strict, since $|f|\geq1$ by~\cref{prop:infer-terminates} and each one-pin decreases $\Phi$ by more than $1$. On the other hand, release of the window gives:
    \[
    \Phi' \geq q|s'|
    \]
    Combining these two inequalities,
    \[
    q|s'| \leq \Phi' \leq q|s_*| - k - |f|
    \]
    we obtain $q(|s_*| - |s'|) > k+|f|$. By definition of the correction $f$, $\Delta_s(f) = |s_*| - |s'|$. Since $q$ and $\Delta_s(f)$ are integers, the strict inequality improves by one. As a result,
    \[
    k + |f| + 1 \leq q\cdot \Delta_s(f).
    \]
\end{proof}
\subsection{Analysis of \texorpdfstring{\cref{alg:localinf}}{the local inference decoder}}
We are now ready to analyze the trajectory of \cref{alg:localinf}. Let $W_1,W_2,\dots$ be the windows selected in the algorithm, and $f_1, f_2, \dots $ the corresponding corrections, determining the trajectory $\{(W_i,f_i)\}_i$. Define the cumulative error: 
\[
z_i := \sum_{j<i}f_j
\]
Thus, round $i$ starts with syndrome $s_{i-1} = s + H z_i$ and ends with $s_{i} = s_{i-1}+Hf_i$. The syndrome gain in each round is $\delta_i = |s_{i-1}|-|s_i|$.

Let, 
\[
\bar{q}_R := \max_{1 \leq k\leq R} q(k)
\]
and define coefficients,
\[
\tau_R := \frac{\bar{q}_R}{2}, \qquad \kappa_R := \left(\bar{q}_R -\frac{1}{\Delta_v}\right).
\]
\begin{lemma}\label{lem:perunitsynwork}
    Per unit syndrome gain, the cost of each correction and size of the window are bounded as:
    \[
    \frac{|f_i|}{\delta_i} \leq \tau_R, \qquad \frac{|W_i|}{\delta_i} \leq \kappa_R.
    \]
    Moreover, for the prefix $\{W_i,f_i\}_i$, 
    \[
        \sum_i(|W_i| + |f_i| + 1) \leq \bar{q}_R(|s_0| - |s_{\text{end}}|)
    \]
\end{lemma}
\begin{proof}
    Since $\supp(f_i) \subseteq W_i$, we have $|f_i| \leq k_i := |W_i|$. Now, \cref{lem:certifiedcorrection} tells us that,
    \begin{align*}
        k_i + |f_i| + 1 &\leq q_i \delta_i \\ 
        2|f_i| +1 &\leq  q_i \delta_i \\ 
        2|f_i| &\leq q_i \delta_i \\ 
        \implies |f_i| &\leq \tau_R \delta_i.
    \end{align*}
    Now, by the $(\Delta_c,\Delta_v)$ LDPC property, we have $\delta_i \leq \Delta_v|f_i|$ implying $|f_i| \geq \delta_i / \Delta_v$. Thus, 
    \begin{align*}
        k_i &\leq q_i\delta_i - |f_i| - 1 \\ 
            &\leq \left(q_i - \frac{1}{\Delta_v}\right)\delta_i - 1 \\ 
            &\leq \underbrace{\left(\bar{q}_R - \frac{1}{\Delta_v}\right)}_{\kappa_R}\delta_i
    \end{align*}
    Lastly, summing the window gain inequality:
    \begin{align*}
        \sum_i(|W_i| + |f_i| + 1) &\leq \sum_i q_i\delta_i \\ 
                &\leq \bar{q}_R \sum_i \delta_i \\ 
                &\leq \bar{q}_R(|s_0| - |s_{\text{end}}|)
    \end{align*}
    wherein the summation telescoped.
\end{proof}

Assign every nonempty check $c$ to some fixed incident qubit $v(c)$ to bookkeep measurement errors, as in~\cite{fawziConstantOverheadQuantum2018}; the history analysis below follows the cluster arguments of~\cite{kovalevFaultToleranceQuantum2013,fawziEfficientDecodingRandom2018}. Define, 
\[
P := \underbrace{E}_{\text{data error}} \cup \underbrace{\{v(c)~:~y_c=1\}}_{\text{measurement error}}.
\]
We can now analyze the \emph{history} of the prefix: 
\[
\cH := \underbrace{P}_{\text{error locations}} \cup \underbrace{\bigcup_i W_i }_{\text{decoder corrections}}
\]
where $E = \supp(e)$ is the true data error support. Here, only certified windows are included. Without any measurement errors ($y=0$) the history is simply,
\[
\cH := E \cup \bigcup_i W_i 
\]
Let $r=e + \sum_i f_i$ be the residual, and choose a minimum weight error $u$ with $Hu=Hr$. Let the augmented history be, 
\[
\cH^+ := \cH \cup \supp(u).
\]
\begin{lemma}\label{lem:historyanalysis}
    Every connected component $J$ of the history satisfies, 
    \[
    |J|\leq \Delta_v \bar{q}_R |P\cap J|.
    \]
    Every connected component $J^+$ of the augmented history satisfies, 
    \[
    |J^+| \leq 2\Delta_v \bar{q}_R |P\cap J^+|.
    \]
\end{lemma}
\begin{proof}
    Let $J$ be a connected component of $\cH$, and let us decompose the residual error $r$ supported on $J$, $r_J$. To do so, note that since the windows $W_i$ are connected in the qubit graph, every window is either contained in $J$ or outside it. Thus,
    \[
    r_J = \1_{E\cap J} + \sum_{i: W_i \subseteq J} f_i.
    \]
    Similarly, let $y_J$ denote the restriction of the measurement error $y$ to the checks incident to $J$ (and zero elsewhere).
    By construction of the qubit graph $\cG$, no check can be incident to two distinct components of $\cH$. As a result, syndrome contributions from distinct history components must have disjoint support and the syndrome gains of windows contained in $J$ telescope independently of the other components. If the syndrome gain in $W_i$ was $\delta_i$, we have, 
    \begin{align*}
        \sum_{i:W_i \subseteq J} \delta_i &= |H\1_{E\cap J} + y_J| - |H r_J + y_J| \\ 
        &\leq |H\1_{E\cap J} + y_J| \leq |P\cap J| \Delta_v.
    \end{align*}
    Now,
    \begin{align*}
        |J| &\leq |P\cap J| + \sum_{i:W_i \subseteq J}|W_i| \\ 
        &\leq |P\cap J| + \kappa_R \sum_{i:W_i \subseteq J} \delta_i \\ 
        &\leq |P\cap J|\left(1 + \Delta_v \kappa_R\right) \\ 
        &\leq |P\cap J|\left(1 + \Delta_v \left[\bar{q}_R - \frac{1}{\Delta_v}\right]\right) \\ 
        &\leq \Delta_v\bar{q}_R |P\cap J|.
    \end{align*}
    where we used \cref{lem:perunitsynwork}.

    Now, let us consider a connected component $J^+$ of the augmented history $\cH^+$. Again, let $u_{J^+}$ and $r_{J^+}$ denote the restriction of $u$ and $r$ to $J^+$, respectively. By definition of $u$, 
    \[
    H u_{J^+} = H r_{J^+}.
    \]
    By minimality of $u$: $|u_{J^+}| \leq |r_{J^+}|$. Since $\supp(r) \subseteq \cH$, 
    \[
    |u_{J^+}| \leq |r_{J^+}| \leq |\cH \cap J^+|.
    \]
    Now express $\cH \cap J^+$ as a union of connected components in $\cH$ and apply the previous part of the lemma: 
    \[
    |\cH \cap J^+| \leq \Delta_v \bar{q}_R |P\cap J^+|.
    \]
    Thus, 
    \begin{align*}
        |J^+| &\leq |\cH \cap J^+| + |u_{J^+}| \\ 
            &\leq 2|\cH \cap J^+| \\ 
             &\leq 2\Delta_v \bar{q}_R |P\cap J^+|.
    \end{align*}
\end{proof}

\section{Confined quantum codes}
\begin{definition}[Confinement]\label{def:confinement}
    A code has $(F,T)$-confinement for $T\geq 1$ and $F:[T]\to(0,\infty)$ nondecreasing, if 
    \[
    1 \leq |e|_{\red} \leq T \implies |He| \geq F(|e|_{\red}).
    \]
    If $F(t)=\alpha t$, we denote this as $\LC(\alpha,T)$.
\end{definition}
Set $a_\rho := 2 + \log_\rho 2$ and, 
\[
q(W) := \max\left\{q_0, \left\lceil \frac{a_\rho|W|}{F(|W|)}\right\rceil\right\}.
\]
Here $q_0\in\mathbb N$ is a fixed baseline reward, so $q(W)$ is a positive integer. The notation for the structural conditions of this section is summarized in \cref{tab:notation-structural}.
\begin{table}[!htbp]
\centering
\begin{notationtable}
(F,T)\text{-confinement} & $|He|\geq F(|e|_{\red})$ whenever $1\leq|e|_{\red}\leq T$ & \cref{def:confinement} \\
\LC(\alpha,T) & linear confinement, $F(t)=\alpha t$ & \cref{def:confinement} \\
F(t)=\alpha t^\beta & power-law confinement, $0<\beta\leq 1$ & \cref{thm:ADV} \\
d_* & effective distance $\min\{T,d-1\}$ & \\
\BLD(b,\eta,T) & bounded local descent: some $1\leq|W|\leq b$ has $\Delta_{He}(\1_W)\geq\eta|W|$ & \cref{def:bld} \\
D & syndromes hidden by measurement errors, $D\subseteq\supp(He)$ & \\
\BLD_*(b,\eta,c_*,T) & noisy $\BLD$, for $\Delta_{He+\1_D}$ whenever $|e|_{\red}>c_*|D|$ & \cref{def:noisybld} \\
\end{notationtable}
\caption{Notation for the structural conditions on the energy landscape.}
\label{tab:notation-structural}
\end{table}
\begin{lemma}\label{lem:confinedcertify}
    For an $(F,T)$-confined code, let $t\neq 0$ be a feasible syndrome with $\supp(t) \subseteq \supp(s)$, and $\GE(t)\leq T$. Then, for every $c\in \supp(t)$ there exists a connected set $W$ of size at most $\GE(t)$ such that
    \begin{enumerate}
        \item[1.] $c\in \supp(H\1_{W}) \subseteq \supp(t)$ 
        \item[2.] $\Delta_s(\1_{W}) = |H\1_{W}| \geq F(|W|)$. 
    \end{enumerate}
    As a result, the window $W$ passes certification.
\end{lemma}
\begin{proof}
    Choose a minimum weight string $x$ such that $Hx = t$ and $|x| = \GE(t)$. Decompose $X =\supp(x)$ into disjoint connected components (on $\cG$):
    \[
    X = X_1 \sqcup X_2 \sqcup \dots
    \]
Since $X_i$ are disjoint on $\cG$, no two distinct components have checks in common. Without loss of generality, assume $c\in\cN(X_1)$. Note that $|\1_{X_1}|_{\red} = |X_1|$, as if not, one could replace $X_1$ by a smaller stabilizer-equivalent set of qubits, contradicting the fact that $|x| = \GE(t)$. Since $|X_1| \leq |X| \leq \GE(t)$, confinement implies $\Delta_s(\1_{X_1}) \equiv |H\1_{X_1}| \geq F(|X_1|)$. Now, with $q=q(X_1)$ and~\cref{eq:energy-gain},
\begin{align*}
   {q|s|-\cE_s(\1_{X_1};q)} &= q(X_1) \Delta_s(\1_{X_1}) - |X_1| \\ 
                &\geq \frac{a_\rho|X_1|}{F(|X_1|)}\Delta_s(\1_{X_1}) - |X_1| \\ 
                &\geq \frac{a_\rho|X_1|}{F(|X_1|)}F(|X_1|)- |X_1| \\  
                &\geq (a_\rho-1)|X_1|
\end{align*}
Implying that (note $\1_{X_1}\in\cC(X_1,c)$, as $c\in\supp(H\1_{X_1})\cap\supp(s)$, and $a_\rho-1=1+\log_\rho2$)
\[
\Phi(X_1,s)\leq\cE_s(\1_{X_1};q)+|X_1|\log_\rho2\leq q|s|-|X_1|
\]
by~\cref{eq:phi-single}, and the window $X_1$ passes certification. 
\end{proof}
\subsection{Adversarial correctness}

Now, we consider $(F,T)$-confined codes with $F(t) \geq \alpha \cdot t^\beta $ with $0 < \beta \leq 1$. The reward schedule for a window with $|W| = k$ is, 
\[
q(k) := \max\left\{q_0, \left\lceil \frac{a_\rho \cdot k^{1-\beta}}{\alpha}\right\rceil\right\}.
\]
\begin{proof}[Proof of~\cref{thm:ADV}]
    Run~\cref{alg:localinf} with window cutoff $R=T$, so that $\bar q_R=\bar q_T:=\max_{1\leq k\leq T}q(k)$ in~\cref{lem:perunitsynwork,lem:historyanalysis}. The reward schedule satisfies 
    \[
    \bar{q}_T \leq q_0 + 1 + \frac{a_\rho}{\alpha}T^{1-\beta} \leq C_\rho T^{1-\beta}
    \]
    for $C_\rho =O(1)$. Suppose the original error has weight, 
    \[
    |e| \leq \frac{T}{\Delta_v \bar{q}_T},
    \]
    then every connected component of the error history $\cH$ satisfies, 
    \begin{equation}\label{eq:conncomponentsrangeT}
            |J| \leq \Delta_v \bar{q}_T |E\cap J| \leq \Delta_v \bar{q}_T |e| \leq T.
    \end{equation}
    As a result, no history component reaches the confinement scale $T$.

    During the operation of the algorithm, consider any active check $c\in \supp(s)$. The residual is $r=e+\hat e$ with support in the history $\cH$. Let $J$ denote the connected component of the history incident to $c$ (recall that distinct connected components have disjoint incident check sets). Let $r_J$ denote the restriction to $J$, and let $t_J := Hr_J$. We have, 
    \[
    c\in\supp(t_J) \subseteq\supp(s)
    \]
    and (by using~\cref{eq:conncomponentsrangeT})
    \[
    \GE(t_J) \leq |r_J| \leq |J| \leq T 
    \]
    As a result, \cref{lem:confinedcertify} applies and there is a connected window $W$ touching $c$ with $|W| \leq \GE(t_J) \leq T$ which can pass certification, and thus the window search in \cref{alg:localinf} cannot get stuck at any nonzero syndrome.

    As a result, every completed window reduces the syndrome weight by at least one, and thus after at most $|s_0|$ completed windows the decoder reaches the empty syndrome. Let $r_f$ be the final residual, and again decompose it over connected components of the final history. For a component $J$,
    \[
    H r_J = 0 
    \]
    and $|r_J|_{\red} \leq |r_J| \leq |J| \leq T$. We claim that $r_J$ can only be a stabilizer: if not, then $|r_J|_{\red}\geq 1$, and confinement would imply 
    \[
    |Hr_J| \geq F(|r_J|_{\red}) > 0
    \]
    contradicting the fact that $Hr_J = 0$. As a result, every connected component has a residual which is a stabilizer. 
\end{proof}

\subsection{Linear confinement}
Now, assume $\LC(\alpha,T)$. The reward schedule now becomes a constant, in that, for a window $|W|=k$ 
\[
q(k) \equiv q_{\LC} := \max\{q_0, \lceil 2a_\rho/\alpha\rceil\}.
\]
Further, let $\theta_{\LC}:= 1/(2\Delta_v q_{\LC})$, we will use this to denote $\theta_{\LC}$-dense sets and say that $J$ is $\theta_{\LC}$-dense in $P$ if $|P\cap J| \geq \theta_{\LC} |J|$. Let also,
\[
d_* := \min\{T, d-1\}
\]
denote the scale of errors we can correct in the following, an effective distance parameter. The window cutoff is set to be $R=d_*$.

Now consider running~\cref{alg:localinf} on the syndrome $s=He+y$ until no certified (check,window) pair up to the confinement scale remains. Let $\hat e$ be the output, denote the residual as $r=e+\hat e$. Let $u=\red(r)$ be a minimum weight error satisfying $Hu = Hr$ ($u=0$ in the case of perfect syndrome measurements). 
\begin{proposition}\label{prop:deterministicguarantee}
    If every connected component of $\cH^+$ has size at most $d_*$, then 
    \[
    \red(r) = u,\quad |r|_{\red} \leq \frac{4}{\alpha}|y|.
    \]
    Moreover, this is true whenever no connected $\theta_{\LC}$-dense set in $P$ has more than $d_*$ vertices. In particular, at $y=0$ it implies $r\in \mathcal S$.
\end{proposition}
\begin{proof}
    Let $J$ be a connected component of $\cH^+$ on the qubit graph, and let $r_J,u_J$ be restrictions of $r,u$ to $J$. We have $H(r_J+u_J) = 0$, and, 
    \[
    |r_J+u_J| \leq |J| \leq d_* < d.
    \]
    Thus, $r_J+u_J$ must be a stabilizer, and summing over all such components we obtain $r+u\in\mathcal S$. Since $u$ is a minimum weight error with $Hu=Hr$, we have $\red(r)=u$ and $|r|_{\red} = |u|$. Now we aim to bound the weight $|u|$ in terms of the measurement errors. Decompose $u$ into connected components:
    \[
    \supp(u) = K_1 \sqcup K_2 \sqcup \dots  
    \]
    Since $u$ is supported on $\cH^+$, each $K$ is contained in some connected component of $\cH^+$, and thus $|K| \leq d_*$ by assumption. Moreover, $\1_K$ is stabilizer reduced. By linear confinement,
    \[
    |H\1_K| \geq \alpha |K|.
    \]
    Let $D_K := \supp(y) \cap \supp(H\1_K)$ be the set of checks of $K$ hidden by measurement errors. At termination, the syndrome maintained by the algorithm is $s' = Hr+y = Hu+y$. The syndrome gain associated with flipping $K$ is (recall that the disjoint $K_i$ have disjoint incident checks):
    \begin{align*}
        \Delta_{s'}(\1_K) &= |s'| - |s'+H\1_K| \\ 
        &= |H\1_K| - 2|D_K| \\ 
        &\geq \alpha|K| - 2|D_K|.
    \end{align*}
    We will show that $|D_K| > \alpha |K|/4$. Suppose not, that is $|D_K| \leq \alpha|K|/4$. In that case, the syndrome gain 
    \[
    \Delta_{s'}(\1_K) \geq \frac{\alpha}{2}|K| > 0.
    \]
    Thus there exists an active check in $\supp(H\1_K)$, for which, if we consider $K$ as a candidate window, the energy satisfies (by~\cref{eq:energy-gain})
    \begin{align*}
        q_{\LC}|s'|-\cE_{s'}(\1_K;q_{\LC}) &= q_{\LC}\Delta_{s'}(\1_K) - |K| \\ 
        &\geq \left(q_{\LC}\frac{\alpha}{2}-1\right) |K| \\ 
        &\geq (a_\rho - 1)|K|.
    \end{align*}
    By~\cref{eq:phi-single}, $\Phi(K,s')\leq q_{\LC}|s'|-|K|$. As a result, the window passes certification. But, $|K| \leq d_*$ so this contradicts the fact that \textsf{localinf} terminated already. As a result, we establish that every connected component of $\supp(u)$ must satisfy:
    \[
    |K| \leq \frac{4}{\alpha}|D_K|.
    \]
    Summing over all connected components we have 
    \[
    |r|_{\red} \leq \frac{4}{\alpha}|y|.
    \]
    Finally, by \cref{lem:historyanalysis} every connected component $J$ of the augmented history satisfies 
    \[
    |J| \leq 2\Delta_v q_{\LC}|P\cap J|.
    \]
    Thus every connected component of $\cH^+$ is a $\theta_{\LC}$-dense set in $P$. Now, if no connected $\theta_{\LC}$-dense set in $P$ has more than $d_*$ vertices, every connected component of $\cH^+$ has size at most $d_*$, and the arguments apply. 
\end{proof}

\begin{proof}[Proof of~\cref{thm:LC}]
    Using the setting of \cref{lem:historyanalysis}, determine a fixed check to qubit assignment $v(c)$ and define the error support (including measurement errors) 
    \[
    P = \supp(e) \cup \{v(c): y_c = 1\}.
    \]
    Upon defining $p':=(1+\Delta_v) \max\{p_d,p_m\}$ we note that the set $P$ is $p'$-bounded. To see this, note that the check to qubit assignment is nondegenerate and as a result each qubit in $P$ has at most $1+\Delta_v=O(1)$ possible physical fault locations. For distinct qubits these locations are disjoint.

    Now, let $\hat e$ be the error returned by the algorithm, and let the residual be $r:= e+\hat e$. Again using the notation of \cref{lem:historyanalysis}, let $u$ be a minimum weight error satisfying $Hu=Hr$ and define the augmented history, 
    \[
    \cH^+ := P \cup \bigcup_i W_i \cup \supp(u)
    \]
    where $W_i$ are the windows used in the execution of the algorithm. By~\cref{lem:historyanalysis}, every connected component $J$ of the augmented history obeys 
    \[
    |J| \leq 2\Delta_v \bar{q}_R |P \cap J|
    \]
    and is therefore $\theta_{\LC} = (2\Delta_v \bar{q}_R)^{-1}$-dense in $P$.

    Let $\textsc{BAD}$ be the event that there is a connected component of the augmented history $\cH^+$ with size greater than $d_*$. Let $D$ be the max-degree of the qubit graph, which is $O(1)$ owing to the code being LDPC. Now, for a fixed connected set $J$ with $|J|=j$, the event $|P\cap J| \geq \theta_{\LC} j$ implies that some subset of $J$ of size $\lceil \theta_{\LC} j\rceil$ lies entirely in $P$. By a union bound:
    \[
    \Pr\left(|P\cap J| \geq \theta_{\LC} j\right) \leq \binom{j}{\lceil \theta_{\LC} j\rceil}(p')^{\lceil \theta_{\LC} j\rceil} \leq 2^j (p')^{\theta_{\LC} j}
    \]
    where we use $p'$-boundedness of $P$. The number of such connected $j$-vertex sets containing a specified qubit is at most $D^{2j}$; this cluster-counting argument is standard~\cite{kovalevFaultToleranceQuantum2013,gottesmanFaultTolerantQuantumComputation2014,fawziEfficientDecodingRandom2018}. Let $\lambda := 2D^2(p')^{\theta_{\LC}} < 1$ for sufficiently small constant $p$. Now let $\textsc{BAD}$ denote the event that some augmented history component has size greater than $d_*$: this is contained in the event that some connected $\theta_{\LC}$-dense in $P$ history component has size at least $d_*+1$. We have, 
    \[
    \Pr(\textsc{BAD}) \leq n \sum_{j=d_*+1}^\infty \lambda^j \leq \frac{n\lambda^{d_*+1}}{1-\lambda}
    \] 
    
    On the complement of $\textsc{BAD}$, \cref{prop:deterministicguarantee} shows that 
    \[
    r+u \in \mathcal S, \qquad \red(r) = u.
    \]
    Every connected component $K$ of $u$ then has $|K| \leq d_*$. Again by \cref{prop:deterministicguarantee}, for $D_K := \supp(y) \cap \supp(H\1_K)$ we have 
    \[
    |D_K| \geq \frac{\alpha}{4}|K|.
    \]
    Summing these bounds gives, 
    \[
    |e+\hat e|_{\red} = |u| = \sum_K|K| \leq \frac{4}{\alpha}\sum_K |D_K| \leq \frac{4}{\alpha}|y|.
    \]
    Combining these, 
    \[
    \Pr\left[|e+\hat e|_{\red} > \frac{4}{\alpha}|y| \right] \leq \Pr(\textsc{BAD}) \leq O(ne^{-\gamma d_*})
    \]
    with $\gamma = -\log\lambda > 0$.

    Now, we will show the bound on the expected decoding time. We decompose this as, 
    \[
    t_{\dec} = t_{\abort} + t_{\converge}
    \] 
    First consider perfect measurements, $y=0$. Here, if no certified window around an active check up to the allowed scale $R$ is found we can call failure. We first analyze this case, as the proof is simpler; we later show that noisy measurements can also be accounted for. Since the qubit graph has bounded degree $D=O(1)$, enumerating and testing all connected windows up to size $k$ and carrying out inference in the selected window costs at most $O(C^k)$ operations for some $C=O(1)$, and each completed window decreases the syndrome weight. Now, consider the history $\cH$, 
    \[
    \cH = E \cup \bigcup_i W_i 
    \]
    of all completed windows, and decompose it into connected components $J$. By~\cref{lem:historyanalysis}, each such $J$ is $\theta_{\LC}$-dense in $E$. Since the syndrome gains of windows within $J$ telescope, at most $\Delta_v|E\cap J| \leq \Delta_v|J|$ rounds of~\cref{alg:infer} belong to $J$, each costing at most $O(C^{|J|})$. Thus with $t_J \leq |J|C^{|J|}$ the completed decoding time is
    \[
    t_{\converge} = O(n) + \sum_{J\subseteq \cH} t_J.
    \]
    Taking expectations and recalling {$\lambda = 2D^2 (p')^{\theta_{\LC}}$}, 
    \[
    \E[t_{\converge}] \leq O(n) + O\left(n\sum_{j\geq 1}j(C\lambda)^j\right) \leq O(n)
    \]
    for sufficiently small constant $p'$ guaranteeing $C\lambda < 1$. Now, to bound the abort time $t_{\abort}$ note that if no window of size at most $d_*$ certifies a check, there must be some connected $\theta_{\LC}$-dense component in the history with size greater than $d_*$. Consequently,
    \[
    \E[t_{\abort}] \leq O\left(C^{d_*} \frac{n\lambda^{d_* +1}}{1-\lambda}\right) \leq O(n).
    \]
    As a result,
    \[
    \E[t_{\dec}] \leq O(n).
    \]
    Now, let us consider noisy measurements again. The crucial distinction is that a lack of a certifiable window (up to the allowed scale) does not imply termination, as a window may exist elsewhere. We have the following claim, the proof of which is more technical and deferred for later. 
    \begin{claim}\label{cl:noisylineartime}
    The expected time $O(n)$ holds with noisy measurements too at sufficiently small constant $p_d,p_m$.
    \end{claim}
    Using this claim, we complete the proof.
\end{proof}

In fact, our single shot guarantee is quite strong: we can use it to establish a sustainable single shot threshold. 
\begin{proof}[Proof of \cref{rem:sustainable}]
    We follow the strategy of~\cite{fawziConstantOverheadQuantum2018,gottesmanFaultTolerantQuantumComputation2014}; see~\cite{Brown_2016} for the notion of a sustainable threshold.

    Let $\nu=\alpha/4$. On the GOOD event of the proof of~\cref{thm:LC}, note that~\cref{prop:deterministicguarantee} gives a minimum weight representative $u$ of the residual $r=e+\hat e$ such that $r+u\in\cS$. For each connected component $K$ of $\supp(u)$ one has that the hidden excitation number satisfies:
    \[
    |Y \cap \supp(H\1_K)| \geq \nu|K|.
    \]
    On the bad event, simply set $u=0$. We aim to bound the probability of $u$ occurring, i.e., $\Pr(A\subseteq \supp(u))$ for some fixed $A\subseteq\cV$. Let $W$ denote the union of the connected components of $\supp(u)$ that meet $A$. By disjointness of the incident checks of these components: 
    \[
    |Y \cap \cN_\cT(W)| \geq \nu|W|.
    \]
    The number of $W$ of size $j$ is at most $C_0^j$ for some $C_0=O(1)$. Whereas, for a fixed given $W$ with $|W|=j$, a union bound over subsets of its at most $\Delta_v j$ incident checks gives a probability $\leq 2^{\Delta_v j}p_m^{\nu j}$. As a result, 
    \[
        \Pr(A\subseteq \supp(u)) \leq \sum_{j\geq |A|} (C_0 2^{\Delta_v} p_m^\nu)^j \leq (Cp_m^\nu)^{|A|}
    \]
    for sufficiently small $p_m$.

    Let us now establish the single shot threshold, to begin with we have $u_0=0$. Let $(x_t,y_t)$ be the fresh data and measurement faults, and we apply the one round computed correction to $e_t = x_t + u_{t-1}$. We already know that $u_{t-1}$ is local stochastic with  $p_{res} = Cp_m^{\nu}$. Let us make a disjoint partition $A=A_1\sqcup A_2\subseteq\cV$ for qubits in error because of previous residuals ($A_1$) or fresh data error ($A_2$), note that the intersection cancels out over $\F_2$.  Thus for each $B\subseteq\cC$ a union bound gives: 
    \begin{align*}
        \Pr(A\subseteq\supp(e_t),~B\subseteq Y_t) &\leq \sum_{A_1\sqcup A_2=A} \Pr\left(A_1\subseteq \supp(u_{t-1}), A_2\subseteq\supp(x_t), B\subseteq Y_t\right)
    \end{align*}
    Now we bound this probability. For a given $A=A_1\sqcup A_2$, define events: 
    \begin{align*}
        \mathsf{L} &:= \{A_1\subseteq\supp(u_{t-1})\} \\ 
        \Pr(\mathsf L) &\leq p_{res}^{|A_1|} \\ 
        \mathsf{R} &:= \{A_2\subseteq\supp(x_t), B\subseteq Y_t\} \\ 
        \Pr(\mathsf R) &\leq p_d^{|A_2|} p_m^{|B|}.
    \end{align*}
    Thus by Cauchy--Schwarz, 
    \[
    \Pr(\mathsf L \cap \mathsf R) = \E[\1_{\mathsf L}\1_{\mathsf R}] \leq \sqrt{\E[\1_{\mathsf L}^2]\E[\1_{\mathsf R}^2]} \leq p_d^{|A_2|/2} p_m^{|B|/2}p_{res}^{|A_1|/2}
    \]
    Plugging into the union bound for $|A| = k$
    \begin{align*}
        \Pr(A\subseteq\supp(e_t),~B\subseteq Y_t) &\leq p_m^{|B|/2}\sum_{A_1\sqcup A_2=A} p_d^{|A_2|/2}  p_{res}^{|A_1|/2} \\ 
        &\leq p_m^{|B|/2} \sum_{j=0}^k \binom{k}{j} p_d^{(k-j)/2}  p_{res}^{j/2} \\ 
        &\leq (\sqrt{p_{res}} + \sqrt{p_d})^{|A|}p_m^{|B|/2}.
    \end{align*}
    We choose the physical error rates so these effective error rates lie below threshold. By doing so, we can obtain the same $p_{res}$ again and proceed inductively. The only accumulation is the bad event, which upon a union bound over $M$ rounds and terminating with perfect syndrome measurements provides: 
    \[
    \Pr(\mathsf{fail}) \leq O\left((M+1)ne^{-\gamma d_*}\right).
    \] 
\end{proof}

\subsection{Bounded local descent}
\begin{definition}[Bounded local descent]\label{def:bld}
    A qLDPC code is said to have bounded local descent $\BLD(b,\eta,T)$ if every error $e$ with $0 < |e|_{\red} \leq T$ and $He\neq 0$ admits a nonempty set $W\subseteq \cV$ with 
    \[
    |W| \leq b, \qquad \Delta_{He}(\1_W) \geq \eta|W|.
    \]
\end{definition}
We will work with $b,\eta=\Theta(1)$. For a measurement error $y$, let 
\[
D = \supp(y) \cap \supp(He),
\]
be the syndromes hidden by measurement errors, then, 
\[
\supp(He + \1_D) \subseteq \supp(He+y).
\]
For a candidate correction $f$,
\[
\Delta_s(f) =\sum_{a\in\supp(Hf)}(2s_a - 1)
\]
so the gain is nondecreasing under including more syndrome support. Hence, false positives due to $y$ are not an obstruction to the gain (although they can induce additional corrections).
\begin{definition}[Noisy bounded local descent]\label{def:noisybld}
    A qLDPC code has $\BLD_*(b,\eta,c_*,T)$ if every error $e$ with $0 < |e|_{\red} \leq T$ and $He\neq 0$, and every $D\subseteq \supp(He)$ satisfies 
    \[
    |e|_{\red} > c_*|D| \implies \exists W\subseteq \cV,\quad  \Delta_{He+\1_{D}}(\1_W) \geq \eta|W|
    \]
    with $1 \leq |W| \leq b$ and fixed $b,\eta,c_*=\Theta(1)$. 
\end{definition}
In fact, taking $D=\emptyset$ (i.e., no measurement errors) in noisy bounded local descent recovers bounded local descent. The following is true: 
\[
\BLD_*(b,\eta,c_*,T) \implies \BLD(b,\eta,T) \implies \LC(\eta, \lfloor d_*/2\rfloor) 
\]
with $d_* :=\min\{T,d-1\}$. 
\begin{lemma}[$\BLD\implies\LC$]\label{lem:BLDLC}
    Any qLDPC code satisfying $\BLD(b,\eta,T)$ satisfies $\LC(\eta, \lfloor d_*/2\rfloor)$.
\end{lemma}
\begin{proof}
    Let $e$ be a minimum weight representative of its equivalence class modulo $\row(H_Z)$ producing the syndrome $s=He$, with reduced weight $t:=|e|_{\red} \leq d_*/2$. Assume $\BLD(b,\eta,T)$, and suppose for the sake of contradiction that $|He| < \eta |e|_{\red}$. 

    Apply $\BLD$ to the error, and keep toggling it with the bounded local descent witness $\1_{W_i}$ iteratively. That is, starting with the syndrome $s=s_0$, with $\BLD$ witness $W_0$ and residual error $r_0=e$, we apply the bounded local descent witnesses iteratively,
    
    \[
    r_{i+1} = r_i + \1_{W_i}, \qquad s_{i+1} = s_i + H\1_{W_i}.
    \]
    At each step, the witness satisfies $|W_i| \leq b$ and $\Delta_{s_i}(\1_{W_i}) = |s_i| - |s_{i+1}| \geq \eta|W_i|$. The total weight of these moves satisfies after $j$ iterations,
    \[
    \sum_i |W_i| \leq \frac{1}{\eta} \sum_i \Delta_{s_i}(\1_{W_i}) \leq \frac{|s_0|-|s_j|}{\eta}  \leq \frac{|He|}{\eta} < t
    \]
    Consequently, applying the triangle inequality, 
    \begin{align*}
        |r_j|_{\red} &\leq |r_j| \\ 
                &\leq |e| + \sum_{i=0}^{j-1}|W_i| \\ 
                &\leq 2t \leq d_* \leq T.
    \end{align*}
    Thus, the syndrome stays in the bounded local descent regime throughout, iteratively decreasing the weight and terminating after some finite number $k$ of steps. At termination the residual satisfies $Hr_k = 0$ and 
    \[
    |r_k| \leq |e| + \sum_{i=0}^{k-1}|W_i| < 2t \leq d_* < d
    \]
    thus $r_k$ must be a stabilizer. Now, 
    \[
    e + r_k = \sum_i \1_{W_i}
    \]
    is stabilizer equivalent to $e$ and 
    \[
    \left|\sum_i \1_{W_i}\right| \leq \sum_i |W_i| < t = |e|_{\red}, \] 
    contradicting the minimality of $e$ we started with. As a result, $|He| \geq \eta|e|_{\red}$ proving the claimed $\LC(\eta,\lfloor d_*/2\rfloor)$.
\end{proof}
As with linearly confined codes, the reward schedule will be a constant, 
\[
q_{\BLD} := \max\{q_0, \lceil a_\rho /\eta \rceil\}.
\]
Also denote $\theta_{\BLD} := (\Delta_v q_{\BLD})^{-1}$ and as before let $d_* := \min\{T,d-1\}$.
\begin{lemma}\label{lem:BLDcertify}
    Assume $\BLD_*(b,\eta,c_*,T)$, and let $s =He+y$ be a syndrome with $|e|_{\red} \leq T$, $He\neq 0$, $\supp(y) \subseteq \supp(He)$ with $|e|_{\red} > c_*|y|$. Then, there is a certified connected window of size at most $b$ on the noisy syndrome. 
    \end{lemma}
\begin{proof}
    Given the witness from $\BLD_*$, split it into connected components on the qubit graph. The incident checks are disjoint, and the gains add. By definition, at least one connected component $W$ has gain at least $\eta|W|>0$. The candidate $\1_{W}$ has an energy satisfying 
        \[
        {q_{\BLD}|s|-\cE_s(\1_W;q_{\BLD})} = q_{\BLD}\Delta_s(\1_{W}) - |W| \geq (a_\rho -1)|W|
        \]
    resulting in {$\Phi(W,s)\leq q_{\BLD}|s|-|W|$ by~\cref{eq:phi-single}, with center $c$ any active check in $\supp(H\1_W)$ (one exists, since the gain is positive)}, thereby passing the certification test in~\cref{alg:certify}.
\end{proof}

\begin{proof}[Proof of~\cref{thm:BLD}]
    By~\cref{lem:BLDLC}, $\BLD_*(b,\eta,c_*,T)\implies \BLD(b,\eta,T) \implies \LC(\eta, \lfloor d_*/2\rfloor)$. As a result, we use an argument similar to~\cref{thm:LC} to already conclude the stochastic threshold. The \textsc{BAD} event is again defined to be when a connected set of the augmented history has more than $d_*$ vertices. Again, let $r$ be the residual and $u$ be a minimum weight error with $Hu=Hr$. On the good event, since every connected component of 
    \[
    \cH^+ = P \cup \bigcup_i W_i \cup \supp(u)
    \]
    has $\leq d_*$ vertices, we have that $r+u\in\mathcal S$ and $|r|_{\red} = |u|$. Let $K$ be a connected component of $\supp(u)$. Since $u$ was minimal, we have that $\1_K$ is minimal for its own syndrome, and $|\1_K|_{\red} = |K| \leq d_* \leq T$. We have, 
    \[
    D_K := \supp(y) \cap \supp(H\1_K)
    \]
and the syndrome $H\1_K+\1_{D_K}$ is supported in the terminal syndrome $Hu+y$. Now, if $|K|$ were to be $> c_*|D_K|$ then $\BLD_*$ would provide a certified window and contradict termination. Hence, $|K| \leq c_*|D_K|$ and moreover $|r|_{\red} = |u| \leq c_*|y|$ by summing over components. Combining these, 
\[
\Pr\left[|e+\hat e|_{\red} > c_*|y|\right] \leq O\left(ne^{-\gamma d_*}\right)
\]
as needed. For the adversarial claim, take a minimum weight representative of $e$ modulo stabilizers. Let $\{(W_i,f_i)\}_i$ be the windows and corrections used in the algorithm. Now by~\cref{lem:perunitsynwork}
    \begin{align*}
        |e+\hat e|_{\red} & \leq |e|_{\red} + \sum_i |f_i| \\ 
        &\leq |e|_{\red} +\frac{q_{\BLD}}{2}|He+y| \\ 
        &\leq (1+\frac{q_{\BLD}\Delta_v}{2}) |e|_{\red} + \frac{q_{\BLD}}{2}|y|
    \end{align*}
   Choose $c_1 = 1+q_{\BLD}\Delta_v/2$ and $c_2 = q_{\BLD}/2$. By assumption, $c_1|e|_{\red} + c_2|y| \leq d_*$ and hence the residual satisfies $|r|_{\red} \leq d_* \leq T$. Now suppose, for the sake of contradiction, that $|r|_{\red} > c_*|y|$. Since the residual is smaller than $d_*$, we must have $Hr\neq 0$. If so, let
   \[
   D_r := \supp(y) \cap \supp(Hr)
   \]
   which satisfies $|D_r| \leq |y|$ and thus $|r|_{\red} > c_*|D_r|$. But, this means that $\BLD_*$ can still be applied to $r$ and a valid window exists which can be certified and hence contradicts termination.

    It remains to bound the time complexity of the algorithm. Since $b$ and graph degrees are constants, all connected windows of size at most $b$ around all active checks can be enumerated in $O(n)$ time. In particular, the number of candidate pairs $(c,W)$ is $O(n)$, and each check belongs to only $O(1)$ candidate windows. Maintain the certified pairs $(c,W)$ in a queue. A completed inference step of~\cref{alg:infer} changes only a constant number of checks, and hence requires updating only a constant number of these candidates. Every completed window reduces the syndrome weight by at least one, requiring at most $|s_0|-|s_{\text{end}}| = O(n)$ iterations. If the queue empties, return the accumulated correction. This provides $t_{\dec} = O(n)$ on every input.
\end{proof}

\section{Application to code families}

\subsection{Codes with bounded local descent}
We now show noisy bounded local descent for half of the code families of~\cref{cor:applications}. In each case let $s=He$ be the noiseless syndrome, and let $D\subseteq\supp(s)$ denote the true syndrome checks hidden by measurement errors (all of the following works for the case of syndrome $He+y$ with $\supp(He) \cap \supp(y) =: D$). It suffices to show there exists a nonempty flip $f$ with $|f|\le b$ making progress: $\Delta_{s+\1_D}(f)>0$ whenever $0<|e|_{\red}\le T$, $He\neq0$, if there are not too many hidden syndromes, viz., $|e|_{\red}>c_*|D|$. Indeed,
\[
\Delta_{s+\1_D}(f)\ge1\ge|f|/b,
\]
which establishes $\BLD_*(b,1/b,c_*,T)$. Additional false-positive checks can only increase this gain.

\paragraph{Quantum expander codes.}
Let $G=(A\sqcup B,E)$ be a $(\Delta_A,\Delta_B)$-biregular, two-sided $(\gamma,\delta)$-expanding graph with fixed positive $\gamma$ and $\delta<1/16$. Here, such a graph is $(\gamma,\delta)$-left-expanding if for any subset $L \subseteq A$ with $|L| \leq \gamma |A|$ we have $|\cN_G(L)| \geq (1-\delta)\Delta_A|L|$. The right expanding condition is defined analogously, and the two-sided expansion satisfies both. In general, these graphs are found in a probabilistic fashion. Let $H_G$ be the parity check matrix obtained by viewing $G$ as a Tanner graph, and construct the quantum expander code as~\cite{TZ_HGP,leverrierQuantumExpanderCodes2015}:

\begin{align*}
    H_X &:= (\Id_{|A|} \otimes H_G,~H_G^\top \otimes \Id_{|B|}) \\
    H_Z &:= (H_G\otimes \Id_{|A|}, \id_{|B|} \otimes H_G^\top) \\ 
    \cQ_G &:= \operatorname{CSS}(H_X,H_Z).
\end{align*}

Starting from the expanding classical family, this hypergraph product construction leads to a family of qLDPC codes with parameters $[[n, \Theta(n), \Theta(\sqrt n)]]$. We will show that these codes satisfy noisy bounded local descent, almost a direct corollary of results in~\cite{fawziConstantOverheadQuantum2018}, translated here for completeness. Write $d_-=\min(\Delta_A,\Delta_B)$, $d_+=\max(\Delta_A,\Delta_B)$, and $n=|A|^2+|B|^2$.

\begin{proposition}\label{prop:noisy-qe}
In both CSS sectors, $\mathcal{Q}_G$ has $\BLD_*(b,1/b,c_*,T)$ with
\[
b=\Delta_A+\Delta_B,\qquad c_*=\frac{8}{d_-(1-16\delta)},\qquad T=\left\lfloor\gamma_0\sqrt{n}\right\rfloor=\Theta(\sqrt{n}),
\]
where $\gamma_0=\gamma(d_-/d_+)^2/\sqrt{1+(d_-/d_+)^2}$.
\end{proposition}

The proof is quite straightforward, and follows from the analysis in~\cite{fawziConstantOverheadQuantum2018}. We defer it to the \nameref{sec:suppproofs} section. 

\paragraph{Lossless balanced product codes.}
Lin and Hsieh~\cite{lin2022goodquantumldpccodes} construct good qLDPC codes using balanced products~\cite{breuckmannBalancedProductQuantum2021} of two-sided lossless (vertex) expanders~\cite{hsieh2025explicitlosslessvertexexpanders}. We switch to their notation and prove the noisy bounded local descent. There are two constituent bipartite graphs:
\begin{align*}
    G_{\updownarrow} &:= (V_{0*},V_{1*},E_{\updownarrow})\\ 
    G_{\leftrightarrow} &:= (V_{*0},V_{*1},E_{\leftrightarrow})
\end{align*}
with fixed degrees $(w_\downarrow,w_\uparrow)$ and $(w_\rightarrow,w_\leftarrow)$ and two-sided expansion parameters $(c_\updownarrow, \epsilon_\updownarrow)$ and $(c_\leftrightarrow,\epsilon_\leftrightarrow)$. 

We assume the parameter conditions of~\cite[Theorem 11]{lin2022goodquantumldpccodes} on the expansion parameters (the first two inequalities below), and fix $\epsilon\leq 1/24$: 
\begin{align*}
    \epsilon_{\updownarrow} &\leq \min\left\{\epsilon,\frac{w_\downarrow}{w_\uparrow},\frac{w_\uparrow}{w_\downarrow}\right\} \\ 
    \max\{w_\downarrow, w_\uparrow\} \epsilon_\leftrightarrow &\leq \epsilon \\ 
    \epsilon &\leq \frac{1}{24}
\end{align*}
with constant expansion scales. In the sector with stabilizers at $V_{00}$ and checks at $V_{11}$, write $v=w_\downarrow$, $h=w_\rightarrow$, and $u=w_\uparrow$. For the other sector use the reversed directional degrees.

These bipartite constituent graphs are required to have a free group action of a common group $\Gamma$, with their vertex set sizes scaling as $\Theta(|\Gamma|)$. Here, a bipartite graph $(V_0\sqcup V_1,E)$ is $\Gamma$-invariant if there exist $\Gamma$-actions on $V_0,V_1$ such that $(x_0,x_1)\in E \implies (gx_0,gx_1)\in E~~\forall g\in\Gamma$. The group action is said to be free if for all $x\in V_0$ (resp. $V_1$) $gx=x~\implies ~g=1_\Gamma$.

The balanced product $G_{\updownarrow}\times_\Gamma G_{\leftrightarrow}$ is obtained by quotienting the Cartesian product by the diagonal action of $\Gamma$. Concretely, two vertices $(x,y)$ and $(x',y')$ are identified if $(x',y') = (gx,gy)$ for some $g\in\Gamma$. Each vertex of the balanced product corresponds to an equivalence class, 
\[
[(x,y)] := \{(gx,gy)~:~g\in \Gamma\}.
\]
This results in four vertex types 
\[
V_{ij}:= (V_{i*} \times V_{*j}) ~/~\Gamma, \quad i,j\in\{0,1\}.
\]
The resulting quantum code is defined by the chain complex: 
\[
\F_2^{V_{00}} \xrightarrow{H_Z^\top} \F_2^{V_{10}} \oplus \F_2^{V_{01}}  \xrightarrow{H_X} \F_2^{V_{11}}.
\]
The resulting family has parameters $[[n,\Theta(n),\Theta(n)]]$~\cite[Theorem 9]{lin2022goodquantumldpccodes}.

\begin{proposition}\label{prop:noisy_lh}
In the sector with stabilizers at $V_{00}$ and syndrome checks at $V_{11}$, lossless balanced product codes satisfy $\BLD_*(b,1/b,c_*,T)$ with
\[
    b=w_\downarrow+w_\rightarrow,\qquad
    c_*=\frac{2}{(1/2-8\epsilon)\min(w_\downarrow,w_\rightarrow)},
    \qquad T=\Theta(n).
\]
The same holds in the other CSS sector with the directional degrees reversed.
\end{proposition}

The proof can be found in \nameref{sec:suppproofs}.

\paragraph{Square complex codes.} Dinur, Hsieh, Lin and Vidick~\cite{dinurGoodQuantumLDPC2022} construct good qLDPC codes using local tensor codes on left-right Cayley complexes~\cite{dinur2021locallytestablecodesconstant}. Let us introduce the construction briefly, again, switching to their notation (partly). Let $\Gamma$ be a finite group, with two generating sets $A,B$ with $|A|=|B|=\Delta=O(1)$ and $A^{-1}=A, B^{-1}=B$. The Cayley graphs $\cay(\Gamma,A)$ (resp. $\cay(\Gamma,B)$) are defined by connecting a vertex $g\in\Gamma$ to $ag\in\Gamma$ (resp. $gb\in\Gamma$). We assume both Cayley graphs are $\lambda$-spectral expanders, i.e., the absolute values of their nontrivial adjacency matrix eigenvalues are bounded by $\lambda$. The four-fold left-right Cayley complex $\mathcal G_2(\Gamma,A,B)$ consists of four vertex types:
\[
V = V_{00}\sqcup V_{10} \sqcup V_{01} \sqcup V_{11}, \quad V_{ij} \cong \Gamma
\]
with vertical edges $E_\updownarrow$ between $V_{0*}$ and $V_{1*}$ corresponding to left multiplication by elements of $A$ and horizontal edges $E_\leftrightarrow$ connecting $V_{*0}$ to $V_{*1}$ by right multiplication with elements of $B$. Since the left and right actions commute, every pair of incident horizontal and vertical edges uniquely defines a face, with the set of faces:
\[
F := \{(g,ag,gb,agb):g\in \Gamma, a\in A, b\in B\}.
\]
Now, consider two classical codes $C_A,C_B \subseteq \F_2^{\Delta}$ serving as the local codes of this complex with full rank parity check matrices:
\[
H_A: \F_2^\Delta \to \F_2^{m_A}, \quad H_B: \F_2^\Delta \to \F_2^{m_B}.
\]
Requiring the local codes to be satisfied on the Cayley complex with qubits on the edges of the complex results in the chain complex:

\[
(\F_2^{m_A\times m_B})^V \xrightarrow{H_Z^\top} (\F_2^{m_A})^{E_\leftrightarrow} \oplus (\F_2^{m_B})^{E_\updownarrow} \xrightarrow{H_X} \F_2^{F}
\]
Thus, horizontal and vertical edges carry $m_A$ and $m_B$ qubits at each edge, and stabilizer generators are associated with the vertices and the faces of the complex. Schematically: 
\begin{center}
\begin{tikzpicture}[
  x=4.2cm, y=2.6cm,
  font=\footnotesize,
  hedge/.style={line width=1.2pt, draw=blue!70!black},
  vedge/.style={line width=1.2pt, draw=teal!70!black},
  stab/.style={circle, draw=black!60, fill=black!12, minimum size=5mm, inner sep=0pt},
  chk/.style={circle, draw=orange!80!black, fill=orange!20, minimum size=6.5mm, inner sep=0pt},
  qa/.style={rectangle, rounded corners=1.5pt, draw=blue!70!black, fill=blue!12,
             minimum width=10mm, minimum height=4.5mm, inner sep=0pt},
  qb/.style={rectangle, rounded corners=1.5pt, draw=teal!70!black, fill=teal!12,
             minimum width=4.5mm, minimum height=10mm, inner sep=0pt},
  vlab/.style={inner sep=1pt},
]
\fill[orange!6] (0,0) rectangle (1,1);
\node[stab] (v00) at (0,1) {};
\node[stab] (v01) at (1,1) {};
\node[stab] (v10) at (0,0) {};
\node[stab] (v11) at (1,0) {};
\draw[hedge] (v00) -- (v01);
\draw[hedge] (v10) -- (v11);
\draw[vedge] (v00) -- (v10);
\draw[vedge] (v01) -- (v11);
\node[qa] (top)   at (0.5,1) {};
\node[qa] (bot)   at (0.5,0) {};
\node[qb] (left)  at (0,0.5) {};
\node[qb] (right) at (1,0.5) {};
\foreach \n in {top,bot}
  \foreach \d in {-2.4mm,0mm,2.4mm}
    \fill[blue!70!black] ([xshift=\d]\n.center) circle (0.7pt);
\foreach \n in {left,right}
  \foreach \d in {-2.4mm,0mm,2.4mm}
    \fill[teal!70!black] ([yshift=\d]\n.center) circle (0.7pt);
\node[chk] (f) at (0.5,0.5) {};
\node[vlab, anchor=north] at ([yshift=-1mm]f.south) {face check};
\node[vlab, anchor=south] at ([yshift=1mm]v00.north) {$g\in V_{00}$};
\node[vlab, anchor=south] at ([yshift=1mm]v01.north) {$gb\in V_{01}$};
\node[vlab, anchor=north] at ([yshift=-1mm]v10.south) {$ag\in V_{10}$};
\node[vlab, anchor=north] at ([yshift=-1mm]v11.south) {$agb\in V_{11}$};
\node[vlab, anchor=south, text=blue!70!black] at ([yshift=1mm]top.north) {$m_A$ qubits};
\node[vlab, anchor=south, rotate=90, text=teal!70!black] at ([xshift=-1mm]left.west) {$m_B$ qubits};
\node[vlab, anchor=north, text=blue!70!black] at ([yshift=-1mm]bot.south) {$E_\leftrightarrow$};
\node[vlab, anchor=west, text=teal!70!black] at ([xshift=1mm]right.east) {$E_\updownarrow$};
\end{tikzpicture}
\end{center}

With local code rates and expansion parameters chosen as in \cite[Theorem 1.1]{dinurGoodQuantumLDPC2022}, this results in a qLDPC family with parameters $[[n,\Theta(n),\Theta(n)]]$. Let $d_1$ denote a common lower bound on the distances of the local dual codes $C_A^\perp, C_B^\perp$ and $d_2$ be their tensor code robustness parameter. To recap the notion of robustness, define the sum code: 
\[
\Sigma(C_A^\perp,C_B^\perp) := C_A^\perp \otimes\F_2^\Delta + \F_2^\Delta \otimes C_B^\perp.
\]
Every $x\in\Sigma(C_A^\perp,C_B^\perp)$ can be decomposed as $x=a+b$ s.t. every column of $a$ is in $C_A^\perp$ and every row of $b$ is in $C_B^\perp$. If we define the minimum decomposable weight: 
\[
\|x\|_\Sigma := \min_{x=a+b}\left[\|a\|_{\text{col}} + \|b\|_{\text{row}}\right]
\]
where the row and column norms count the number of nonzero rows and columns respectively, then, robustness asks for: 
\[
|x| \geq d_2 \|x\|_\Sigma.
\]
We assume~\cite[Lemma 4.4]{dinurGoodQuantumLDPC2022}, 
\[
\frac{d_1d_2}{4} - \frac{\lambda d_2}{2} - 8\lambda\Delta >0 .
\]
Define also the constants:
\[
    \ell:=\max(m_A,m_B),\qquad
    k_0:=\frac{d_1d_2}{4},
\]
and
\[
    g:=k_0-\lambda\left(\frac{d_2}{2}+8\Delta\right)>0,
    \qquad
    A_0:=\Delta\left(\frac{d_2}{4}+2\right).
\]
\begin{proposition}\label{prop:noisy-square}
In the sector with syndrome checks on the faces and
stabilizers on the vertices, the square complex codes
satisfy $\BLD_*(b,1/b,c_*,T)$ with
\[
    b=2\Delta\ell,\qquad c_*=\Theta(1),
    \qquad T=\Theta(n).
\]
\end{proposition}
We again defer the proof to \nameref{sec:suppproofs}. However, this proposition will be quite useful: we will show subsequently that quantum Tanner codes and non-Abelian lifted product codes can be sparsely mapped to the face sector of square complexes. As a result they are decoded as a corollary of~\cref{prop:noisy-square}.

\subsection{Sparse check mappings}
Now, we discuss the sparse mapping technology that we use to decode code families which do not natively satisfy bounded local descent. The rough idea is as follows: linear confinement is a basis dependent property, and by a change of basis it can be converted to one which has natively bounded local descent. Our definitions here are inspired by prior art of~\cite{hastingsFiberBundleCodes2021,linTransversalNonCliffordGates2024}.

\paragraph{Sparse mappings.} Consider two qLDPC codes, where the sector of concern is described by the parity check matrices,
\[
H \in \F_2^{m\times n},\quad H'\in\F_2^{m'\times n'}
\]
and respective stabilizer groups $\cS$ and $\cS'$. That is, a decoding problem given as $(H,\cS)$ can perhaps be mapped to another given as $(H',\cS')$. Here $H$ is the original problem and $H'$ is an auxiliary one, and we assume $n'=\Theta(n)$. Given a syndrome $s= He+y$ on the original problem, we map it with a matrix $B$, $Bs = H'(Pe) + By$ on the auxiliary problem with $BH=H'P$. Say we decode this to obtain $\hat e'$. We then \emph{reconstruct} the error on the original problem via a map $\cR:\F_2^m \oplus \F_2^{n'} \to \F_2^n$:
\[
\cR(s,\hat e') := R_0 s + R_1\hat e'
\]
where $R_0:\F_2^m\to\F_2^n$ and $R_1:\F_2^{n'} \to \F_2^n$. This would work when,
\[
Pe+\hat e' \in\cS'\implies e+\cR(He,\hat e') \in \cS .
\]

Moreover, we say that this auxiliary transformation is sparse if all the linear maps $P,B,R_0,R_1$ are LDPC. Formally, a matrix $M$ is LDPC if its max row weight $\rw_M$ and max column weight $\cw_M$ are both constants, $\rw_M, \cw_M =O(1)$. With this, we state our definition of a sparse mapping:

\begin{definition}[Sparse code mapping]\label{def:sparsemap}
    A sparse map $(H,\cS)$ to $(H',\cS')$ is specified by sparse linear maps $(P,B,R_0,R_1)$:
    \begin{align}
  \emph{(error transformation)} P &:\F_2^n \to \F_2^{n'} \\ 
  \emph{(syndrome transformation)}  B &:\F_2^m \to \F_2^{m'} \\ 
   \emph{(syndrome reconstruction)}  R_0 &:\F_2^m \to \F_2^{n} \\
    \emph{(error reconstruction)}  R_1 &:\F_2^{n'} \to \F_2^{n}
\end{align}
equipped with the reconstruction:
\[
\cR(s,\hat e') := R_0 s + R_1\hat e'.
\]
The matrices satisfy:
\begin{align}
    H'P &= BH, \label{eq:sparse-commute}\\
    \operatorname{im}(\Id_n+R_0H+R_1P) &\subseteq \cS, \label{eq:sparse-recon}\\
    R_1\cS' &\subseteq \cS. \label{eq:sparse-faithful}
\end{align}
\end{definition}

This definition is motivated by prior art: the sparse chain homotopy equivalences of Hastings, Haah and O'Donnell~\cite[Appendix~A]{hastingsFiberBundleCodes2021} and Lin~\cite[Section~2.1]{linTransversalNonCliffordGates2024}. Physically, given a problem whose energy landscape is linearly confined, we aim to transfer it to another which also has bounded local descent. Note that there is also extensive use of these sparse mappings for topological codes: a color code can be sparsely mapped to a stack of toric codes~\cite{Bombin_2012,KubicaColor,AloshiousColor}, decoded via matching~\cite{Delfosse_2014}, and mapped back.

Theoretically, there are many nice properties that this sparse map technology satisfies: 

\begin{proposition}[Properties of the sparse mapping]\label{prop:sparseproperties}
    Consider the mapping~\cref{def:sparsemap} from $(H_X,\cS)$ to $(H_X',\cS')$. The following are satisfied:
    \begin{enumerate}
        \item[(1)] Faithfulness: the reconstructed error satisfies,
    \[
    |e + \hat e|_{\red} \leq \cw_{R_0}|y| + \cw_{R_1}|Pe+\hat e'|_{\red'}.
    \] 
    \item[(2)] Confinement pullback: If the auxiliary sector satisfies $\LC(\alpha',T')$, the original one satisfies $\LC(O(1), \Theta(T'))$.
    \item[(3)] The auxiliary code must contain more logical qubits: $k \leq k'$ 
    \item[(4)] The code distances (in the sector of concern) satisfy $d_Z' \leq \cw_P \cdot d_Z$.
    \item[(5)] The code distance (in the opposite sector) satisfies $d_X' \leq \rw_{R_1}\cdot d_X$. 
    \item[(6)] A sparse mapping from $(H_X,\cS)$ to $(H_X',\cS')$ can be composed with one from $(H_X',\cS')$ to $(H_X'',\cS'')$ to obtain a new one. 
    \end{enumerate}
\end{proposition}

The most interesting consequence here is that linear confinement is, in some sense, a monotone non-increasing property: in that, it cannot be created by a sparse mapping, but it can be destroyed. 

\begin{proof}
    To show (1): we are given syndrome $s=He+y$ on the original problem, 
    \begin{align*}
        e+\hat e&:= e + R_0s+R_1\hat e' \\ 
        &= R_0y + (\Id_n+R_0H)e + R_1\hat e ' \\ 
        &= R_0y + R_1Pe + R_1 \hat e' ~(\text{mod}~\cS) \\ 
        &= R_0y + R_1(Pe+\hat e ')  ~(\text{mod}~\cS)
    \end{align*}
    where we used $\operatorname{im}(\Id_n + R_0 H+R_1P) \subseteq \cS$. Furthermore, since $R_1 \cS '\subseteq \cS$, we can choose a reduced representative of $Pe+\hat e'$ and obtain, 
    \[
    |e+\hat e|_{\red} \leq \cw_{R_0}|y| + \cw_{R_1}|Pe+\hat e'|_{\red'}.
    \]
    Now, for (2): we will show $\LC(\alpha',T')$ on the auxiliary code implies: 
    \[
    \LC\left(\frac{1}{\cw_{R_0} + \cw_{R_1}\cw_B/\alpha'}, \lfloor \frac{T'}{\cw_P}\rfloor\right)
    \] 
    on the original code. To see this, take an error $e$ reduced with $|e| \leq T'/\cw_P$. Consider a reduced representative $u$ of $Pe$; it satisfies $|u| \leq |Pe| \leq T'$, and $H'u = H'Pe = BHe$. Thus by $\LC(\alpha',T')$ on the auxiliary code
    \[
    |H'u| \geq \alpha'|u| \implies |u| \leq \frac{\cw_B}{\alpha'} |He|.
    \]
    By~\cref{def:sparsemap}, $e=R_0 He + R_1 u ~(\text{mod}~\cS)$. Thus,  
    \[
    |e|_{\red} \leq (\cw_{R_0} + \frac{\cw_{R_1}\cw_{B}}{\alpha'})|He|
    \]
    and we are done. Onto the rest: choose a logical subspace $\cL \subseteq \ker H$ such that $\ker H = \cL \oplus \cS$ with $\dim\cL = k$. For any $e\in\cL$ we have $H'Pe = BHe = 0$. Moreover, by correctness of the reconstruction in~\cref{def:sparsemap}, 
    \[
    e = R_1 Pe~(\mod\cS).
    \]
    Now, if $Pe\in\cS'$, then $R_1Pe\in\cS$ and thus $e\in\cS$. However $\cL\cap\cS=\{0\}$, thus $e=0$. Hence, the map $\cL \to \ker H'/\cS'$ sending $e\mapsto Pe+\cS'$ is injective. Comparing dimensions, we obtain $k\leq k'$, showing (3). 

    To show (4): let $e\in\ker H \setminus \cS$ be a minimum weight $Z$-logical, with $|e|=d_Z$. By an identical argument as (3), we must have $Pe\in\ker H'\setminus\cS'$, thus, 
    \[
    d_Z' \leq |Pe| \leq \cw_P d_Z.
    \]
    Now for (5): Let $x\in \cS^\perp \setminus\row(H)$ be a minimum weight $X$-logical. Since $R_1\cS'\subseteq\cS$, we have, 
    \[
    R_1^\top x \in (\cS')^\perp.
    \]
    We will show that $R_1^\top x$ is a nontrivial $X$ logical of the auxiliary code. Since $x$ is nontrivial, there exists $e\in\ker H$ such that $x^\top e = 1$. By correctness of reconstruction:
    \[
    e+R_1Pe \in\cS 
    \]
    and now $x\in\cS^\perp$, obtaining: 
    \[
    (R_1^\top x)^\top Pe = x^\top R_1 Pe = x^\top e = 1.
    \]
    But, $Pe\in\ker H'$, so $R_1^\top x \not\in \row(H')$, and is not an $X$ stabilizer. As a result, 
    \[
    d_X'\leq |R_1^\top x| \leq \rw_{R_1}d_X.
    \]

    Let $(P_1,B_1,R_0^{(1)},R_1^{(1)})$ be a sparse map from $H$ to $H'$, and $(P_2,B_2,R_0^{(2)},R_1^{(2)})$ one from $H'$ to $H''$, with stabilizer spaces $\cS,\cS',\cS''$. Substituting the second reconstruction $\hat e'=R_0^{(2)}B_1s+R_1^{(2)}\hat e''$ into the first gives the maps
\[
P:=P_2P_1,\qquad B:=B_2B_1,\qquad R_0:=R_0^{(1)}+R_1^{(1)}R_0^{(2)}B_1,\qquad R_1:=R_1^{(1)}R_1^{(2)},
\]
which form a sparse map from $H$ to $H''$. Indeed, $H''P_2P_1=B_2H'P_1=B_2B_1H$. Writing $e'=P_1e$ and using $B_1He=H'e'$,
\[
e+R_0He+R_1Pe=\big(e+R_0^{(1)}He+R_1^{(1)}e'\big)+R_1^{(1)}\big(e'+R_0^{(2)}H'e'+R_1^{(2)}P_2e'\big)\in\cS,
\]
by~\cref{eq:sparse-recon} for the first mapping, and by~\cref{eq:sparse-recon} for the second followed by~\cref{eq:sparse-faithful} for the first. Finally, $R_1\cS''\subseteq R_1^{(1)}\cS'\subseteq\cS$. Products of matrices with bounded row and column weights again have bounded row and column weights, and $n''=\Theta(n')=\Theta(n)$.

\end{proof}
\begin{figure}[ht]
\centering
\begin{tikzpicture}[
  font=\small,
  space/.style={draw=#1!55!black, fill=#1!8, rounded corners=3pt, line width=0.6pt,
                align=center, minimum width=3.7cm, minimum height=1.25cm, inner sep=4pt},
  map/.style={-{Stealth[length=2.2mm]}, line width=0.6pt, draw=black!65},
  vmap/.style={map, draw=teal!70!black},
  note/.style={font=\scriptsize\itshape, text=teal!60!black, align=left},
  title/.style={font=\small\bfseries, text=black!75},
]
\node[space=blue] (E)  at (0,0)  {Error space\\[2pt] $e\in\F_2^{n}$};
\node[space=blue] (S)  at (7,0)  {Syndrome space\\[2pt] $He\in\F_2^{m}$};
\node[space=teal] (Ep) at (0,-3) {Auxiliary error\\[2pt] $Pe\in\F_2^{n'}$};
\node[space=teal] (Sp) at (7,-3) {Auxiliary syndrome\\[2pt] $BHe=H'Pe\in\F_2^{m'}$};
\draw[map]  (E)  -- node[above] {$H$}  (S);
\draw[map]  (Ep) -- node[above] {$H'$} (Sp);
\draw[vmap] (E) -- node[left, text=teal!60!black] {$P$} node[right, note] {error\\transformation} (Ep);
\draw[vmap] (S) -- node[left, text=teal!60!black] {$B$} node[right, note] {syndrome\\transformation} (Sp);
\node[font=\footnotesize, text=black!50] at ($(E)!0.5!(Sp)$) {$H'P=BH$};
\node[title] at ($(E.north)!0.5!(S.north)+(0,0.45)$)     {Original decoding problem};
\node[title] at ($(Ep.south)!0.5!(Sp.south)+(0,-0.45)$)  {Auxiliary decoding problem};
\end{tikzpicture}
\caption{A sparse map (\cref{def:sparsemap}). The error transformation $P$ and the syndrome transformation $B$ relate the decoding problem for $H$ to an auxiliary decoding problem for $H'$, with $H'P=BH$.}
\label{fig:sparsecheckmap}
\end{figure}
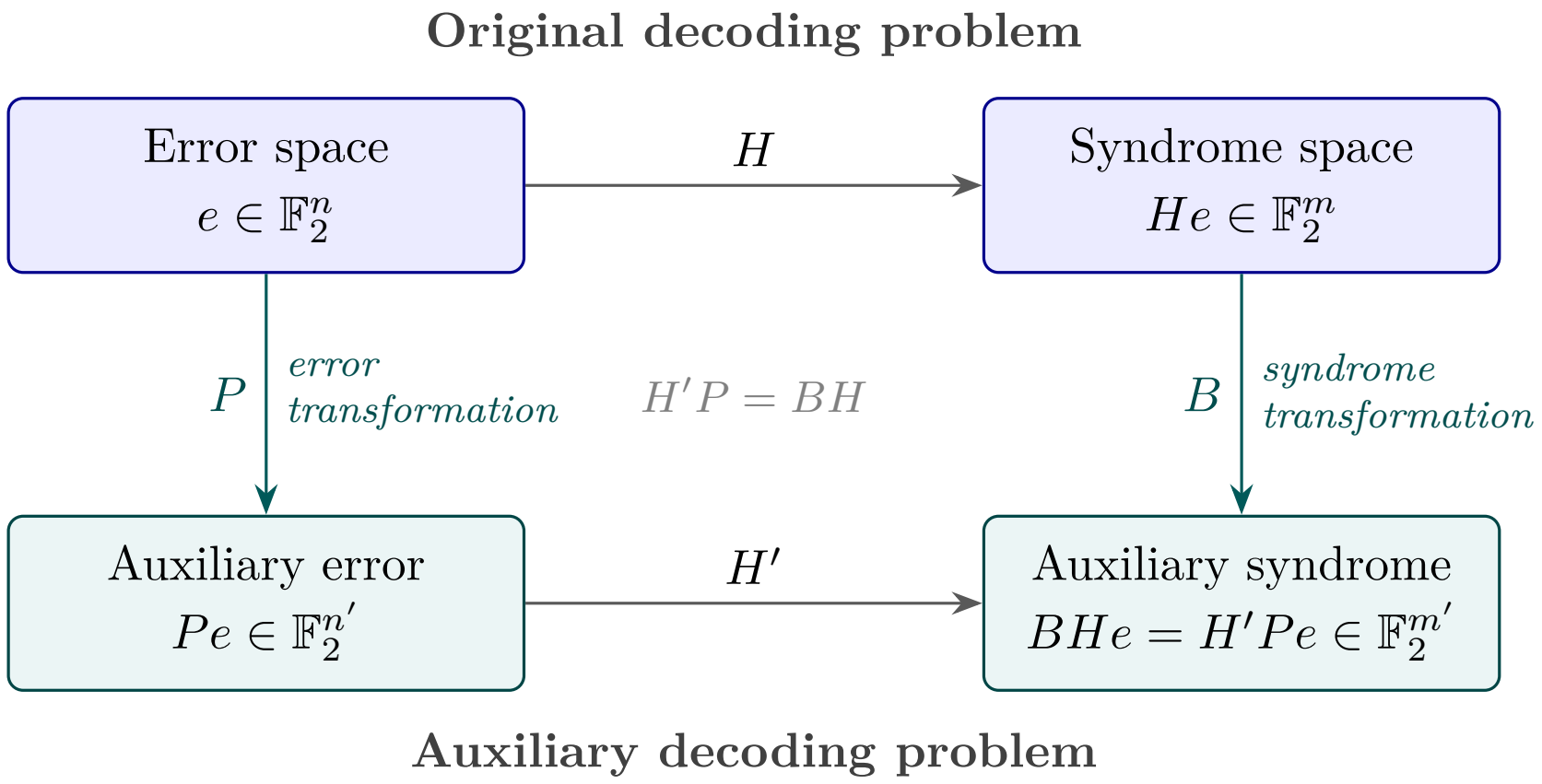

With these properties in hand, we can show that if the auxiliary problem has bounded local descent, then the reconstructed error will satisfy the necessary adversarial and stochastic guarantees: 

\begin{lemma}\label{lem:sparsemap}
    If the auxiliary code satisfies $\BLD_*(b,\eta,c_*,T)$, then the decoder
    \[
    \hat e := \cR(s, \mathsf{localinf}(H',Bs))
    \]
    satisfies the adversarial and stochastic single shot guarantees of~\cref{thm:BLD} with $O(n)$ worst case runtime with $d_* := \min\{T,d'-1\}$.
\end{lemma}
\begin{proof}
    Given the noisy syndrome $s=He+y$, we run \textsf{localinf} on $s'=Bs=H'Pe+By$, returning $\hat e'$. We then reconstruct: 
    \[
    \hat e = R_0s+R_1\hat e'.
    \]
    By~\cref{prop:sparseproperties} we have:
    \begin{equation} \label{eq:auxgaurantee}
            |e+\hat e|_{\red} \leq C|y| + C|Pe + \hat e'|_{\red'},
    \end{equation}
    thereby sufficing to control the residual reduced weight in the auxiliary problem. Here we take $C=O(1)$ to be a common and constant upper bound on the row and column weights of $P,B,R_0,R_1$. Now, we use the already established guarantees of \textsf{localinf}.
    \begin{enumerate}
        \item[(1)] \emph{Adversarial performance.}  For the adversarial claim, we take $e$ to be a minimum weight representative modulo stabilizers. Thus, $|Pe|_{\red'}\le |Pe|\le C|e|_{\red}.$ Since the auxiliary code satisfies $\BLD_*$ up to scale $T$, by \cref{thm:BLD}
    \[
        c_1|Pe|_{\red'}+c_2|By|\le d_*
        \implies
        |Pe+\hat e'|_{\red'}\le c_*|By|.
    \]
    Thus, using $|By|\le C|y|$ and \cref{eq:auxgaurantee}:
    \[
        C\cdot c_1|e|_{\red}+C\cdot c_2|y|\le d_*
        \implies
        |e+\hat e|_{\red}\le (C+C^2c_*)|y|.
    \]

        \item[(2)] \emph{Stochastic performance.} Up to constant-power degradation of the noise rate constants, the sparse mapping preserves the local stochastic noise model. Indeed, for any fixed sets $A$ and $D$ of auxiliary qubits and checks, respectively, the event $A\subseteq\operatorname{supp}(Pe)$, $D\subseteq\operatorname{supp}(By)$ requires a physical fault in the support of each corresponding row of $P$ and $B$. By the bounded row and column weights, a union bound over the choices of these faults gives
    \[
        \Pr\bigl(
            A\subseteq\operatorname{supp}(Pe),\
            D\subseteq\operatorname{supp}(By)
        \bigr)
        \le C^{|A|+|D|}
            p_d^{|A|/C}p_m^{|D|/C}.
    \]
    Thus, the auxiliary noise is local stochastic with rates $p_d'=Cp_d^{1/C}$ and $p_m'=Cp_m^{1/C}$. For sufficiently small constant noise rates, \cref{thm:BLD} again applies, and we have, 
    \[
        \Pr\left[
            |Pe+\hat e'|_{\red'}>c_*|By|
        \right]
        \le O(n'e^{-\gamma d_*}),
    \]
    and again by \cref{eq:auxgaurantee} and $|By|\le C|y|$:
    \[
        \Pr\left[
            |e+\hat e|_{\red}>(C+C^2c_*)|y|
        \right]
        \le O(ne^{-\gamma d_*}),
    \]
    where we used $n'=\Theta(n)$.

\end{enumerate}
    The mapping to the auxiliary problem also takes $O(n)$ time by sparsity, and the total time taken is $O(n'+n)=O(n)$. As a result, the adversarial and stochastic guarantees are recovered except with different constant thresholds.
\end{proof}

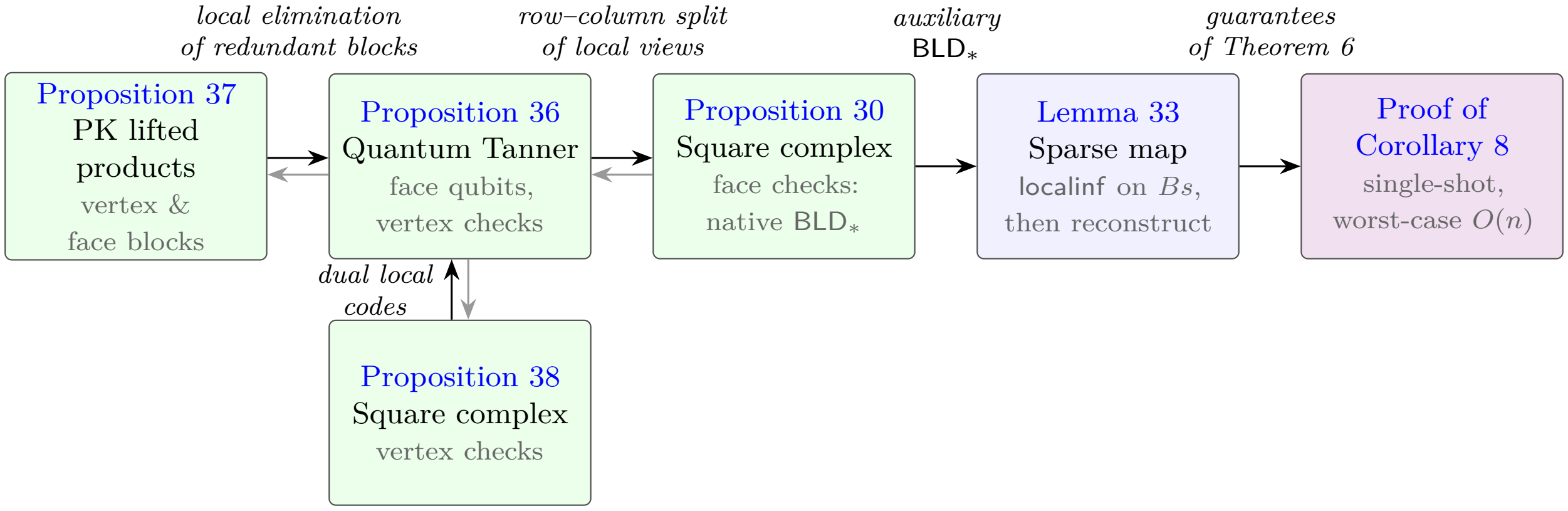
\begin{figure}[t]
\centering
\begin{tikzpicture}[
  font=\footnotesize,
  box/.style={draw=black!70, rounded corners=2pt, align=center, inner sep=3pt,
              text width=2.55cm, minimum height=1.95cm},
  code/.style={box, fill=green!8},
  lem/.style={box, fill=blue!6},
  thm/.style={box, fill=violet!12},
  arr/.style={-{Stealth[length=2.2mm]}, semithick},
  back/.style={arr, draw=black!40},
  elab/.style={font=\scriptsize\itshape, align=center, inner sep=1pt},
]
\node[code] (PK)   at (0,0)       {\cref{prop:pk-qt}\\ PK lifted products\\ {\scriptsize\color{black!60} vertex \& face blocks}};
\node[code] (QT)   at (3.42,0)    {\cref{prop:qt-square}\\ Quantum Tanner\\ {\scriptsize\color{black!60} face qubits, vertex checks}};
\node[code] (Face) at (6.84,0)    {\cref{prop:noisy-square}\\ Square complex\\ {\scriptsize\color{black!60} face checks: native $\BLD_*$}};
\node[code] (Vert) at (3.42,-2.6) {\cref{prop:sparse-families}\\ Square complex\\ {\scriptsize\color{black!60} vertex checks}};
\node[lem]  (Lem)  at (10.26,0)   {\cref{lem:sparsemap}\\ Sparse map\\ {\scriptsize\color{black!60} \procname{localinf} on $Bs$, then reconstruct}};
\node[thm]  (Cor)  at (13.68,0)   {\hyperref[pf:applications]{Proof of \cref*{cor:applications}}\\ {\scriptsize\color{black!60} single-shot, worst-case $O(n)$}};
\draw[arr]  ([yshift=2.5pt]PK.east)     -- ([yshift=2.5pt]QT.west);
\draw[back] ([yshift=-2.5pt]QT.west)    -- ([yshift=-2.5pt]PK.east);
\draw[arr]  ([yshift=2.5pt]QT.east)     -- ([yshift=2.5pt]Face.west);
\draw[back] ([yshift=-2.5pt]Face.west)  -- ([yshift=-2.5pt]QT.east);
\draw[arr]  ([xshift=-2.5pt]Vert.north) -- ([xshift=-2.5pt]QT.south);
\draw[back] ([xshift=2.5pt]QT.south)    -- ([xshift=2.5pt]Vert.north);
\draw[arr] (Face) -- (Lem);
\draw[arr] (Lem)  -- (Cor);
\path (PK.north) ++(0,0.08) coordinate (top);
\node[elab, anchor=south] at ($(PK.east |- top)!0.5!(QT.west |- top)$)    {local elimination\\ of redundant blocks};
\node[elab, anchor=south] at ($(QT.east |- top)!0.5!(Face.west |- top)$)  {row--column split\\ of local views};
\node[elab, anchor=south] at ($(Face.east |- top)!0.5!(Lem.west |- top)$) {auxiliary\\ $\BLD_*$};
\node[elab, anchor=south] at ($(Lem.east |- top)!0.5!(Cor.west |- top)$)  {guarantees\\ of \cref*{thm:BLD}};
\node[elab, anchor=east]  at ($(Vert.north)!0.5!(QT.south)+(-0.25,0)$)    {dual local\\ codes};
\end{tikzpicture}
\caption{A summary of sparse mappings between the different code families considered.}
\label{fig:sparseleitfaden}
\end{figure}

We now apply~\cref{lem:sparsemap} to the remaining code families and CSS sectors. In each case the auxiliary syndrome $Bs$ is computed classically from the measured syndrome. We obtain these sparse mappings using the technology of sparse chain homotopy equivalences, inspired by Hastings, Haah and O'Donnell~\cite[Appendix~A]{hastingsFiberBundleCodes2021} and Lin~\cite[Section~2.1]{linTransversalNonCliffordGates2024}. Lin observes that the constructions of~\cite{panteleevAsymptoticallyGoodQuantum2022,leverrierQuantumTannerCodes2022,dinurGoodQuantumLDPC2022} are all sparse chain homotopy equivalent~\cite[Section~4]{linTransversalNonCliffordGates2024}. 
We establish these homotopy equivalences via Gaussian elimination of the chain complex~\cite[Lemma~4.2]{barNatanFastKhovanovHomology2007}.
The resulting reductions are summarized in~\cref{fig:sparseleitfaden}.

\paragraph{Chain complexes and chain maps.}
To proceed, let us recap the view of a CSS code as a three-term chain complex $\cX\colon\cX_2\xrightarrow{\partial_2}\cX_1\xrightarrow{\partial_1}\cX_0$ over $\F_2$, with qubits $\cX_1$ and boundary maps satisfying $\partial_1\partial_2=0$. The two CSS sectors are identified as follows: the \emph{$\partial$-sector} (commonly the $Z$ error sector for us), with $H=\partial_1$ and $\cS=\operatorname{im}\partial_2$, and the \emph{$\delta$-sector} (usually the $X$ error sector for us), with $H=\partial_2^\top$ and $\cS=\operatorname{im}\partial_1^\top$. The logical spaces are: 
\begin{align*}
    \cL_Z(\cX) &= \frac{\ker\partial_1}{\im\partial_2} = H_1(\cX), \\ 
    \cL_X(\cX) &= \frac{\ker\partial_2^\top}{\im\partial_1^\top} = H^1(\cX).
\end{align*}
Now, consider two chain complexes $\cX$ and $\cX'$. A \emph{chain map} $\varphi\colon\cX\to\cX'$ consists of maps $\varphi_i\colon\cX_i\to\cX_i'$ with $\partial_i'\varphi_i=\varphi_{i-1}\partial_i$ for $i=1,2$. Diagrammatically, both squares commute:
\begin{center}
\begin{tikzpicture}[
  x=3.4cm, y=1.9cm,
  dmap/.style={-{Stealth[length=2mm]}, semithick, draw=black!70},
  cmap/.style={-{Stealth[length=2mm]}, semithick, draw=teal!70!black},
  lab/.style={font=\footnotesize},
  clab/.style={font=\footnotesize, text=teal!60!black},
  comm/.style={font=\scriptsize, text=black!55, align=center},
]
\node (A2) at (0,1) {$\cX_2$};
\node (A1) at (1,1) {$\cX_1$};
\node (A0) at (2,1) {$\cX_0$};
\node (B2) at (0,0) {$\cX_2'$};
\node (B1) at (1,0) {$\cX_1'$};
\node (B0) at (2,0) {$\cX_0'$};
\draw[dmap] (A2) -- node[above, lab] {$\partial_2$}  (A1);
\draw[dmap] (A1) -- node[above, lab] {$\partial_1$}  (A0);
\draw[dmap] (B2) -- node[below, lab] {$\partial_2'$} (B1);
\draw[dmap] (B1) -- node[below, lab] {$\partial_1'$} (B0);
\draw[cmap] (A2) -- node[right, clab] {$\varphi_2$} (B2);
\draw[cmap] (A1) -- node[right, clab] {$\varphi_1$} (B1);
\draw[cmap] (A0) -- node[right, clab] {$\varphi_0$} (B0);
\node[comm] at (0.55,0.5) {{\normalsize$\circlearrowright$}\\ $\partial_2'\varphi_2=\varphi_1\partial_2$};
\node[comm] at (1.55,0.5) {{\normalsize$\circlearrowright$}\\ $\partial_1'\varphi_1=\varphi_0\partial_1$};
\end{tikzpicture}
\end{center}

To see what a chain map does to the code, consider a $z\in\ker{\partial_1}$. It is transported under the map as $z'=\varphi_1 z$. The chain map commutation ensures that this is also in the kernel: $\partial_1'z' = \partial_1'(\varphi_1 z) = \varphi_0\partial_1 z =0$. Moreover, if we consider $z\in\cL_Z(\cX)$ to be a logical, and deform it by a stabilizer $z\mapsto z+\partial_2 u$ then $\varphi_1(z+\partial_2u) = \varphi_1 z + \varphi_1\partial_2 u = \varphi_1 z + \partial_2' \varphi_2 u$, thus changing it by a stabilizer. Thus, the chain map induces a well defined map on the logical data $\cL_Z(\cX) \to \cL_Z(\cX')$.

\paragraph{Homotopy equivalences.} Given two chain maps $f\colon\cX\to\cX'$ and $g\colon\cX\to\cX'$, let us recap the notion of a chain homotopy $\omega$ between them. We say that $f$ and $g$ are \emph{homotopic}, written $f\simeq g$, if there exists a chain homotopy $\omega$ consisting of maps $\omega_j\colon\cX_j \to \cX_{j+1}'$ such that $f-g = \omega \partial + \partial ' \omega$. For our three-term complexes, this means
\[
f_2-g_2=\omega_1\partial_2,\qquad
f_1-g_1=\partial_2'\omega_1+\omega_0\partial_1,\qquad
f_0-g_0=\partial_1'\omega_0 .
\]
Diagrammatically, each vertical difference is the sum of the paths through the dashed diagonals adjacent to it:
\begin{center}
\begin{tikzpicture}[
  x=3.4cm, y=1.9cm,
  dmap/.style={-{Stealth[length=2mm]}, semithick, draw=black!70},
  vmap/.style={-{Stealth[length=2mm]}, semithick, draw=black!45},
  hmap/.style={-{Stealth[length=2mm]}, semithick, dashed, draw=teal!70!black},
  lab/.style={font=\footnotesize},
  vlab/.style={font=\footnotesize, text=black!60},
  hlab/.style={font=\footnotesize, text=teal!60!black},
]
\node (A2) at (0,1) {$\cX_2$};
\node (A1) at (1,1) {$\cX_1$};
\node (A0) at (2,1) {$\cX_0$};
\node (B2) at (0,0) {$\cX_2'$};
\node (B1) at (1,0) {$\cX_1'$};
\node (B0) at (2,0) {$\cX_0'$};
\draw[dmap] (A2) -- node[above, lab] {$\partial_2$}  (A1);
\draw[dmap] (A1) -- node[above, lab] {$\partial_1$}  (A0);
\draw[dmap] (B2) -- node[below, lab] {$\partial_2'$} (B1);
\draw[dmap] (B1) -- node[below, lab] {$\partial_1'$} (B0);
\draw[vmap] (A2) -- node[right, vlab] {$f_2-g_2$} (B2);
\draw[vmap] (A1) -- node[right, vlab] {$f_1-g_1$} (B1);
\draw[vmap] (A0) -- node[right, vlab] {$f_0-g_0$} (B0);
\draw[hmap] (A1) -- node[pos=0.5, below right=1pt, hlab] {$\omega_1$} (B2);
\draw[hmap] (A0) -- node[pos=0.5, below right=1pt, hlab] {$\omega_0$} (B1);
\end{tikzpicture}
\end{center}

Now, consider two chain maps $\varphi:\cX\to \cX'$ and $\psi:\cX'\to \cX$. We want to establish the notion of \emph{homotopy equivalence}. These two chain complexes are said to be homotopy equivalent iff the map $\psi\varphi: \cX\to \cX$ is homotopic to the identity $\Id_\cX$, and the map $\varphi\psi\colon \cX'\to\cX'$ is homotopic to the identity $\Id_{\cX'}$. To see the significance of this, consider the condition implied by homotopy equivalence: 
\[
\Id + \psi\varphi = \partial_2\omega_1 + \omega_0\partial_1.
\]
Let us apply it to a logical $z\in\cL_Z(\cX)$: we get $z + \psi\varphi(z) = \partial_2\omega_1 z + 0$. Reorganizing, 
\[
(\psi\varphi)z  = z + \underbrace{\partial_2(\omega_1)z}_{\text{stabilizer}},
\]
thus, the logical is preserved in the $\psi\varphi$ round-trip up to a stabilizer. As a result, the induced map on the logical data is precisely the identity. The homotopy condition captures the fact that the round-trip can differ up to stabilizers.

Further, chain maps and subsequent homotopies are \emph{sparse} if all their components are LDPC, and $\cX,\cX'$ are \emph{sparsely homotopy equivalent} if there are sparse chain maps $\varphi,\psi$ and sparse homotopies $\psi\varphi\simeq\Id_{\cX}$ and $\varphi\psi\simeq\Id_{\cX'}$. Strictly speaking, for decoding purposes, we only require the homotopy identities on the qubits, i.e., for $\omega\colon\psi\varphi\simeq\Id_{\cX}$,
\[
\psi_1\varphi_1 + \Id = \partial_2 \omega_1 + \omega_0\partial_1,
\]
and similarly for $\varphi\psi\simeq\Id_{\cX'}$. The following is a trivial observation noting that a sparse homotopy equivalence between two CSS complexes gives us sparse check mappings in both directions, rendering the decoding problem transferable.

\begin{lemma}[Homotopy equivalences give sparse maps]\label{lem:homotopy-sparse}
Let $\varphi\colon\cX\to\cX'$ and $\psi\colon\cX'\to\cX$ be sparse chain maps and $\omega\colon\psi\varphi\simeq\Id_{\cX}$ a sparse homotopy, with $n'=\Theta(n)$. Then:
\begin{enumerate}
    \item[(i)] $(P,B,R_0,R_1):=(\varphi_1,\varphi_0,\omega_0,\psi_1)$ is a sparse map from the $\partial$-sector of $\cX$ to the $\partial$-sector of $\cX'$;
    \item[(ii)] $(P,B,R_0,R_1):=(\psi_1^\top,\psi_2^\top,\omega_1^\top,\varphi_1^\top)$ is a sparse map from the $\delta$-sector of $\cX$ to the $\delta$-sector of $\cX'$.
\end{enumerate}
In particular, a sparse homotopy equivalence between $\cX$ and $\cX'$ gives sparse maps in both directions, in both CSS sectors.
\end{lemma}
\begin{proof}
For (i), \cref{eq:sparse-commute} is the chain map identity $\partial_1'\varphi_1=\varphi_0\partial_1$, \cref{eq:sparse-recon} follows from $\Id+\omega_0\partial_1+\psi_1\varphi_1=\partial_2\omega_1$, and \cref{eq:sparse-faithful} follows from $\psi_1\partial_2'=\partial_2\psi_2$. Transposing these three identities gives
\[
\partial_2'^\top\psi_1^\top=\psi_2^\top\partial_2^\top,\qquad
\Id+\omega_1^\top\partial_2^\top+\varphi_1^\top\psi_1^\top=\partial_1^\top\omega_0^\top,\qquad
\varphi_1^\top\partial_1'^\top=\partial_1^\top\varphi_0^\top,
\]
which are~\crefrange{eq:sparse-commute}{eq:sparse-faithful} for (ii). Transposition exchanges $\rw$ and $\cw$, so it preserves sparsity. The last claim follows by exchanging the roles of $\cX$ and $\cX'$.
\end{proof}

Now, to find sparse chain mappings, our objective will be finding sparse homotopy equivalences. To do so, we will find it useful to go through the language of Gaussian elimination over a chain complex.

\paragraph{Gaussian elimination on chain complexes.} Let $\cX=(\cX_\bullet,\partial)$ be a chain complex over $\F_2$. Suppose that for some degree $i$ there exists a vector space $U$
and linear maps
\[
    j:U\longrightarrow \cX_i,\qquad
    r:\cX_{i-1}\longrightarrow U
\]
satisfying
\[
    r\partial_i j=\Id_U.
\]
Diagrammatically, 
\begin{center}
    \begin{tikzpicture}[
  baseline=(current bounding box.center),
  x=3.2cm, y=1.7cm,
  dmap/.style={-{Stealth[length=2mm]}, semithick, draw=black!70},
  cmap/.style={-{Stealth[length=2mm]}, semithick, draw=teal!70!black},
  lab/.style={font=\footnotesize},
  clab/.style={font=\footnotesize, text=teal!60!black},
  comm/.style={font=\scriptsize, text=black!55, align=center},
]
\node (Xi)  at (0,1) {$\cX_i$};
\node (Xim) at (1,1) {$\cX_{i-1}$};
\node (U1)  at (0,0) {$U$};
\node (U0)  at (1,0) {$U$};
\draw[dmap] (Xi)  -- node[above, lab] {$\partial_i$} (Xim);
\draw[dmap] (U1)  -- node[left, lab]  {$j$} (Xi);
\draw[dmap] (Xim) -- node[right, lab] {$r$} (U0);
\draw[cmap] (U1)  -- node[below, clab] {$\Id_U$} (U0);
\node[comm] at (0.5,0.5) {{\normalsize$\circlearrowright$}\\ $r\partial_ij=\Id_U$};
\end{tikzpicture}.
\end{center}
Define the reduced complex $\overline{\cX}$ by
\[
    \overline{\cX}_k:=
    \begin{cases}
        \ker(r\partial_i), & k=i,\\
        \ker r, & k=i-1,\\
        \cX_k, & \text{otherwise},
    \end{cases}
\]
with the differentials inherited from $\cX$. We will show that the original complex $\cX$ can be decomposed in the following fashion:
\begin{center}
\begin{tikzpicture}[
  baseline=(current bounding box.center),
  x=3cm, y=1.1cm,
  dmap/.style={-{Stealth[length=2mm]}, semithick, draw=black!70},
  cmap/.style={-{Stealth[length=2mm]}, semithick, draw=teal!70!black},
  lab/.style={font=\footnotesize},
  clab/.style={font=\footnotesize, text=teal!60!black},
  note/.style={font=\scriptsize\itshape, text=black!55},
]
\node (Ut) at (0,1.6) {$U$};
\node (Us) at (1,1.6) {$U$};
\draw[cmap] (Ut) -- node[above, clab] {$\Id_U$} (Us);
\node[note, text=teal!60!black] (cl) at (0.5,1.22) {contractible};
\begin{scope}[on background layer]
  \node[draw=teal!60!black, dashed, rounded corners=4pt, fill=teal!5, inner sep=5pt, fit=(Ut)(Us)(cl)] {};
\end{scope}
\node at (0,0.6) {$\oplus$};
\node at (1,0.6) {$\oplus$};
\node (L)   at (-0.62,0) {$\cdots$};
\node (Xb)  at (0,0)     {$\overline{\cX}_i$};
\node (Xbm) at (1,0)     {$\overline{\cX}_{i-1}$};
\node (R)   at (1.62,0)  {$\cdots$};
\draw[dmap] (L)   -- (Xb);
\draw[dmap] (Xb)  -- node[above, lab] {$\partial_i|_{\overline{\cX}_i}$} (Xbm);
\draw[dmap] (Xbm) -- (R);
\node[note] at (0.5,-0.42) {reduced complex $\overline{\cX}$};
\end{tikzpicture}
\end{center}

Formally:
\begin{lemma}[Sparse Gaussian elimination]
\label{lem:sparse-gaussian-elimination}
There is a
chain isomorphism
\[
    \cX\cong\overline{\cX}\oplus
    \left(U\xrightarrow{\Id_U}U\right),
\]
where the second summand is supported in degrees $i$ and $i-1$ and is contractible. In particular, there are chain maps
$\varphi:\cX\to\overline{\cX}$ and $\psi:\overline{\cX}\to \cX$ satisfying
\[
    \varphi\psi=\Id_{\overline{\cX}},
    \qquad
    \psi\varphi\simeq \Id_{\cX}.
\]
\end{lemma}

\begin{proof}
We use the following elementary splitting. If $j\colon U\to V$ and $q\colon V\to U$ satisfy $qj=\Id_U$, i.e., 
\[
\begin{tikzpicture}[
  baseline=(U1.base),
  x=1.7cm,
  dmap/.style={-{Stealth[length=2mm]}, semithick, draw=black!70},
  cmap/.style={-{Stealth[length=2mm]}, semithick, draw=teal!70!black},
  lab/.style={font=\footnotesize},
  clab/.style={font=\footnotesize, text=teal!60!black},
]
\node (U1) at (0,0) {$U$};
\node (V)  at (1,0) {$V$};
\node (U2) at (2,0) {$U$};
\draw[dmap] (U1) -- node[above, lab] {$j$} (V);
\draw[dmap] (V)  -- node[above, lab] {$q$} (U2);
\draw[cmap] (U1.south) to[bend right=35] node[below, clab] {$\Id_U$} (U2.south);
\end{tikzpicture}
\qquad\Longrightarrow\qquad
V=\ker q\oplus j(U),
\]
since every $v\in V$ decomposes as $v=(v+jqv)+jqv$ with $q(v+jqv)=0$, and $\ker q\cap j(U)=0$. Applying this to,
\begin{center}
    \begin{tikzpicture}[
  baseline=(current bounding box.center),
  x=2.6cm, y=1.7cm,
  dmap/.style={-{Stealth[length=2mm]}, semithick, draw=black!70},
  cmap/.style={-{Stealth[length=2mm]}, semithick, draw=teal!70!black},
  lab/.style={font=\footnotesize},
  clab/.style={font=\footnotesize, text=teal!60!black},
  comm/.style={font=\scriptsize, text=black!55, align=center},
]
\node (Ld)  at (-1.55,1) {$\cdots$};
\node (Xip) at (-1,1)    {$\cX_{i+1}$};
\node (Xi)  at (0,1)     {$\cX_i$};
\node (Xim) at (1,1)     {$\cX_{i-1}$};
\node (Xi2) at (2,1)     {$\cX_{i-2}$};
\node (Rd)  at (2.55,1)  {$\cdots$};
\node (U1)  at (0,0) {$U$};
\node (U0)  at (1,0) {$U$};
\draw[dmap] (Ld)  -- (Xip);
\draw[dmap] (Xip) -- node[above, lab] {$\partial_{i+1}$} (Xi);
\draw[dmap] (Xi)  -- node[above, lab] {$\partial_i$} (Xim);
\draw[dmap] (Xim) -- node[above, lab] {$\partial_{i-1}$} (Xi2);
\draw[dmap] (Xi2) -- (Rd);
\draw[dmap] (U1)  -- node[left, lab]  {$j$} (Xi);
\draw[dmap] (Xim) -- node[right, lab] {$r$} (U0);
\draw[cmap] (U1)  -- node[below, clab] {$\Id_U$} (U0);
\node[comm] at (0.5,0.5) {{\normalsize$\circlearrowright$}\\ $r\partial_ij=\Id_U$};
\end{tikzpicture}
\end{center}

the identity $r\partial_i j=\Id_U$ gives the direct-sum
decompositions
\[
\begin{aligned}
    \cX_i
    &=\ker(r\partial_i)\oplus j(U),\\
    \cX_{i-1}
    &=\ker r\oplus\partial_i j(U).
\end{aligned}
\]
Using these, and identifying the second summand with $U$: 
\begin{alignat*}{2}
    \overline{\cX}_i\oplus U&\longrightarrow\cX_i, &\qquad (x,u)&\longmapsto x+j(u),\\
    \overline{\cX}_{i-1}\oplus U&\longrightarrow\cX_{i-1}, &\qquad (y,u)&\longmapsto y+\partial_ij(u).
\end{alignat*}
We can show that these decompositions respect the chain boundary maps. First, since $\partial_i\partial_{i+1}=0$, we have, 
\[
\operatorname{im}(\partial_{i+1}) \subseteq \ker(r\partial_i)=\overline{\cX}_i.
\]
Moreover, 
\[
\partial_i(\overline{\cX}_i) \subseteq \ker(r) = \overline{\cX}_{i-1},
\]
and lastly, $\partial_{i-1}\partial_i j(U) = 0$. Thus, in this decomposition we have:
\[
\cX_{i+1}
\xrightarrow{\left(\begin{smallmatrix}\bar\partial_{i+1}\\ 0\end{smallmatrix}\right)}
\overline{\cX}_i\oplus U
\xrightarrow{\left(\begin{smallmatrix}\bar\partial_i & 0\\ 0 & \Id_U\end{smallmatrix}\right)}
\overline{\cX}_{i-1}\oplus U
\xrightarrow{\left(\begin{smallmatrix}\bar\partial_{i-1} & 0\end{smallmatrix}\right)}
\cX_{i-2}.
\]
Equivalently, we can represent this as:
\begin{center}
\begin{tikzpicture}[
  x=2.3cm, y=1.35cm,
  dmap/.style={-{Stealth[length=2mm]}, semithick, draw=black!70},
  cmap/.style={-{Stealth[length=2mm]}, semithick, draw=teal!70!black},
  lab/.style={font=\footnotesize},
  clab/.style={font=\footnotesize, text=teal!60!black},
]
\node (T0) at (0,1) {$\cX_{i+1}$};
\node (T1) at (1,1) {$\overline{\cX}_i$};
\node (T2) at (2,1) {$\overline{\cX}_{i-1}$};
\node (T3) at (3,1) {$\cX_{i-2}$};
\node (B0) at (0,0) {$0$};
\node (B1) at (1,0) {$U$};
\node (B2) at (2,0) {$U$};
\node (B3) at (3,0) {$0$};
\node at (1,0.5) {$\oplus$};
\node at (2,0.5) {$\oplus$};
\draw[dmap] (T0) -- node[above, lab] {$\bar\partial_{i+1}$} (T1);
\draw[dmap] (T1) -- node[above, lab] {$\bar\partial_i$}     (T2);
\draw[dmap] (T2) -- node[above, lab] {$\bar\partial_{i-1}$} (T3);
\draw[dmap] (B0) -- (B1);
\draw[cmap] (B1) -- node[above, clab] {$\Id_U$} (B2);
\draw[dmap] (B2) -- (B3);
\end{tikzpicture}
\end{center}
Thus, we have a chain isomorphism:
\[
\cX \cong \overline{\cX} \oplus\left(U \xrightarrow{\Id_U} U\right).
\]
The second summand is contractible, with contracting homotopy $\Id_U$ from degree $i-1$ to degree $i$. Let $\varphi$ be the projection onto $\overline{\cX}$ along this decomposition and $\psi$ the inclusion. Both are chain maps, since the decomposition is one of chain complexes, and $\varphi\psi=\Id_{\overline{\cX}}$. Moreover, $\psi\varphi+\Id_{\cX}$ is the projection onto the contractible summand, which equals $jr\partial_i$ in degree $i$, $\partial_ijr$ in degree $i-1$, and vanishes otherwise. Hence, with $\omega_{i-1}:=jr\colon\cX_{i-1}\to\cX_i$ and $\omega_k:=0$ for $k\neq i-1$,
\[
\psi\varphi+\Id_{\cX}=\partial\omega+\omega\partial,
\]
so $\psi\varphi\simeq\Id_{\cX}$. Finally, the chain isomorphism and its inverse are assembled from $j$, $r$, $\partial_i$ and the coordinate maps of the surviving spaces: the $U$-coordinates are extracted by $r\partial_i$ and $r$, and included by $j$ and $\partial_ij$. Under the stated sparsity assumptions, the isomorphism, its inverse, $\varphi$, $\psi$ and $\omega$ are therefore sparse.
\end{proof}
Physically, Gaussian elimination amounts to identifying and discarding auxiliary ancillas without changing the logical data. To see this, first note that an elimination depends on the degree:
\begin{enumerate}
    \item[1.] A degree two elimination corresponds to $U$ having copies of: 
    \[
    \F_2 \xrightarrow{1} \F_2 \xrightarrow{0} \F_2 
    \] 
    which is a $Z$ stabilizer, aka $\ket{0}$. 
    \item[2.] Similarly, a degree one elimination has: 
  \[
    \F_2 \xrightarrow{0} \F_2 \xrightarrow{1} \F_2 
    \] 
    corresponding to discarding $\ket{+}$ ancillas.
\end{enumerate}
That is, Gaussian elimination can alternatively be viewed as physically applying Clifford circuits to discard some product ancillas. Now, we are ready to finish the decoder's argument by analyzing the remaining code families. 

\paragraph{Quantum Tanner codes.}
Leverrier and Z\'emor~\cite{leverrierQuantumTannerCodes2022} construct good qLDPC codes on the same four-fold left-right Cayley complex as before (the quadripartite version of~\cite[Section~3.2]{leverrierQuantumTannerCodes2022}), however with qubits on the faces $F$. Let $V_0=V_{00}\sqcup V_{11}$ and $V_1=V_{01}\sqcup V_{10}$. In one CSS sector, the stabilizers at vertices of $V_0$ span the local tensor code $C_A\otimes C_B$ on the incident faces, and the checks at vertices of $V_1$ span $C_A^\perp\otimes C_B^\perp$. The other sector interchanges the vertex parities and dualizes the local codes. We use bases of the local check and stabilizer spaces. Under the usual choices of constituent expanders and local codes with constant relative distance and two-sided product expansion~\cite{kalachevTwosidedRobustlyTestable2022} (as used in~\cite{GuSingleShot}), these codes have parameters $[[n,\Theta(n),\Theta(n)]]$~\cite{leverrierQuantumTannerCodes2022}, where $n=\Delta^2|\Gamma|$ in the underlying group $\Gamma$. More precisely, we choose the local codes so that both the pair $(C_A,C_B)$ and its dual pair $(C_A^\perp,C_B^\perp)$ have distance at least $d_1=\Omega(\Delta)$ and robustness at least $d_2=\Omega(\Delta)$ in the sense of~\cite[Definition~2.8]{dinurGoodQuantumLDPC2022}. For underlying graphs that are Ramanujan, we have, $\lambda=O(\sqrt{\Delta})$, so for sufficiently large fixed $\Delta$ the margin in~\cref{prop:noisy-square} holds for both pairs.

We write $\mathsf{QT}(C_A,C_B)$ for the chain complex of this quantum Tanner code, defined as a function of the input local codes $C_A$ and $C_B$. The space $\mathsf{QT}_2$ has a local basis of tensor codes $C_A\otimes C_B$ at each vertex of $V_0$, and $\partial_2$ places the corresponding tensor codeword on the incident faces; $\mathsf{QT}_1=\F_2^F$; and $\partial_1$ computes, at each $v\in V_1$, the local syndrome $H_v(e|_{F(v)})$ with respect to a basis of $C_A^\perp\otimes C_B^\perp$, where $F(v)$ is the set of faces incident to $v$. Thus the $\partial$-sector has its checks at $V_1$, and
\[
\ker H_v=C_A\otimes\F_2^{\Delta}+\F_2^{\Delta}\otimes C_B .
\]
Similarly, let $\mathsf{SC}(C_A,C_B)$ denote the chain complex of the square complex code displayed in its construction above, with $\partial_2=H_Z^\top$ and $\partial_1=H_X$: its $\partial$-sector is the face-check sector of~\cref{prop:noisy-square}, and its $\delta$-sector is the vertex-check sector. For a vertex $w$ and a local tensor codeword $z$, we write $z_{[w]}$ for the corresponding element of the second chain group supported at $w$.

\begin{proposition}[Quantum Tanner $\simeq$ square complex codes]\label{prop:qt-square}
For any local codes $C_A,C_B$, the complexes $\mathsf{QT}(C_A,C_B)$ and $\mathsf{SC}(C_A^\perp,C_B^\perp)$ are sparsely homotopy equivalent.
\end{proposition}

We show this by using Gaussian elimination to reduce both the $\mathsf{QT}$ and $\mathsf{SC}$ complexes to a common one. The proof is in \nameref{sec:suppproofs}.

\paragraph{Good lifted product codes.}
We consider the good non-Abelian lifted product~\cite{panteleevQuantumLDPCCodes2022} codes of~\cite{panteleevAsymptoticallyGoodQuantum2022} in the form described in~\cite[Section~7]{leverrierEfficientDecodingConstant2023}. These are lifted products of two classical Tanner codes over the group algebra $\F_2[\Gamma]$, with full-row-rank local parity-check matrices $h_A,h_B$ and their translates $H_A,H_B$. In this paragraph we follow the notation of~\cite{leverrierEfficientDecodingConstant2023}, so $H_A,H_B$ denote these translates rather than the local parity-check matrices of the square complex construction. The local-code rates and Cayley expanders are chosen as in the good-code construction, and we take the local codes to satisfy the stronger two-sided product-expansion and distance conditions of the quantum Tanner argument above. Such pairs can be chosen by~\cite{kalachevTwosidedRobustlyTestable2022} (see also~\cite[Theorem~2.10]{dinurGoodQuantumLDPC2022}). The claim here is for these good instances, not for arbitrary choices satisfying only the original distance theorem of~\cite{panteleevAsymptoticallyGoodQuantum2022}.

We write $\mathsf{LP}$ for the chain complex of the lifted product code, in the notation of~\cite[Section~7]{leverrierEfficientDecodingConstant2023}: $\mathsf{LP}_2$ consists of the coefficients $U=(U_0,U_1)$ of the $\sigma_Z$-generators, $\mathsf{LP}_1$ of the qubits, with blocks $e=(e_{AB},e_{00},e_{01},e_{10},e_{11})$, and $\mathsf{LP}_0$ of the $\sigma_X$-generators. Thus $\partial_1e=(T_0,T_1)$ is the syndrome of~\cite[Section~7.3]{leverrierEfficientDecodingConstant2023}, and $\partial_2U$ is the stabilizer of~\cite[Section~7.1]{leverrierEfficientDecodingConstant2023}. Let $g_A$ be a full-row-rank parity-check matrix of $(\ker h_A)^\perp$ and $G_A$ its translate, and define $g_B,G_B$ analogously, so that $g_Ah_A^\top=G_AH_A^\top=g_Bh_B^\top=G_BH_B^\top=0$~\cite[Section~7.2]{leverrierEfficientDecodingConstant2023}. The quantum Tanner code of~\cite[Section~7.2]{leverrierEfficientDecodingConstant2023} has local codes $C_A=\ker g_A$ and $C_B=\ker h_B$. We write $\mathsf{QT}$ for its complex, with qubits the $AB$ block, stabilizers $\partial_2'U'=h_A^\top U_0'G_B+H_A^\top U_1'g_B$ and syndrome $\partial_1'a=(g_Aah_B^\top,\,G_AaH_B^\top)$.

\begin{proposition}[Lifted products and quantum Tanner codes]\label{prop:pk-qt}
The decoding problems of $\mathsf{LP}$ admit sparse maps to those of $\mathsf{QT}$ in both CSS sectors.
\end{proposition}
Thus, we combine this with~\cref{prop:qt-square} and composition of sparse maps to complete our arguments. The proof can be found in \nameref{sec:suppproofs}.

\begin{proposition}[Sparse maps between codes]\label{prop:sparse-families}
Assume that both $(C_A,C_B)$ and $(C_A^\perp,C_B^\perp)$ satisfy the distance and robustness margin of~\cref{prop:noisy-square}. Then each of the following admits a sparse map to the face-check sector of a square complex code satisfying~\cref{prop:noisy-square}:
\begin{enumerate}
    \item[(1)] both CSS sectors of the quantum Tanner code $\mathsf{QT}(C_A,C_B)$;
    \item[(2)] the vertex-check sector of the square complex code $\mathsf{SC}(C_A,C_B)$;
    \item[(3)] both CSS sectors of the lifted product codes $\mathsf{LP}$.
\end{enumerate}
Consequently, the decoder of~\cref{lem:sparsemap} achieves the single-shot guarantees of~\cref{thm:BLD} in these sectors, with $d_*=\Theta(n)$ and worst-case runtime $O(n)$.
\end{proposition}

\begin{proof}
(1) By~\cref{prop:qt-square} and~\cref{lem:homotopy-sparse}(i), the $\partial$-sector of $\mathsf{QT}(C_A,C_B)$ maps to the $\partial$-sector of $\mathsf{SC}(C_A^\perp,C_B^\perp)$, which is a face-check sector. The $\delta$-sector of $\mathsf{QT}(C_A,C_B)$ has its checks at $V_0$, spanning $C_A\otimes C_B$, and its stabilizers at $V_1$. It is therefore the $\partial$-sector of the quantum Tanner complex with local codes $C_A^\perp,C_B^\perp$ and the roles of $V_0$ and $V_1$ exchanged~\cite{leverrierQuantumTannerCodes2022}. Every face also has exactly one vertex in $V_{00}$ and one in $V_{11}$, and every edge has exactly one endpoint in $V_0$, so the proof of~\cref{prop:qt-square} applies verbatim with $V_{00},V_{11}$ in place of $V_{01},V_{10}$. This maps the $\delta$-sector to the face-check sector of $\mathsf{SC}(C_A,C_B)$.

(2) Applying~\cref{prop:qt-square} to the local codes $C_A^\perp,C_B^\perp$ gives a sparse homotopy equivalence between $\mathsf{SC}(C_A,C_B)$ and $\mathsf{QT}(C_A^\perp,C_B^\perp)$. By~\cref{lem:homotopy-sparse}(ii), the vertex-check sector of $\mathsf{SC}(C_A,C_B)$, its $\delta$-sector, maps to the $\delta$-sector of $\mathsf{QT}(C_A^\perp,C_B^\perp)$. By (1) for these local codes, the latter maps to the face-check sector of $\mathsf{SC}(C_A^\perp,C_B^\perp)$, and we compose the two maps by~\cref{prop:sparseproperties}(6). This recovers the pairing of~\cite[Section~4.2, Theorem~4.2]{dinurGoodQuantumLDPC2022}, which decodes the vertex-check sector using a decoder for the face-check sector with dual local codes.

(3) By~\cref{prop:pk-qt} and~\cref{lem:homotopy-sparse}, both sectors of the lifted product code map to the corresponding sectors of its quantum Tanner code, whose local codes satisfy the margins; we compose with (1).

In each case the target satisfies~\cref{prop:noisy-square}, with scale $T'=\Theta(n)$, and has distance $d'=\Theta(n)$~\cite[Section~3.4]{dinurGoodQuantumLDPC2022}. All block lengths are $\Theta(|\Gamma|)$ and compositions of sparse maps are sparse, so~\cref{lem:sparsemap} applies with $d_*=\min\{T',d'-1\}=\Theta(n)$.
\end{proof}

\phantomsection\label{pf:applications}
\begin{proof}[Proof of~\cref{cor:applications}]
\Cref{prop:noisy-qe,prop:noisy_lh,prop:noisy-square} establish noisy bounded local descent directly, with constant $b$, $\eta=1/b$ and $c_*$. The distance bounds for these constructions give $d=\Omega(T)$~\cite{leverrierQuantumExpanderCodes2015,lin2022goodquantumldpccodes,dinurGoodQuantumLDPC2022}, so that $d_*=\min\{T,d-1\}=\Theta(T)$. The result then follows from~\cref{thm:BLD} for both sectors of quantum expander codes and lossless balanced products, and for the face-check sector of square complex codes. For the vertex-check sector of square complex codes and both sectors of quantum Tanner and good lifted product codes (with the local-code choices specified above), \cref{prop:sparse-families} gives sparse maps to face-check sectors satisfying~\cref{prop:noisy-square}, with auxiliary effective scale $\Theta(n)$. \Cref{lem:sparsemap} transfers both the stochastic and adversarial single-shot guarantees of~\cref{thm:BLD} to these codes, including the worst-case linear time bound. In particular, the scale is $d_*=\Theta(\sqrt n)$ for quantum expander codes and $d_*=\Theta(n)$ for the four good qLDPC families. All extra syndrome processing is classical, and in each case the only iterative decoding procedure is \textsf{localinf}.
\end{proof}

\bibliographystyle{alphalink} 
\bibliography{refs}

\section{Omitted proofs}\label{sec:suppproofs}

\subsection{Proof of expected noisy linear time} 
We now complete the proof of expected linear time complexity for the case with noisy syndrome measurements. The key will be to organize the search for windows in a more clever fashion, since we might need to retry windows at other checks if no window at a current check can be certified. 
\begin{proof}[Proof of~\cref{cl:noisylineartime}]
Let $q=q_{\rm LC}$ and the window scale be $R=d_*$. As in the noiseless case, certification and inference on a $k$-qubit window cost $2^{O(k)}$ operations. We now, through a careful analysis of the procedure, control unsuccessful searches and repeated certification attempts. We describe a search implementation that terminates precisely when no certified pair remains, as is required for the noisy case.

Let $d_G=O(1)$ be the maximum degree of the qubit graph and define
\[
    F(s):=\bigcup_{c\in\supp(s)}\cN_{\cT}(c),
\]
to be the set of all qubits neighboring at least one currently active check. Also let $h:=\frac{1}{2q\Delta_v}.$ Let us first see how to construct the window search in a fashion that explores walks with sufficient local defect density. From each root $v$, consider walks such that one has at most $2R$ visits and at most $R$ distinct vertices without any repeated directed edge. Admit a walk if every prefix contains a fraction at least $h$ of visits in $F(s)$, counting multiplicity. That is, for the walk $v_1,v_2,\dots, v_j$ demand 
\[
\sum_{i=1}^\ell \1_{F(s)}(v_i) \geq h\ell ~\forall~ 1\leq\ell \leq j.
\]
Now, the visited set $W=\{v_1,v_2,\dots, v_j\}$ is tested for certification at every active center incident to $W$. First note that this search is complete---if there is a certifiable window, one can find it this way. Indeed, certification of a window $W$ requires:
\begin{align*}
    \Phi(W,s) &\leq q|s| - |W| \\ 
    \text{with } \Phi(W,s) &= -\log_\rho\left(\frac{\cZ_{W,c}(s;q)}{2^{|W|}}\right) \\ 
    \text{and } \cZ_{W,c}(s;q) &= \rho^{-q|s|}\sum_{f\in\cC(W,c)} \rho^{q\Delta_s(f) - |f|} \\ 
    \implies \sum_{f\in\cC(W,c)}\rho^{q\Delta_s(f) - |f|} &\geq (2\rho)^{|W|}.
\end{align*}
Since there are at most $2^{|W|}$ summands, some candidate satisfies $q\Delta_s(f)\geq |W|$. The qubits responsible for this correction must lie in $F(s)\cap W$. Now, since each qubit can affect at most $\Delta_v$ checks, $\Delta_s(f) \leq \Delta_v|F(s)\cap W|$, which combined with $\Delta_s(f)\geq |W|/q$ gives:
\[
    |F(s)\cap W|\geq\frac{|W|}{q\Delta_v} \geq  2h|W|.
\]
As a result, every certified window must contain a constant density of qubits neighboring active checks. Ok, now let us see how this window can be obtained by an allowed walk. For $|W|>1$, consider a depth-first tour of a spanning tree of $W$, viewed as a cyclic sequence of $L=2(|W|-1)$ visits $v_1,\ldots,v_L$. Every vertex in $W$ is visited at least once, so the fraction of visits belonging to $F(s)$ is at least
\[
    \frac{|F(s)\cap W|}{L}
    \ge \frac{2h|W|}{2(|W|-1)}
    \ge h.
\]
Hence the total walk has sufficient density. Now for the prefixes: define the partial sums
\[
    S_j := \sum_{i=1}^j \bigl(\1_{F(s)}(v_i)-h\bigr),
    \qquad S_0=0,
\]
and note that $S_L\ge 0$. Let $m$ be an index minimizing $S_j$, and rotate the tour to begin immediately after $v_m$, reading $v_{m+1},\dots, v_L, v_1,\dots, v_m$. Every partial sum of the rotated sequence is nonnegative: before wrapping around it is of the form $S_j-S_m\ge 0$, and after wrapping around it is of the form $S_L+S_j-S_m\ge 0$. Hence every prefix of the rotated walk contains at least a fraction $h$ of visits in $F(s)$, as required by the prefix-density condition. The rotated walk visits precisely the vertices of $W$ and traverses no directed edge more than once, so it satisfies all the admission conditions. Certified singletons are admitted directly. As a result, every certified window is represented by an admitted walk, establishing completeness of the search.

\emph{Scheduling searches.} Let us maintain a queue of roots, initially containing all qubits. When a root $v$ is removed from the queue, we perform a depth-first search of the admitted walks starting at $v$, pruning a branch whenever its prefix fails the density admission test. During this search, register $v$ at every check incident to an attempted walk, including those whose prefixes are rejected. If a certified window is found, terminate the search, perform inference within the window, and apply the resulting correction. Now, for every check whose syndrome value changes, add all roots registered at that check back to the queue. Registrations are retained throughout decoding, with duplicate registrations and queue entries suppressed.

To see that this scheduling is complete, note that both the prefix-density test and the window certification test depend only on the syndrome values at the registered checks. Thus, if a search from $v$ is unsuccessful, repeating it cannot yield a different outcome unless at least one of these checks changes. Registering checks incident to rejected prefixes ensures that previously pruned branches can also be explored when the relevant syndrome values change. On the other hand, a successful search necessarily changes the syndrome at its center check, which is registered at $v$, and hence schedules $v$ for another search.

Consequently, whenever the queue is empty, every root has completed an unsuccessful search whose registered syndrome values have not changed since that search. By completeness of the window search, no certified pair remains, and the decoder terminates.

\emph{Dense witnesses for search complexity.} Just like in the proof of~\cref{thm:LC}, let the error set and augmented history be:
\[
    P=\supp(e)\cup\{v(c):c\in\supp(y)\},
    \qquad
    \mathcal H=P\cup\bigcup_i W_i,
\]
where $W_i$ are the completed windows. Recall that $P$ is $p'$-bounded, with $p'=(1+\Delta_v)\max(p_d,p_m)$. By~\cref{lem:historyanalysis} and the componentwise telescoping argument therein, each component $B$ of $\mathcal H$ and the syndrome gains $\delta_i$ of the windows $W_i\subseteq B$ satisfy
\[
    |B|\leq q\Delta_v|P\cap B|,
    \qquad
    \sum_{i:W_i\subseteq B}\delta_i
    \leq\Delta_v|P\cap B|.
\]
Moreover, at every stage of decoding, each vertex of $F(s)$ lies within distance one of $\mathcal H$: an active check either has an initial fault anchor in $P$ or was changed by a completed window. Let us now consider any attempted walk rooted at $v$, with $j\geq2$ visits and visited set $W$. This had its parent prefix admitted, and hence contains at least $h(j-1)$ visits in $F(s)$. Since no directed edge is repeated, each vertex occurs at most $d_G+1$ times. It follows that
\[
    |F(s)\cap W|
    \geq\frac{h(j-1)}{d_G+1}
    \geq\frac{h|W|}{2(d_G+1)}.
\]
Now, consider attaching to $W$ all components of $\mathcal H$ meeting or adjacent to $W$ thus obtaining a connected set $J_W$ containing $v$. Each vertex of $F(s)\cap W$ is within distance one of $\mathcal H\cap J_W$, so
\[
    |W|\leq C_0|\mathcal H\cap J_W|,
    \qquad C_0:=\frac{2(d_G+1)^2}{h}.
\]
Summing the history bound over the components contained in $J_W$ gives
\[
    |J_W|
    \leq (1+C_0)q\Delta_v|P\cap J_W|.
\]
Thus $J_W$ is $\vartheta$-dense in $P$, for the constant
\[
    \vartheta:=\frac{1}{(1+C_0)q\Delta_v}.
\]
For singleton attempts the same bound holds whenever $J_W$ intersects $\mathcal H$; otherwise $|J_W|=1$. For each root $v$, define
\[
    X_v:=\max\left(
        \{1\}\cup
        \{|J|:v\in J,\ J\text{ connected},
        \ |P\cap J|\geq\vartheta|J|\}
    \right).
\]
Every attempted walk rooted at $v$ therefore satisfies $|J_W|\leq X_v$ and $j\leq(d_G+1)X_v$. By bounded degree, a complete search from $v$ costs at most $2^{O(X_v)}$, including certification and inference.

\emph{Repeated searches.} Now, any check registered at root $v$ is incident to an attempted window $W$ originally rooted at $v$. Since $|W|\leq X_v$, all such checks lie in the Tanner neighborhood of the radius-$X_v$ ball around $v$. There are at most $2^{O(X_v)}$ such checks. Furthermore, any completed window changing a check incident to $W$ belongs to a history component contained in $J_W$. Since every completed window has $\delta_i\geq1$, the total number of changes of this check is bounded by
\[
    \sum_{i:W_i\subseteq J_W}\delta_i
    \leq\Delta_v|P\cap J_W|
    \leq\Delta_v X_v.
\]
Each registered check can therefore result in rescheduling $v$ at most $O(X_v)$ times. Including the initial search, the total number of searches from $v$ is at most $2^{O(X_v)}$. The same bound controls its registration and notification complexity. Now, combining these with the cost of an individual search, there is a constant $K$ such that
\[
    t_{\rm dec}\leq O(n)+\sum_{v\in V}K^{X_v}.
\]
Here, the root-check registrations can be stored in lists indexed by both roots and checks. Duplicate registration tests may be performed by scanning the root's list, whose length is already bounded by $2^{O(X_v)}$. There are at most $O(n^2)$ distinct registrations, and depth-first search requires only polynomial temporary space.

\emph{Expected complexity.}
We now invoke the connected-set counting argument used in the noiseless case, with density $\vartheta$ instead of $\theta_{\rm LC}$. For a constant $C_G$ depending only on the
graph degree,
\[
    \Pr(X_v\geq j)
    \leq\frac{\lambda_s^j}{1-\lambda_s},
    \qquad
    \lambda_s:=C_G(p')^\vartheta,
    \quad j\geq2.
\]
Consequently, for sufficiently small constants $p_d,p_m$ such that $K\lambda_s<1$,
\[
    \E[K^{X_v}]=O(1).
\]
Summing over roots gives $\E[t_{\rm dec}]=O(n)$. Since the search terminates only upon exhaustion of all certified pairs, \cref{prop:deterministicguarantee} applies to the resulting correction. This proves the claim.
\end{proof}

\subsection{Proofs of bounded local descent}

We now complete the proofs of $\BLD_*$ of the three code families. Some of the results in this subsection are quite technical, relying heavily on code specific results in prior works~\cite{fawziConstantOverheadQuantum2018,lin2022goodquantumldpccodes,dinurGoodQuantumLDPC2022}. Nonetheless, the main idea is quite simple: we wish to establish that, if $|e|_{\red} < T$ and no constant size corrections reducing the noisy syndrome $s=He+\1_D$ exist, then one must have the measurement errors overwhelm the data errors, aka $|e|_{\red}\leq c\cdot |D|$.

First off, let's begin with quantum expander codes. 
\begin{proof}[Proof of \cref{prop:noisy-qe}]
Choose a minimum Hamming weight representative of $e$ modulo stabilizers, so that $|e|=|e|_{\red}\le T$. We use the noisy small-set-flip analysis of~\cite[Section 3.3]{fawziConstantOverheadQuantum2018}, which assures the existence of constants $\gamma_0 > 0$ and $\beta_0=1-8\delta,\beta_1=1-16\delta > 0$ whenever $\delta<1/16$ such that $|e|_{\red} \leq \gamma_0\sqrt n$ implies (\cite[Lemma 15]{fawziConstantOverheadQuantum2018})
\[
|He|\ge\frac{\beta_0d_-}{2}|e|_{\red}.
\]
This is precisely $\LC(\alpha,T)$ with 
\[
\alpha = \frac{\beta_0d_-}{2},~T = \lfloor \gamma_0\sqrt n\rfloor. 
\]
We will use the same $T$ for noisy bounded local descent. If $|e|_{\red}>c_*|D|$, the choice of $c_*$ gives, with $\beta = \beta_1/2$,
\[
|He|>\frac{2\beta_0}{\beta_1-\beta}|D|,
\]
and then~\cite[Proposition 14]{fawziConstantOverheadQuantum2018} shows the existence of a flip $f$, supported on a subset of a stabilizer generator, with $Hf\neq0$ and $\Delta_{He+\1_D}(f)\ge\beta|Hf|>0$. Such a flip has $1\le|f|\le\Delta_A+\Delta_B$ since it is check local, and satisfies our requirements. The same result holds in the other CSS sector by transposing the two factors. This proves the claim.
\end{proof}

Next up, we consider the lossless balanced products.

\begin{proof}[Proof of~\cref{prop:noisy_lh}]
Choose $x$ to be a representative of $e$ modulo stabilizers minimizing the normalized weight
\[
    \frac{|X_{10}|}{w_\downarrow} + \frac{|X_{01}|}{w_{\rightarrow}},
\]
where $X_{ij}$ denotes $V_{ij}\cap\supp(x)$. Locally, the four vertex types and their directional degrees are arranged as follows:
\begin{center}
\begin{tikzpicture}[
  x=4.4cm, y=2.5cm,
  font=\footnotesize,
  edge/.style={semithick, draw=black!45},
  stab/.style={circle, draw=black!60, fill=black!12, minimum size=6.5mm, inner sep=0pt},
  chk/.style={circle, draw=orange!80!black, fill=orange!20, minimum size=6.5mm, inner sep=0pt},
  qa/.style={rectangle, rounded corners=1.5pt, draw=blue!70!black, fill=blue!12, minimum size=6mm},
  qb/.style={rectangle, rounded corners=1.5pt, draw=teal!70!black, fill=teal!12, minimum size=6mm},
  deg/.style={font=\scriptsize, text=black!70},
  vlab/.style={align=center, inner sep=1pt},
]
\node[stab] (z)   at (0,1) {$z$};
\node[qa]   (q01) at (1,1) {};
\node[qb]   (q10) at (0,0) {};
\node[chk]  (c)   at (1,0) {};
\draw[edge] (z) -- (q01);
\draw[edge] (z) -- (q10);
\draw[edge] (q01) -- (c);
\draw[edge] (q10) -- (c);
\node[vlab, anchor=south] at ([yshift=1mm]z.north)   {$V_{00}$\\ stabilizers};
\node[vlab, anchor=south] at ([yshift=1mm]q01.north) {$V_{01}$\\ {\color{blue!70!black}$X_{01}$}};
\node[vlab, anchor=north] at ([yshift=-1mm]q10.south) {$V_{10}$\\ {\color{teal!70!black}$X_{10}$}};
\node[vlab, anchor=north] at ([yshift=-1mm]c.south)   {$V_{11}$\\ checks};
\path (z)   -- node[deg, above] {$w_\rightarrow$} node[deg, below] {$w_\leftarrow$} (q01);
\path (q10) -- node[deg, above] {$w_\rightarrow$} node[deg, below] {$w_\leftarrow$} (c);
\path (z)   -- node[deg, left]  {$w_\downarrow$}  node[deg, right] {$w_\uparrow$}   (q10);
\path (q01) -- node[deg, left]  {$w_\downarrow$}  node[deg, right] {$w_\uparrow$}   (c);
\end{tikzpicture}
\end{center}
For each stabilizer vertex $z\in V_{00}$ write:
\begin{align*}
    t_{10}(z)&:=|\cN(z)\cap X_{10}|,\\
    t_{01}(z)&:=|\cN(z)\cap X_{01}|.
\end{align*}
Since adding the neighborhood of any $z\in V_{00}$ is a stabilizer operation,
\[
    \frac{t_{10}(z)}{w_\downarrow}
    +\frac{t_{01}(z)}{w_\rightarrow}\leq 1.
\]
Moreover, by normalized minimality,
\[
    |e|_{\red}\leq |x|
    \leq\frac{\max(w_\downarrow,w_\rightarrow)}{\min(w_\downarrow,w_\rightarrow)}|e|_{\red}.
\]
By~\cite[Corollary~27]{lin2022goodquantumldpccodes}, the directional subgraphs inherit the lossless expansion of their constituent graphs. Choose $T=\Theta(n)$ sufficiently small that $|e|_{\red}\leq T$ implies
\begin{align*}
    |X_{10}|&<\min\left\{
        \frac{c_{\updownarrow}|V_{0*}|}{w_\uparrow},\,
        c_{\leftrightarrow}|V_{*0}|\right\},\\
    |X_{01}|&<\min\left\{
        \frac{c_{\leftrightarrow}|V_{*0}|}{w_\leftarrow},\,
        c_{\updownarrow}|V_{0*}|\right\}.
\end{align*}
Thus $X_{10}$ and $X_{01}$ lie within their respective forward expansion scales towards $V_{11}$, and their neighborhoods in $V_{00}$ lie within the expansion scales towards $V_{10}$ and $V_{01}$, respectively.
Let $s=He=Hx$ be the noiseless syndrome, and let $D\subseteq\supp(s)$ denote the hidden syndrome excitations.

\medskip
\noindent\emph{Partitioning the error support.}
Assign each erroneous qubit to one of its neighboring stabilizer vertices as follows. First, assign each qubit in $X_{01}$ to a neighboring vertex $z$ maximizing $t_{10}(z)$. Let $a_{01}(z)$ count the qubits assigned to $z$. We use the following elementary consequence of lossless expansion, whose proof is given below.

\begin{claim}\label{claim:lh_weighted_expansion}
Let $G=(U\sqcup V,\cE)$ be a bipartite graph with left degree $w$ and lossless expansion,
$|\cN(S)|\geq(1-\varepsilon)w|S|$ for all sufficiently small $S\subseteq U$.
Fix $X\subseteq V$ such that every vertex of $X$ has a neighbor and $\cN(X)$ is within the expansion scale.
Equip each $u\in U$ with a nonnegative weight $\omega_u$, and assign each vertex in $X$ to a neighbor of maximum weight (breaking ties arbitrarily).
Writing $t_u:=|\cN(u)\cap X|$ and letting $a_u$ denote the number of vertices assigned to $u$, we have
\[
    \sum_{u\in U}\omega_u(t_u-a_u)
    \leq \varepsilon w\sum_{u\in U}\omega_u.
\]
\end{claim}

By the claim, applied to the horizontal subgraph from $V_{00}$ to $V_{01}$ with weights $t_{10}(z)$,
\begin{align}
    \sum_z t_{10}(z)\bigl(t_{01}(z)-a_{01}(z)\bigr)
    &\leq \epsilon_{\leftrightarrow}w_{\rightarrow}\sum_z t_{10}(z)\notag\\
    &=\epsilon_{\leftrightarrow}w_{\rightarrow}w_{\uparrow}|X_{10}|.
    \label{eq:lh_weighted_horizontal}
\end{align}
Next, assign each qubit in $X_{10}$ to a neighboring stabilizer vertex maximizing $a_{01}(z)$. Let $a_{10}(z)$ count the qubits assigned to $z$. Applying the claim to the vertical subgraph from $V_{00}$ to $V_{10}$ with weights $a_{01}(z)$, we have
\begin{align}
    \sum_z a_{01}(z)\bigl(t_{10}(z)-a_{10}(z)\bigr)
    &\leq \epsilon_{\updownarrow}w_{\downarrow}\sum_z a_{01}(z)\notag\\
    &=\epsilon_{\updownarrow}w_{\downarrow}|X_{01}|.
    \label{eq:lh_weighted_vertical}
\end{align}
Here and below, all sums over $z$ are over $V_{00}$. Let $f_z$ denote the indicator vector of the set of qubits assigned to $z$. By construction, their supports partition $\supp(x)$, so that
\[
    \sum_z a_{10}(z)=|X_{10}|,\qquad
    \sum_z a_{01}(z)=|X_{01}|.
\]
Since $a_{ij}(z)\leq t_{ij}(z)$, normalized local minimality implies
\[
    \frac{a_{10}(z)}{w_\downarrow}
    +\frac{a_{01}(z)}{w_\rightarrow}\leq 1.
\]

\medskip
\noindent\emph{Counting syndrome incidences.}
Let
\[
    J:=w_\rightarrow|X_{10}|+w_\downarrow|X_{01}|
\]
be the total number of incidences between erroneous qubits and syndrome checks. By square completion (\cite[Lemma~25]{lin2022goodquantumldpccodes} and its symmetric versions), each pair of opposite-type qubits assigned to the same vertex $z$ determines two incidences at the check completing the square, which cancel in $Hf_z$. These pairs of incidences are disjoint: given an assigned qubit, its assignment vertex $z$, and an incident check, the opposite-type qubit completing the square is unique. After removing these pairs, the number of remaining incidences is
\[
    L:=J-2\sum_z a_{10}(z)a_{01}(z)\geq\frac{J}{2},
\]
where the inequality follows from normalized local minimality, which gives
\[
    2a_{10}(z)a_{01}(z)
    \leq \frac{w_\rightarrow a_{10}(z)+w_\downarrow a_{01}(z)}{2}.
\]
Further parity cancellations can only reduce the weight of $Hf_z$. Consequently,
\[
    \sum_z|Hf_z|\leq L.
\]
We next bound the number of remaining incidences at nonunique neighbors of the error. Let $C$ count all error--check incidences for which the check has another erroneous neighbor of the same type. By the unique-neighbor expansion estimate~\cite[Lemma~18]{lin2022goodquantumldpccodes},
\[
    C\leq 2\epsilon_{\leftrightarrow}w_\rightarrow|X_{10}|
        +2\epsilon_{\updownarrow}w_\downarrow|X_{01}|
    \leq 2\epsilon J.
\]
Let $Q$ count pairs of opposite-type error--check incidences at a common check that were not paired for cancellation above. By square completion at the syndrome check, each such pair corresponds to a pair of opposite-type erroneous neighbors of a unique vertex $z\in V_{00}$, not both assigned to that vertex. Hence
\begin{align*}
    Q&=\sum_z\bigl(t_{10}(z)t_{01}(z)-a_{10}(z)a_{01}(z)\bigr)\\
    &=\sum_z t_{10}(z)\bigl(t_{01}(z)-a_{01}(z)\bigr)
      +\sum_z a_{01}(z)\bigl(t_{10}(z)-a_{10}(z)\bigr)\\
    &\leq \epsilon_{\leftrightarrow}w_\rightarrow w_\uparrow|X_{10}|
        +\epsilon_{\updownarrow}w_\downarrow|X_{01}|\\
    &\leq \epsilon J,
\end{align*}
where we used~\cref{eq:lh_weighted_horizontal,eq:lh_weighted_vertical}, together with the parameter conditions $w_\uparrow\epsilon_{\leftrightarrow}\leq\epsilon$ and $\epsilon_{\updownarrow}\leq\epsilon$.

Let $U_{\mathrm{uniq}}$ denote the set of checks having exactly one erroneous neighbor in $\supp(x)$.
Every remaining incidence at a nonunique check either has another erroneous neighbor of the same type, and is thus counted in $C$, or has an opposite-type erroneous neighbor, with which it forms an unpaired pair counted in $Q$.
Each unpaired pair accounts for at most two remaining incidences. Since incidences at unique neighbors are never paired for cancellation, we conclude that
\[
    |U_{\mathrm{uniq}}|\geq L-C-2Q.
\]

\medskip
\noindent\emph{Noisy bounded local descent.}
Every check in $U_{\mathrm{uniq}}\setminus D$ is active in the noisy syndrome $s+\mathbf{1}_D$ and is toggled by exactly one of the flips $f_z$. Thus
\begin{align*}
    \sum_z\Delta_{s+\mathbf{1}_D}(f_z)
    &\geq 2|U_{\mathrm{uniq}}\setminus D|-\sum_z|Hf_z|\\
    &\geq L-2C-4Q-2|D|\\
    &\geq (1/2-8\epsilon)J-2|D|\\
    &\geq (1/2-8\epsilon)\min(w_\downarrow,w_\rightarrow)|e|_{\red}-2|D|,
\end{align*}
where the last inequality uses $J\geq\min(w_\downarrow,w_\rightarrow)|x|$ and $|x|\geq|e|_{\red}$. The coefficient $1/2-8\epsilon$ is positive under the assumed parameter conditions. Consequently, whenever $0<|e|_{\red}\leq T$ and $|e|_{\red}>c_*|D|$, some vertex $z$ yields a flip $f_z$ with strictly positive syndrome gain. Since $f_z$ is supported on the neighborhood of a single stabilizer vertex, it satisfies
\[
    1\leq |f_z|\leq w_\downarrow+w_\rightarrow=b.
\]
By integrality of the gain,
\[
    \Delta_{s+\mathbf{1}_D}(f_z)\geq 1\geq \frac{|f_z|}{b},
\]
which establishes $\BLD_*(b,1/b,c_*,T)$.  Reversing both constituent graphs exchanges $V_{00}$ and $V_{11}$, and reverses the directional degrees. The same argument applies to the other CSS sector.
\end{proof}

\begin{proof}[Proof of~\cref{claim:lh_weighted_expansion}]
For a subset $S\subseteq\cN(X)$, write $d_S(v):=|\cN(v)\cap S|$. The number of excess incidences from $S$ into $X$ is bounded by the total number of excess incidences from $S$, namely
\begin{align*}
    \sum_{u\in S}t_u-|\cN(S)\cap X|
    &=\sum_{v\in\cN(S)\cap X}(d_S(v)-1)\\
    &\leq\sum_{v\in\cN(S)}(d_S(v)-1)\\
    &=w|S|-|\cN(S)|\\
    &\leq\varepsilon w|S|.
\end{align*}
The last inequality follows from lossless expansion, since $S\subseteq\cN(X)$. For $\lambda\geq0$, consider the superlevel set
\[
    S_\lambda:=\{u\in\cN(X):\omega_u>\lambda\}.
\]
Every vertex of $X$ with a neighbor in $S_\lambda$ is assigned to a vertex in $S_\lambda$, by the maximum-weight assignment rule. Conversely, every vertex assigned to $S_\lambda$ has a neighbor in $S_\lambda$. Hence
\[
    \sum_{u\in S_\lambda}a_u=|\cN(S_\lambda)\cap X|,
\]
and the preceding bound gives
\[
    \sum_{u\in S_\lambda}(t_u-a_u)\leq\varepsilon w|S_\lambda|.
\]
Integrating over $\lambda\geq0$ yields
\begin{align*}
    \sum_{u\in U}\omega_u(t_u-a_u)
    &=\int_0^\infty\sum_{u\in S_\lambda}(t_u-a_u)\,d\lambda\\
    &\leq\varepsilon w\int_0^\infty|S_\lambda|\,d\lambda\\
    &=\varepsilon w\sum_{u\in\cN(X)}\omega_u\\
    &\leq\varepsilon w\sum_{u\in U}\omega_u,
\end{align*}
as required.
\end{proof}

\begin{proof}[Proof of~\cref{prop:noisy-square}]
Choose a representative $x$ of $e$ modulo stabilizers minimizing its edge-block weight, and let $L$ be its support on the geometric edges, with $t:=|L|=\|x\|_E$. In particular, $x$ is co-locally minimal in the sense of \cite[Definition 2.14]{dinurGoodQuantumLDPC2022}, and
\[
    t\le |e|_{\rm red}\le \ell t.
\]
Write $s=Hx+\1_D=He+\1_D$. Suppose for the sake of contradiction that no flip supported on the edges incident to a single vertex decreases $|s|$. For a geometric edge $a$, let $N(a)$ count the other edges in $L$ sharing a face with $a$. For a geometric vertex $v$, let $N(v)$ count the edges in $L$ that belong to a face incident to $v$ but are not themselves incident to $v$, and let $r(v):=|L\cap E(v)|$. Write $F(z)$ for the faces incident to an edge or vertex $z$, and $D_z:=|D\cap F(z)|$.

By \cite[Claims 3.6 and 3.7]{dinurGoodQuantumLDPC2022}, distance and robustness, respectively, imply
\[
    |(Hx)|_{F(a)}+N(a)\ge d_1,\qquad a\in L,
\]
and
\[
    |(Hx)|_{F(v)}+N(v)\ge d_2r(v),
\]
where $|u|_{F(z)}$ denotes the Hamming weight of $u$ restricted to $F(z)$.

Let $x_z$ denote the restriction of $x$ to the edge $z$ if $z$ is an edge, and to $E(z)$ if $z$ is a vertex. Both are admissible vertex-supported flips, and $Hx_z$ is supported on $F(z)$. By assumption, the absence of a syndrome-decreasing flip implies, 
\[
    |s|_{F(z)}
    \le |s+Hx_z|_{F(z)}
    \le N(z)+D_z.
\]
The last inequality follows because removing $x_z$ leaves only contributions from the edges counted by $N(z)$ and the measurement faults in $F(z)$; each such edge contributes to at most one face in $F(z)$. Hence
\[
    |Hx|_{F(z)}\le N(z)+2D_z.
\]
Combining with the preceding distance and robustness inequalities, we recover the noisy versions of \cite[Eqs.~(28)--(29), Remark 4.6]{dinurGoodQuantumLDPC2022}:
\[
    N(a)+D_a\ge \frac{d_1}{2},\qquad a\in L,
    \qquad
    N(v)+D_v\ge \frac{d_2}{2}r(v).
\]

Now let $M=\frac{d_2}{2}M_1+M_0$, with $M_1,M_0$ the edge adjacency matrices of \cite[Lemmas 2.4 and 2.5]{dinurGoodQuantumLDPC2022}. For an edge $a\in L$ with endpoints $u,v$, let $O(a)$ count the edges in $L$ opposite to $a$ across a face. Following the counting argument in \cite[Proof of Lemma 4.4, Step 3]{dinurGoodQuantumLDPC2022}, we have
\begin{align*}
    \mathbf{1}_L^\top M\mathbf{1}_a
    &\ge \frac{d_2}{2}O(a)+N(u)+N(v)\\
    &\ge \frac{d_2}{2}
        \bigl(O(a)+r(u)+r(v)\bigr)-D_u-D_v\\
    &\ge \frac{d_2}{2}N(a)-D_u-D_v\\
    &\ge \frac{d_1d_2}{4}
        -\frac{d_2}{2}D_a-D_u-D_v.
\end{align*}
Here, the third inequality follows since every edge sharing a face with $a$ is either opposite to $a$ or incident to one of its endpoints.

Summing over $a\in L$, and using the fact that every face has four edges and four vertices, while every vertex has degree $2\Delta$, we obtain
\[
    \sum_{a\in L}D_a\le 4|D|,\qquad
    \sum_{a=(u,v)\in L}(D_u+D_v)
    =\sum_v r(v)D_v\le 8\Delta|D|.
\]
Consequently,
\[
    \mathbf{1}_L^\top M\mathbf{1}_L
    \ge \frac{d_1d_2}{4}t-(2d_2+8\Delta)|D|.
\]
On the other hand, the spectral expansion bounds of \cite[Lemmas 2.4 and 2.5]{dinurGoodQuantumLDPC2022} give
\[
    \mathbf{1}_L^\top M\mathbf{1}_L
    \le \lambda\left(\frac{d_2}{2}+8\Delta\right)t
        +A_0\frac{t^2}{|\Gamma|}.
\]
Combining the two inequalities and recalling the definition of  $g$,
\[
    gt\le A_0\frac{t^2}{|\Gamma|}
        +(2d_2+8\Delta)|D|.
\]
Choose
\[
    T:=\left\lfloor\frac{g}{2A_0}|\Gamma|\right\rfloor,
    \qquad
    c_*:=\frac{4\ell(d_2+4\Delta)}{g}.
\]
Whenever $|e|_{\rm red}\le T$, we have $t\le T$, so the quadratic term is at most $gt/2$. It follows that
\[
    t\le \frac{4(d_2+4\Delta)}{g}|D|,
    \qquad
    |e|_{\rm red}\le \ell t\le c_*|D|.
\]

Taking the contrapositive of our assumption: thus whenever $0<|e|_{\rm red}\le T$ and $|e|_{\rm red}>c_*|D|$, there exists a vertex-supported flip $f$ with strictly positive syndrome gain. Since $1\le |f|\le b:=2\Delta\ell$, integrality of the syndrome gain gives
\[
    \Delta_{He+\1_D}(f)\ge 1\ge \frac{|f|}{b}.
\]
As $g,A_0,\ell=\Theta(1)$ and $|\Gamma|=\Theta(n)$, this establishes $\BLD_*(b,1/b,c_*,T)$ with $c_*=\Theta(1)$ and $T=\Theta(n)$.
\end{proof}

\subsection{Proof of sparse mappings via Gaussian elimination}
We now wrap up the supplement with the last proofs of sparse mappings. First, we show that Quantum Tanner codes can be mapped to the square complex face-sector.
\begin{proof}[Proof of~\cref{prop:qt-square}]
The equivalence was observed in~\cite[Section~4]{linTransversalNonCliffordGates2024}. Here, we establish it by reducing the complexes of both codes to a common chain complex using the sparse Gaussian elimination technology of~\cref{lem:sparse-gaussian-elimination}. In doing so, we can clearly establish redundant ancillas that can be discarded to see the equivalence. 

Let us define the local column and row code spaces:
\[
    \cA:=C_A\otimes\F_2^\Delta,\qquad
    \cB:=\F_2^\Delta\otimes C_B.
\]
It is easy to see that: 
\[
    \cA\cap\cB=C_A\otimes C_B,\qquad
    (\cA+\cB)^\perp=C_A^\perp\otimes C_B^\perp.
\]
Now, let $\mathcal F:=\F_2^F$ be the space of face configurations. Given an error $x\in\cF$, a vertex $v$ sees only the error on the incident faces: 
\[
x|_{F(v)} \in \F_2^{\Delta\times \Delta}
\]
forming the local view. In terms of this, the local syndrome matrix on the vertex check is $s_v = H_A x_v H_B^\top$. This produces an empty syndrome at $v$ iff the local view satisfies 
\[
x|_{F(v)} \in (C_A^\perp \otimes C_B^\perp)^\perp = \cA + \cB.
\]
Thus, define the subspaces (recall the complex has four sets of vertices $V_{ij}$)
\begin{align*}
    \mathcal L
    &:=\{x\in\mathcal F:
        x|_{F(v)}\in\cA+\cB
        \text{ for all }v\in V_{01}\} \cong \bigoplus_{V_{01}} (\cA + \cB),\\
    \mathcal R
    &:=\{x\in\mathcal F:
        x|_{F(v)}\in\cA+\cB
        \text{ for all }v\in V_{10}\}  \cong \bigoplus_{V_{10}} (\cA + \cB).
\end{align*}
In terms of these, we have $\ker H_X = \cL \cap \cR$. Now, for the space of stabilizers, write:
\[
    \mathcal T_i:=
    \bigoplus_{v\in V_i}(\cA\cap\cB)
\]
for collections of local tensor codewords, and let $D:\mathcal T_0\to\mathcal F$ be the boundary map, which places each local tensor codeword at $v\in V_0$ on the faces incident to $v$.

 \paragraph{Quantum Tanner complex.} In this sector, the local checks span $C_A^\perp \otimes C_B^\perp = (\cA+\cB)^\perp$ and hence zero syndrome tests membership in $(C_A^\perp \otimes C_B^\perp)^\perp = \cA+\cB$. We can therefore identify the check spaces at $V_{01}$ and $V_{10}$ with the quotients $\mathcal F/\mathcal L$ and $\mathcal F/\mathcal R$, respectively. In these coordinates we can write the QT complex:
\[
    \mathsf{QT}(C_A,C_B)=
    \left(
    \mathcal T_0\xrightarrow{D}
    \mathcal F
    \xrightarrow{\partial}
    \frac{\mathcal F}{\mathcal L}
    \oplus
    \frac{\mathcal F}{\mathcal R}
    \right),
\]
where $\partial$ sends $x\mapsto([x]_{\mathcal L}, [x]_{\mathcal R})$, and we write $\pi_{\cL}\colon\cF\to\cF/\cL$, $x\mapsto[x]_{\cL}$, for the quotient map to define the syndrome. Let us decompose the faces as $\cF = \cR \oplus \cR'$ with a complementary subspace $\cR'$ to $\cR$, chosen locally: while $\cR=\bigoplus_{v\in V_{10}}(\cA+\cB)$ we take $\cR':=\bigoplus_{v\in V_{10}}(\cA+\cB)'$ for a fixed complement $(\cA+\cB)'$ of $\cA+\cB$ in $\F_2^{\Delta\times\Delta}$. The projection onto $\cR'$ along $\cR$ then acts independently on each block, and identifies $\cF/\cR\cong\cR'$. Now the boundary map sends $\partial(r,r') = ([r]_\cL + [r']_{\cL},r')$, equivalently, 
\[
\partial = \begin{pmatrix}
    \pi_{\cL}|_{\cR} & \pi_{\cL}|_{\cR'} \\ 0 & \Id_{\cR'}
\end{pmatrix}\colon
\cR\oplus\cR'\longrightarrow\frac{\cF}{\cL}\oplus\cR'.
\]
We can now perform Gaussian elimination on the identity block, i.e., apply~\cref{lem:sparse-gaussian-elimination} in degree $i=1$ with the auxiliary space being the complement $U=\cR'$. The diagram is: 
\begin{center}
    \begin{tikzpicture}[
  baseline=(current bounding box.center),
  x=3.2cm, y=1.7cm,
  dmap/.style={-{Stealth[length=2mm]}, semithick, draw=black!70},
  cmap/.style={-{Stealth[length=2mm]}, semithick, draw=teal!70!black},
  lab/.style={font=\footnotesize},
  clab/.style={font=\footnotesize, text=teal!60!black},
  comm/.style={font=\scriptsize, text=black!55, align=center},
]
\node (Xi)  at (0,1) {$\cR\oplus\cR'$};
\node (Xim) at (1,1) {$\cF/\cL \oplus\cR'$};
\node (U1)  at (0,0) {$\cR'$};
\node (U0)  at (1,0) {$\cR'$};
\draw[dmap] (Xi)  -- node[above, lab] {$\partial$} (Xim);
\draw[dmap] (U1)  -- node[left, lab]  {$j$} (Xi);
\draw[dmap] (Xim) -- node[right, lab] {$r$} (U0);
\draw[cmap] (U1)  -- node[below, clab] {$\Id_U$} (U0);
\node[comm] at (0.5,0.5) {{\normalsize$\circlearrowright$}\\ $r\partial_ij=\Id_{\cR'}$};
\end{tikzpicture}.
\end{center}

Here the map $j\colon\cR'\hookrightarrow\cF$ is the inclusion map:
\[
j: \cR' \to \cR \oplus \cR', \quad u\mapsto (0,u)
\]

and the map $r\colon\cF/\cL\oplus\cR'\to\cR'$ is the projection: 

\[
r: \cF/\cL \oplus \cR' \to \cR', \quad (y,u) \mapsto u 
\]
so that $r\partial j=\Id_{\cR'}$. Concretely, the change of syndrome coordinates $(y,r') \mapsto (y+[r']_{\cL},r')$ turns $\partial$ into $\operatorname{diag}(\pi_{\cL}|_{\cR},\Id_{\cR'})$, while $D$ takes values in $\cR$, since $D(\cT_0)\subseteq\ker\partial=\cL\cap\cR$. This results in the chain isomorphism
\begin{center}
\begin{tikzpicture}[
  baseline=(current bounding box.center),
  x=2.5cm, y=1.9cm,
  dmap/.style={-{Stealth[length=2mm]}, semithick, draw=black!70},
  cmap/.style={-{Stealth[length=2mm]}, semithick, draw=teal!70!black},
  lab/.style={font=\footnotesize},
  clab/.style={font=\footnotesize, text=teal!60!black},
  note/.style={font=\scriptsize\itshape, text=black!55},
]
\node at (-0.95,0.565) {$\mathsf{QT}(C_A,C_B)\ \cong$};
\node (T0) at (0,1) {$\cT_0$};
\node (T1) at (1,1) {$\cR$};
\node (T2) at (2,1) {$\cF/\cL$};
\draw[dmap] (T0) -- node[above, lab] (lD) {$D$} (T1);
\draw[dmap] (T1) -- node[above, lab] (lpi) {$\pi_{\cL}|_{\cR}$} (T2);
\node[note] (sn) at (1,1.42) {surviving complex};
\node (B0) at (0,0) {$0$};
\node (B1) at (1,0) {$\cR'$};
\node (B2) at (2,0) {$\cR'$};
\draw[dmap] (B0) -- (B1);
\draw[cmap] (B1) -- node[above, clab] (lId) {$\Id_{\cR'}$} (B2);
\node[note, text=teal!60!black] (cn) at (1,-0.32) {contractible summand};
\node at (0,0.565) {$\oplus$};
\node at (1,0.565) {$\oplus$};
\node at (2,0.565) {$\oplus$};
\begin{scope}[on background layer]
  \node[draw=black!45, rounded corners=4pt, fill=black!3, inner sep=5pt, fit=(T0)(T2)(sn)(lD)(lpi)] {};
  \node[draw=teal!60!black, dashed, rounded corners=4pt, fill=teal!5, inner sep=5pt, fit=(B0)(B2)(cn)(lId)] {};
\end{scope}
\end{tikzpicture}
\end{center}
The maps involved act blockwise, on the faces at a single vertex of $V_{01}$ (for $\pi_{\cL}$) or of $V_{10}$ (for the projection onto $\cR'$), with blocks of size $\Delta^2$, and are therefore sparse. Hence, by~\cref{lem:sparse-gaussian-elimination},
\[
    \mathsf{QT}(C_A,C_B)\simeq
    \left(
    \mathcal T_0\xrightarrow{D}
    \mathcal R
    \xrightarrow{x\mapsto[x]_{\mathcal L}}
    \frac{\mathcal F}{\mathcal L}
    \right),
\]
with the homotopy being sparse. 

\paragraph{Square complex.}
Consider the square complex with dual local codes, $\mathsf{SC}' := \mathsf{SC}(C_A^\perp,C_B^\perp)$, now with the chain complex
\[
    \mathsf{SC}'=
    \left(
    \cT_0\oplus\cT_1
    \xrightarrow{\partial'_2}
    \cE
    \xrightarrow{\partial'_1}
    \cF
    \right),
\]
where $\cE = (\F_2^{k_A})^{E_{\leftrightarrow}} \oplus (\F_2^{k_B})^{E_{\updownarrow}}$ is the edge-block space. Here, $k_A = \dim(C_A)$ and $k_B=\dim(C_B)$ are the dimensions of the local codes. Let $G_A,G_B$ be full-row-rank parity-check matrices of the dual codes $C_A^\perp,C_B^\perp$, respectively. Let us use these matrices to construct the vertex views of the bits at the edges. At a vertex $v$, arrange the $\Delta$ horizontal edge blocks as columns of $U_v\in\F_2^{k_A\times\Delta}$ and the $\Delta$ vertical edge blocks as rows of $W_v\in\F_2^{\Delta\times k_B}$. Write $u_j$ and $w_i$ for their individual columns and rows. Define: 
\[
    a_v=G_A^\top U_v\in\cA,\qquad
    b_v=W_vG_B\in\cB.
\]
Now, for two face configurations $x,y\in\cF$ define the local views partitioned into the two components of $V_1=V_{01}\sqcup V_{10}$ (note that each edge is incident on exactly one of them): 
\begin{align*}
    x|_{F(v)} &= a_v+b_v,~\forall v\in V_{01}\\ 
    y|_{F(v)} &= a_v+b_v,~\forall v\in V_{10}.
\end{align*}
Then, the face syndrome is $s_f = x_f+y_f$. By definition, $x\in\cL$ and $y\in\cR$ and we in effect have a linear map $\Sigma:\cE \to \cL \oplus \cR$ sending $u\mapsto(x,y)$. The syndrome map factors: $\partial'_1 u = x+y$.

\begin{center}
\begin{tikzpicture}[
  baseline=(current bounding box.center),
  x=0.65cm, y=0.65cm,
  dmap/.style={-{Stealth[length=2mm]}, semithick, draw=black!70},
  lab/.style={font=\footnotesize, align=center},
  note/.style={font=\scriptsize, text=black!55, align=center},
  hblock/.style={draw=blue!70!black, fill=blue!12, rounded corners=1.5pt,
                 minimum width=4.8mm, minimum height=4mm, inner sep=0pt},
  vblock/.style={draw=teal!70!black, fill=teal!12, rounded corners=1.5pt,
                 minimum width=4mm, minimum height=4.8mm, inner sep=0pt},
]
\fill[black!3] (0,0) rectangle (4,4);
\fill[blue!15] (2,0) rectangle (3,4);
\fill[teal!17] (0,1) rectangle (4,2);
\foreach \i in {0,1,2,3,4}{
  \draw[black!40, thin] (\i,0) -- (\i,4);
  \draw[black!40, thin] (0,\i) -- (4,\i);
}
\draw[blue!70!black, semithick] (2,0) rectangle (3,4);
\draw[teal!70!black, semithick] (0,1) rectangle (4,2);
\fill[orange!25] (2,1) rectangle (3,2);
\draw[orange!80!black, semithick] (2,1) rectangle (3,2);
\node[font=\scriptsize] at (2.5,1.5) {$(i,j)$};
\foreach \i in {0,1,2,3}{
  \node[hblock] at (\i+0.5,5.0) {};
  \node[vblock] at (-1.0,\i+0.5) {};
  \draw[-{Stealth[length=1.5mm]}, draw=blue!45] (\i+0.5,4.65) -- (\i+0.5,4.06);
  \draw[-{Stealth[length=1.5mm]}, draw=teal!50] (-0.65,\i+0.5) -- (-0.06,\i+0.5);
}
\node[hblock, draw=blue!80!black, fill=blue!30] (hb) at (2.5,5.0) {};
\node[vblock, draw=teal!80!black, fill=teal!30] (vb) at (-1.0,1.5) {};
\node[lab, text=blue!70!black, anchor=south] at (2,5.45)
  {$\Delta$ horizontal edge blocks, each in $\F_2^{k_A}$};
\node[lab, text=teal!70!black, anchor=east] at (-1.5,2)
  {$\Delta$ vertical\\edge blocks,\\each in $\F_2^{k_B}$};
\node[lab, text=blue!70!black, anchor=west] (col) at (4.9,3.3)
  {column $G_A^\top u_j$\\in $C_A$};
\draw[blue!65!black, semithick] (col.west) -- (4.45,3.3) -- (4.45,4.3) -- (2.5,4.3) -- (2.5,4.03);
\node[lab, text=teal!70!black, anchor=west] (row) at (4.9,1.55)
  {row $w_iG_B$\\in $C_B$};
\draw[teal!65!black, semithick] (4.03,1.5) -- (row.west);
\node[lab, anchor=north] at (2,-0.35) {local face view $F(v)$};
\node[note, anchor=west] at (4.9,0.05) {$\Delta\times\Delta$ face coordinates};
\end{tikzpicture}
\end{center}

However, the map $\cA\oplus \cB \to \cA+\cB$ sending $(a_v,b_v) \mapsto a_v+b_v$ is not injective. Two values can have the same contribution:
\begin{align*}
    a_v + b_v  &= a_v' + b_v' \\ 
    a_v + a_v' &= b_v + b_v' := z_v \in \cA \cap \cB
\end{align*}

A vertex stabilizer $Z\in\F_2^{k_A\times k_B}$ acts on the edge blocks as: 
\begin{align*}
    U_v &\mapsto U_v + ZG_B \\ 
    W_v &\mapsto W_v + G_A^{\top} Z.
\end{align*}
If $z_v = G_A^\top ZG_B$, then in terms of the face contribution:
\[
(a_v, b_v )\mapsto (a_v+z_v,b_v+z_v).
\]
Since $G_A,G_B$ have full row rank, this parametrizes every element of $\mathcal A\cap\mathcal B$ uniquely. We can decompose the local edge space as: 

\[
\cA \oplus \cB \cong (\cA + \cB) \oplus (\cA \cap \cB)
\]
where the first component is the local face syndrome and the second parametrizes the stabilizer freedom. Now, recall that every edge has exactly one endpoint in $V_1=V_{01}\sqcup V_{10}$, so the incident edge blocks at these vertices partition 
\begin{align*}
    \cE & \cong \bigoplus_{v\in V_1}(\cA \oplus \cB) \\ 
    & \cong \bigoplus_{v\in V_1}[(\cA +\cB) \oplus (\cA \cap \cB)] \\ 
    &\cong \underbrace{\bigoplus_{v\in V_1}(\cA +\cB) }_{\cL\oplus\cR} \oplus \underbrace{\bigoplus_{v\in V_1}(\cA \cap \cB)}_{\cT_1}.
\end{align*}
As a result, the complex reads:
\[
   \cT_0\oplus\cT_1
    \xrightarrow{\partial'_2}
    \cL\oplus\cR\oplus\cT_1
    \xrightarrow{\partial_1'}
    \cF.
\]

Let us write the boundary maps in this representation. The face syndrome only depends on $x,y$, so $\partial_1'(x,y,t_1) = x+y$. And, by construction, the stabilizers at $V_1$ act only on the redundant coordinate: $\partial_2'(0,t_1) = (0,0,t_1)$. In contrast, a tensor codeword placed at a vertex $w\in V_0$ contributes the same bit to each incident face through two edges belonging to different $V_1$ views. Its contributions to $x$ and $y$ are identical and given by the $\mathsf{QT}$ stabilizer map $D$. Thus,
\[
\partial'_2(z,0)=(Dz,Dz,Kz),
\]
where \(K:\mathcal T_0\to\mathcal T_1\) describes its action on the redundancy coordinate. The boundary maps in the new coordinates are therefore
\[
\partial'_2=
\begin{pmatrix}
D&0\\
D&0\\
K&\mathrm{Id}_{\mathcal T_1}
\end{pmatrix},
\qquad
\partial'_1=
\begin{pmatrix}
\iota_{\mathcal L}&\iota_{\mathcal R}&0
\end{pmatrix},
\]

where \(\iota_{\mathcal L},\iota_{\mathcal R}\) denote the natural inclusions into \(\mathcal F\).

\emph{First elimination.}
The change of stabilizer coordinates
\[
(z,t_1)\mapsto(z,t_1+Kz)
\]

removes the cross term \(K\). This decomposes the chain complex as
\begin{center}
\begin{tikzpicture}[
  baseline=(current bounding box.center),
  x=1cm,y=1cm,
  dmap/.style={-{Stealth[length=2mm]}, semithick, draw=black!70},
  cmap/.style={-{Stealth[length=2mm]}, semithick, draw=teal!70!black},
  lab/.style={font=\footnotesize},
  clab/.style={font=\footnotesize, text=teal!60!black},
  comm/.style={font=\scriptsize, text=black!55, align=center},
  note/.style={font=\scriptsize\itshape, text=black!55},
]
\begin{scope}[shift={(5.1,0)}]
  \node (T0) at (0,1) {$\cT_0$};
  \node (T1) at (2.5,1) {$\cL\oplus\cR$};
  \node (T2) at (5.0,1) {$\cF$};
  \draw[dmap] (T0) -- node[above, lab] (lDD) {$(D,D)$} (T1);
  \draw[dmap] (T1) -- node[above, lab] {$+$} (T2);
  \node[note] (sn) at (2.5,1.86) {surviving complex};
  \node (B0) at (0,-0.98) {$\cT_1$};
  \node (B1) at (2.5,-0.98) {$\cT_1$};
  \node (B2) at (5.0,-0.98) {$0$};
  \draw[cmap] (B0) -- node[above, clab] (lId) {$\Id_{\cT_1}$} (B1);
  \draw[dmap] (B1) -- (B2);
  \node[note, text=teal!60!black] (cn) at (2.5,-1.43) {contractible summand};
  \foreach \xx in {0,2.5,5.0}{\node at (\xx,0.01) {$\oplus$};}
  \begin{scope}[on background layer]
    \node[draw=black!45, rounded corners=4pt, fill=black!3, inner sep=5pt,
          fit=(T0)(T1)(T2)(sn)(lDD)] {};
    \node[draw=teal!60!black, dashed, rounded corners=4pt, fill=teal!5, inner sep=5pt,
          fit=(B0)(B1)(B2)(cn)(lId)] {};
  \end{scope}
\end{scope}
\end{tikzpicture}
\end{center}

We can eliminate the identity block on $\cT_1$, leaving the complex
\[
\mathsf{SC}'\simeq
\left(
\mathcal T_0
\xrightarrow{(D,D)}
\mathcal L\oplus\mathcal R
\xrightarrow{+}
\mathcal F
\right).
\]

\emph{Second elimination.} We now eliminate the qubit block $\cL$ against its inclusion in the syndrome space $\cF$, a very similar step to the $\mathsf{QT}$ proof.  Choose a complement $\cL'$ of $\cL$ in the faces $\cF$, independently at each vertex in $V_{01}$ and let $p_{\cL}$ denote the corresponding projection. Identifying
\[
\mathcal F\cong
\mathcal L\oplus\frac{\mathcal F}{\mathcal L},
\]
the syndrome map becomes
\[
(x,y)\mapsto
(x+p_{\cL}y,[y]_{\mathcal L}).
\]
Thus, the complex can now be written as
\[
\mathcal T_0
\xrightarrow{(D,D)}
\mathcal L\oplus\mathcal R
\xrightarrow{
\begin{pmatrix}
\mathrm{Id}_{\mathcal L}&p_{\cL}|_{\mathcal R}\\
0&\pi_{\mathcal L}|_{\mathcal R}
\end{pmatrix}
}
\mathcal L\oplus\frac{\mathcal F}{\mathcal L}.
\]

The change of qubit coordinates
\[
(x,y)\mapsto(x+p_{\cL}y,y)
\]

diagonalizes the syndrome map. Since \(D(\mathcal T_0)\subseteq\mathcal L\cap\mathcal R\), the stabilizer map in these coordinates becomes
\[
z\mapsto(Dz+p_{\cL}Dz,Dz)=(0,Dz).
\]

\begin{center}
\begin{tikzpicture}[
  baseline=(current bounding box.center),
  x=1cm,y=1cm,
  dmap/.style={-{Stealth[length=2mm]}, semithick, draw=black!70},
  cmap/.style={-{Stealth[length=2mm]}, semithick, draw=teal!70!black},
  lab/.style={font=\footnotesize},
  clab/.style={font=\footnotesize, text=teal!60!black},
  comm/.style={font=\scriptsize, text=black!55, align=center},
  note/.style={font=\scriptsize\itshape, text=black!55},
]
\begin{scope}[shift={(5.1,0)}]
  \node (T0) at (0,1) {$\cT_0$};
  \node (T1) at (2.5,1) {$\cR$};
  \node (T2) at (5.0,1) {$\cF/\cL$};
  \draw[dmap] (T0) -- node[above, lab] {$D$} (T1);
  \draw[dmap] (T1) -- node[above, lab] (lpi) {$\pi_{\cL}|_{\cR}$} (T2);
  \node[note] (sn) at (2.5,1.86) {surviving complex};
  \node (B0) at (0,-0.98) {$0$};
  \node (B1) at (2.5,-0.98) {$\cL$};
  \node (B2) at (5.0,-0.98) {$\cL$};
  \draw[dmap] (B0) -- (B1);
  \draw[cmap] (B1) -- node[above, clab] (lId) {$\Id_{\cL}$} (B2);
  \node[note, text=teal!60!black] (cn) at (2.5,-1.43) {contractible summand};
  \foreach \xx in {0,2.5,5.0}{\node at (\xx,0.01) {$\oplus$};}
  \begin{scope}[on background layer]
    \node[draw=black!45, rounded corners=4pt, fill=black!3, inner sep=5pt,
          fit=(T0)(T1)(T2)(sn)(lpi)] {};
    \node[draw=teal!60!black, dashed, rounded corners=4pt, fill=teal!5, inner sep=5pt,
          fit=(B0)(B1)(B2)(cn)(lId)] {};
  \end{scope}
\end{scope}
\end{tikzpicture}
\end{center}
Eliminating the contractible part on $\cL$ gives
\[
    \mathsf{SC}'\simeq
    \left(
    \cT_0\xrightarrow{D}
    \cR\xrightarrow{\pi_{\cL}|_{\cR}}
    \frac{\cF}{\cL}
    \right),
\]
which is the same as the reduced quantum Tanner complex. The section $j$ and the projection $r$ in the $\mathsf{QT}$ elimination, and $p_{\cL}$ in the second $\mathsf{SC}$ elimination, are chosen independently on local blocks of size $O(\Delta^2)$. All other maps are sums and compositions of a constant number of sparse maps. Thus both reductions are sparse chain homotopy equivalences, showing the claim.
\end{proof}

Lastly, we show that $\mathsf{LP}$ complexes can also be sparsely mapped to $\mathsf{QT}$. This is mostly proven in~\cite{leverrierEfficientDecodingConstant2023}, we translate here for completeness.

\begin{proof}[Proof of~\cref{prop:pk-qt}]
We use the decoding reduction of \cite[Section~7.3]{leverrierEfficientDecodingConstant2023}. By choosing fixed local right inverses in the proof of \cite[Lemma~28]{leverrierEfficientDecodingConstant2023}, the normalization of an error $e$ to an equivalent error with vanishing off-diagonal blocks defines a sparse linear map $N$. Let
\[
    Pe:=\pi_{AB}Ne,\qquad
    B(T_0,T_1):=(g_AT_0,G_AT_1).
\]
The syndrome reduction of \cite[Section~7.3]{leverrierEfficientDecodingConstant2023} gives $H'P=BH$. Moreover, their reconstruction procedure, given by
\[
    R((T_0,T_1),a)
    =
    \begin{pmatrix}
        a\\
        n_A(T_0+ah_B^\top)\\
        0\\
        0\\
        N_A(T_1+aH_B^\top)
    \end{pmatrix},
\]
is of the form $R(s,a)=R_0s+R_1a$. The stabilizer calculation in \cite[Section~7.3]{leverrierEfficientDecodingConstant2023} establishes that, for any $e$ and $a$,
\[
    Pe+a\in\mathcal S'
    \implies e+R(He,a)\in\mathcal S.
\]
Taking $a=Pe$ and, separately, $e=0$ gives the remaining
identities of~\cref{def:sparsemap}. All these maps act through fixed local matrices and group translations, and are therefore sparse. The other CSS sector is treated analogously.

\end{proof}

\end{document}